\documentclass[%
amsmath,amssymb,
twocolumn,
prb,
superscriptaddress,
floatfix,
]{revtex4-2}

\usepackage{graphicx}
\graphicspath{ {figs/} }
\usepackage{mathtools}
\usepackage{dcolumn}
\usepackage{bm}
\usepackage[colorlinks,bookmarks=true,citecolor=blue,linkcolor=red,urlcolor=blue,citecolor=blue]{hyperref}
\usepackage{xcolor}
\usepackage{physics}
\usepackage{float}

\newcommand{\blue}[1]{\textcolor{blue}{#1}}
\newcommand{\red}[1]{\textcolor{red}{#1}}

\begin{document}

\title{Two-dimensional coherent spectroscopy for nonlinear magnetophononic dynamics}
	
\author{B. Demazure}
\affiliation{PSI Center for Scientific Computing, Theory and Data, Paul Scherrer Institute, CH-5232 Villigen-PSI, Switzerland}
\affiliation{Institute of Physics, Ecole Polytechnique F\'ed\'erale de Lausanne (EPFL), CH-1015 Lausanne, Switzerland}
	
\author{G. S. Uhrig}
\affiliation{Condensed Matter Theory, Department of Physics, TU Dortmund University,  Otto-Hahn-Stra\ss{}e 4, 44227 Dortmund, Germany}
	
\author{B. Normand}
\affiliation{PSI Center for Scientific Computing, Theory and Data, Paul Scherrer Institute, CH-5232 Villigen-PSI, Switzerland}
	
\date{\today}
	
\begin{abstract}
The ultrafast control of collective phenomena in quantum magnetic materials is a goal on the roadmap for quantum information processing. One route to this goal is magnetophononics, which combines coherent driving of the lattice by ultrashort THz laser pulses with the intrinsic spin-lattice coupling to create a nonequilibrium magnetic response. Pump-probe calculations show that this response consists of composite modes with hybrid phononic-magnetic character and multiple overlapping nonlinear combinations of these at both low and high frequencies. Two-dimensional coherent spectroscopy (2DCS) provides a universal approach to separating and analyzing high-order nonlinear response functions. We apply 2DCS to a minimal magnetophononic model consisting of an alternating spin chain coupled to one Einstein phonon by performing pump-pump-probe calculations at all time delays. The resulting complete map of the intrinsic nonlinear dynamics includes second-order peaks at the sum and difference frequencies of the hybrid excitations and the characteristic third-order response functions of 2DCS, which appear as 2-, 4-, and 6-peak clusters. The composite nature of the magnetophononic excitations is demonstrated by peak elongation and antidiagonal streak features that are most pronounced in the rephasing (echo) peak cluster, and reflect the availability of elementary magnetic excitations over a continuous range of frequencies. An additional level of nonlinearity is provided by applying strong driving electric fields, which cause a uniformly negative feedback that suppresses the peak and streak intensities below the conventional (perturbative) field-scaling. We illustrate the manifestation of peaks and streaks in the nonlinear THz response of a real quantum magnet by computing the 2DCS spectrum for a model of the spin-Peierls material CuGeO$_3$, finding extremely extended diagonal and antidiagonal streaks that are consequences of the high triplon bandwidth in this system.
\end{abstract}

\maketitle
	
\section{Introduction}
\label{sec:intro}

Unlocking the nonlinear response of quantum materials is key to technological advances in high-frequency and low-power (opto)electronics \cite{mille17}, in spintronics \cite{walow16,nemec18}, and in quantum information processing \cite{liu19}. Massive advances in the technology of shaping ultrafast and ultra-intense laser pulses over wide ranges of frequency \cite{salen19} have enabled the creation and control of many nonequilibrium phenomena \cite{oka19,delaTorre2021} whose origin lies in nonlinear processes. Of most relevance for the control of collective excitations in quantum materials are intense Terahertz pulses \cite{Kampfrath2013}, which have been used to induce nonlinear phenomena involving both the lattice (nonlinear phononics) \cite{Disa2021} and the spin system \cite{Baier2016}. The magnetic field of a light pulse couples directly to magnetization, whose ultrafast control has long been a target with clear applications in information storage, and has been effected in both ferromagnets \cite{Beaurepaire1996} and antiferromagnets \cite{kampf11}. Quantum magnetic materials with no long-ranged order can offer advantages including a gap that protects a device from unwanted low-energy excitations, minimal sensitivity to stray magnetic fields, and exotic collective excitations, but their direct control by ultrafast light pulses is more complex. 

One means of gaining this control is to exploit the infrared (IR)-active lattice phonons, which can be driven by the electric field of THz light to achieve the coherent  modulation of magnetic interactions. This approach, given the name magnetophononics \cite{Fechner2018}, has been applied in experiment to a number of ordered magnetic materials \cite{disa20,afana21,mashk21}. We have performed theoretical investigations of magnetophononic phenomenology in a minimal model of a disordered quantum spin system, consisting of a one-dimensional (1D) gapped Heisenberg magnet with strong spin-lattice coupling to a single Einstein phonon, subject to continuous \cite{yarmo21,yarmo23} and pulsed THz driving \cite{demazure2025}. When the phonon energy matches that of the spin spectrum, a situation we called ``one-phonon magnetophononics,'' conservation of angular momentum dictates that a single lattice mode must drive spin-zero pairs of magnetic modes, forming composite phonon-bitriplon excitations \cite{yarmo23,demazure2025}. This may be contrasted with the case (``two-phonon magnetophononics'') where the spin excitations lie well below the energy range of the phonons, but may nevertheless be driven by nonlinear phononic excitations, specifically the difference frequency of two nearby phonon modes, which has been used to excite a singlet bound state of two triplons \cite{giorg23}. We have also observed nonlinear features in the response function of one-phonon magnetophononics  \cite{demazure2025}, most notably a low-frequency beat between the two fundamental (and mutually repelling) phonon-bitriplon hybrids; however, the multiple linear and nonlinear contributions to the response make a definitive determination of their origin quite challenging, particularly at low frequencies where the Fourier transform begins to diverge.

Two-dimensional coherent nonlinear spectroscopy \cite{Mukamel1999,Hamm2012} offers an elegant solution to such visibility issues. First, it focuses specifically on the nonlinear part of the response by driving the system with two pulses, at a variable time delay, and subtracting the response to each of the individual pulses. Second, taking Fourier transforms of the real-time response with respect to both the interpulse delay and the final detection time provides a two-dimensional frequency space (known as the excitation and detection frequencies, respectively $\omega_\tau$ and $\omega_t$) in which the different features are separated into multiple complementary contributions. Using three or more pump pulses brings an obvious generalization to ``multidimensional coherent spectroscopy'' (MDCS) \cite{Tollerud2017,Liu2025} when required to target specific higher-order response components.

With the availability of strong light pulses in the THz frequency range now providing ready access to the nonlinear and nonequilibrium dynamics of quantum materials, two-dimensional coherent spectroscopy (2DCS) provides the key to disentangling all of the nonlinear contributions to their response. The technique has no limitations in excitation or detection frequency range and has been applied to distinguish between nonlinear excitation pathways \cite{Johnson2019}, to quantify couplings between excited states \cite{Zhang2024nl}, to probe extremely high-order features with no overlap \cite{Huang2024}, and to provide information about order-parameter fluctuations \cite{salvador2024}. In ordered magnetic materials, an early characterization of the 2DCS signal arising from two coupled magnons has formed the basis for experiments achieving nonlinear magnonics \cite{Zhang2024nl,Huang2024}. 

Although the 2DCS response familar for decades from NMR studies of molecular systems consists of isolated peaks, the response of condensed matter systems can include diagonal streak features running parallel to $\omega_\tau = \omega_t$ in the 2D frequency plane, and antidiagonal streaks parallel to $\omega_\tau = - \omega_t$. In the standard 2DCS interpretation using isolated two-level systems, elongated peak and streak features have historically been interpreted in terms of disorder effects. By contrast, such continuous distributions of intensity appear in extended systems with no disorder, being rather a natural consequence of the continuous range of energies present in dispersive excitations. Proposed as a means of detecting fractional spinon excitations in spin chains and quantum spin liquids \cite{Wan2019,Choi2020}, the analysis of streaks has now been applied to a range of models in which the spin degrees of freedom have such a composite nature \cite{Potts24ex,Potts24sg,breni24,breni25pp,watan24,watan25}. 

In this work we use the additional frequency axis to analyze the nonlinear response of a magnetophononic system by applying the 2DCS protocol to a straightforward model of an alternating quantum spin chain coupled to a single optical phonon. We investigate the evolution of the nonlinear phonon number and displacement for different driving phonon frequencies, spin-lattice couplings, and laser electric fields to identify and interpret the microscopic processes underlying the different features in the 2DCS spectrum. We show how the difference frequency (DF) between the two mutually repelling phonon-bitriplon excitations appears as a ubiquitous measure of the splitting appearing in the second-order sum-frequency (SF) peak cluster and in the separation of the third-order pump-probe (PP) response into a two-peak cluster, the (non-)rephasing (R and NR) response into a four-peak square, and the two-quantum (2Q) response into a six-peak cluster. 

That the 2DCS spectrum contains such clear features at multiple characteristic frequencies stands in contrast to the pump-probe response, where detecting all the contributions along a single frequency axis leads to significant overlap and obscuring of the different signals. Particular examples include identifying the DF even at low spin-lattice couplings and a quantitative analysis of the extended antidiagonal streak in the R square, which is the clearest example of the streaking phenomenon in magnetophononics. In the disorder-free model we consider, these streaks are the intrinsic response reflecting the dispersive nature of the bitriplon band, which is responsible for the continuum of excitation frequencies, and 2DCS serves in essence to decompose, or ``fractionalize,'' the composite hybrid excitations by displaying the properties of their elementary phonon and bitriplon constituents. A key point here and in our companion contribution \cite{demaz26a} is therefore to extend the fractionalization considerations of Refs.~\cite{Wan2019,Choi2020} by demonstrating that continuous streaks in the 2DCS response are a quite general property of any composite excitation formed from elementary dispersive constituents representing multiple sets of hybridized degrees of freedom.

All of these nonlinear response features are consequences of the strong spin-phonon coupling, with the role of strong driving being simply to make them visible. However, the driving electric field, or fluence, is itself a source of nonlinear response, which can modify the characteristic frequencies in a controlled way \cite{demazure2025}. By analyzing the high-field evolution of the peak intensities, we demonstrate a universal negative feedback effect that causes the breakdown of standard perturbative field-scaling expectations in magnetophononic 2DCS. As in our previous works, we use the quasi-1D spin-Peierls material CuGeO$_3$ as a case study to demonstrate how 2DCS offers both the qualitative and quantitative separation of the different nonlinear peak and streak contributions emerging at strong coupling in pulsed magnetophononics.

This article is organized as follows. In Sec.~\ref{sec:mm} we introduce the minimal magnetophononic model and its equations of motion, the 2DCS protocol, its numerical implementation, and the content of a prototypical 2DCS signal. In Sec.~\ref{sec:td} we discuss a number of technical issues required for a quantitative analysis of the 2DCS response, including time windows, order separation, and modifying effective  quasiparticle lifetimes. In Sec.~\ref{sec:g} we explore how the nonlinear response depends on the magnitude of the spin-lattice coupling, with particular focus at second order on the DF and SF features and at third order on the peak widths and the extended R streak. In Sec.~\ref{sec:E} we discuss the additional layer of nonlinear effects controlled by the electric-field amplitude. To illustrate the phenomenology of magnetophononic 2DCS in a real material, in Sec.~\ref{sec:qmat} we compute the nonlinear response of CuGeO$_3$ for a range of driven phonon frequencies. In Sec.~\ref{sec:dc} we summarize our results and discuss the prospects for multidimensional coherent nonlinear spectroscopy in quantum magnetic materials.

\section{Model and method}
\label{sec:mm}

\subsection{Minimal magnetophononic model}

Because any magnetic interaction depends on the spacing between magnetic ions, magnetophononic driving can be achieved in all spin systems. For specificity we consider insulating quantum magnetic materials in which a strong spin-phonon coupling makes it possible that moderate lattice displacements cause a nontrivial modification of the superexchange interactions. As noted above, one-phonon magnetophononics describes the situation where a single phonon normal mode of the material hybridizes with one or two $\Delta S = 1$ magnetic excitations at the same energy, as dictated by the conservation of linear and angular momentum. We analyze a minimal model consisting of an alternating $S = 1/2$ Heisenberg chain whose stronger magnetic bond, $J$, is modulated by a single phonon mode of energy $\omega_0$ (setting $\hbar = 1$) at wave vector $q = 0$ \cite{yarmo21,yarmo23,demazure2025}; $J$ characterizes the energy scale of the dimerized unit cell, and without loss of generality we do not modulate the interdimer interaction $J' = \lambda J$. At lowest order, the spin excitations in the absence of the spin-lattice coupling, $g$, are threefold degenerate triplons with dispersion $\omega_k = J \sqrt{1 - \lambda \cos k}$ at wave vector $k$. 

Because the very long wavelength of THz light sets $q$ to zero, and because the phonon displacement coordinate, $q(t)$, couples only to a Heisenberg term, in this model the phonon can only excite triplon pairs (bitriplons) at wave vectors $\pm k$ and with total spin zero. Regardless of whether $\omega_0$ lies inside or outside the bitriplon excitation band, the strong hybridization and mutual repulsion ensure that the spectrum before any nonequilibrium driving contains two composite phonon-bitriplon excitations; as depicted schematically in Fig.~\ref{fig:spec_decomp}(e) below, these take the form of one sharp mode lying outside the band at frequency $\omega_{\rm out}$ and one broader mode that is a superposition of multiple bitriplon states, peaking at frequency $\omega_{\rm in}$. When a coherent THz electric field, $E(t)$, is incident on the entire system (we consider only bulk driving), the equations of motion take the form \cite{yarmo21,yarmo23,demazure2025}
\begin{subequations} \label{eq:eom}
	\begin{align} 
		& \tfrac{d}{dt} q(t) = \omega_{0} p(t) - \tfrac{1}{2} \gamma q(t), \\		
		& \tfrac{d}{dt} p(t) = -\omega_{0} q(t) - \tfrac{1}{2}\gamma p(t) \nonumber \\ 
		& \hspace{1.31cm} - 2 \left( E(t) + g \left[ U(t) + V(t) \right] \right), \label{eq:dqdt} \\
		& \tfrac{d}{dt} n_{\text{ph}} (t) = - \left( E(t) + g \left[ U(t) + V(t) \right] \right) p(t) \nonumber \\
		& \hspace{1.69cm} - \gamma [n_{\text{ph}}(t) - n(\omega_{0}) ], \label{eq:dnphdt} \\
		& \tfrac{d}{dt} u_{k} (t) = 2 g y'_{k} q(t) w_{k}(t) - \gamma_{s} \left(u_{k} (t) - 3 n(\omega_{k}) \right), \label{eq:dukdt}\\
		& \tfrac{d}{dt} v_{k} (t) = - 2 \left( \omega_{k} + g y_{k} q(t) \right) w_{k}(t) - \gamma_{s} v_{k}(t), \\
		& \tfrac{d}{dt} w_{k} (t) = 2 \left( \omega_{k} + g y_{k} q(t) \right) v_{k}(t) \nonumber \\
		& \hspace{1.55cm} + 2 g y'_{k} q(t) \left( u_{k} + \tfrac{3}{2} \right) - \gamma_{s} w_{k}(t),
	\end{align}
\end{subequations}
where $p(t)$ is the phonon momentum, $n_{\rm ph}(t)$ is the phonon number, and $\gamma$ is the phonon damping constant. $u_k(t)$, $v_k(t)$, and $w_k(t)$ are respectively the diagonal, real off-diagonal, and imaginary off-diagonal triplon bilinears, $y_k(t)$ and $y'_k(t)$ are triplon weight factors, $U(t)$ and $V(t)$ are weighted triplon sums, $n(\omega_k)$ is the triplon number, and $\gamma_{\rm s}$ is a single ($k$-independent) triplon damping constant. To ensure a self-contained presentation, we define all of the relevant terms in App.~\ref{app:model}. 

We will focus on the theoretical observables $q(t)$ and $n_{\rm ph}(t)$, from which experimental observables can be extracted. We remark that $n_{\rm ph}(t)$ is bilinear in $q(t)$ and $p(t)$, and hence its Fourier transform is already expected to reflect different nonlinear combinations of phonons and bitriplons when compared to that of $q(t)$. Indeed we showed in Ref.~\cite{demazure2025} that $q(t)$ is dominated by the two fundamental phonon-bitriplon hybrids, which are the linear response that is subtracted explicitly in the 2DCS protocol, whereas $n_{\rm ph}(t)$ shows stronger second-order response features at the difference ($\omega_{\rm df} = \omega_{\rm in} - \omega_{\rm out}$) and sum frequencies ($2\omega_{\rm out}$, $\omega_{\rm out} + \omega_{\rm in}$, and $2\omega_{\rm out}$). The equations of motion \eqref{eq:eom} have three different parameters that determine the degree of nonlinearity in the response in quite different ways, namely the value of $\omega_0$ relative to the peaks in the bitriplon density of states, the strength of the spin-lattice coupling, $g$, and the maximum amplitude, $E_0$, of the laser electric field. 

\begin{figure}[t]
\includegraphics[width=\linewidth]{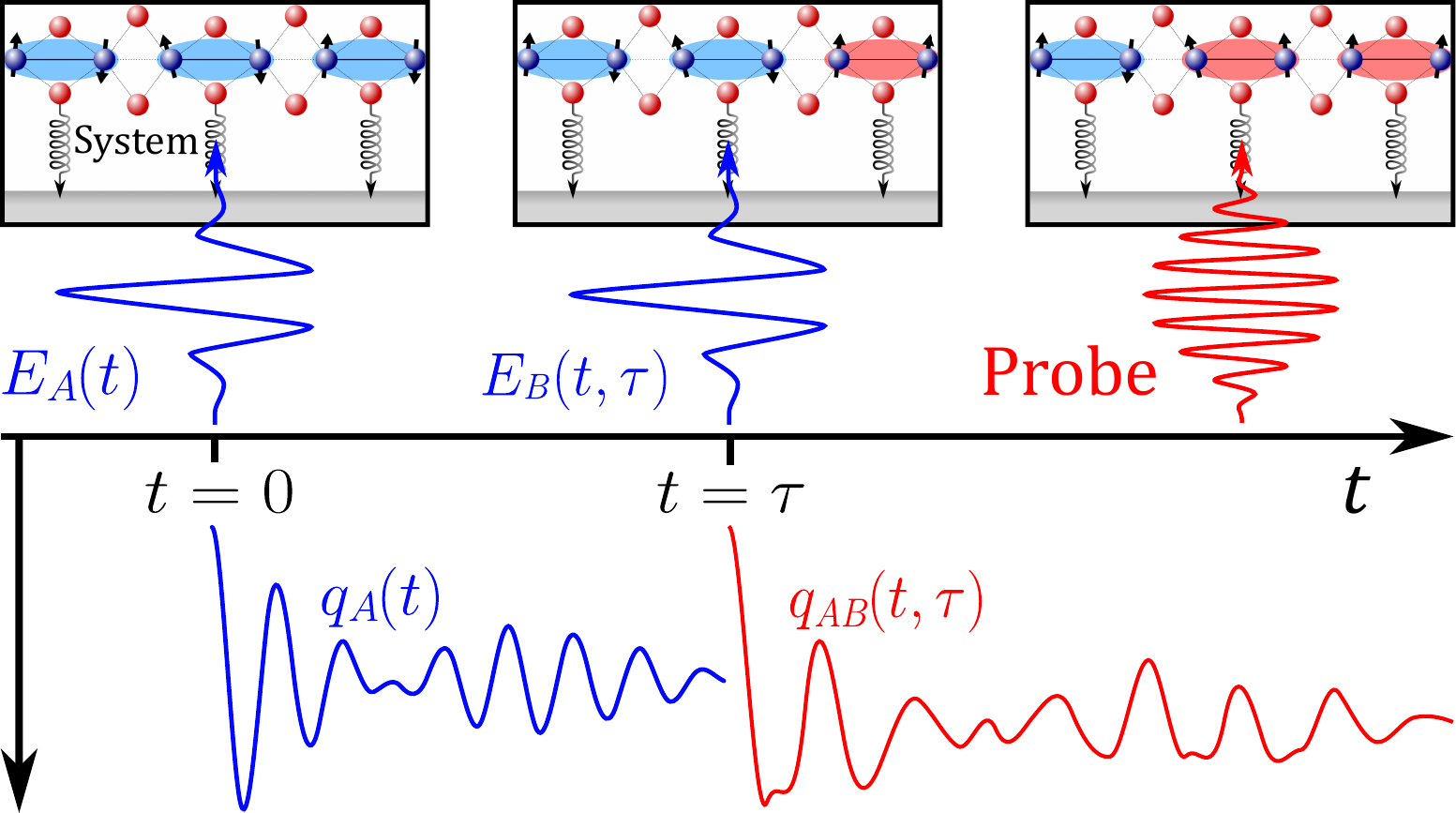}
\caption{{\bf Two-dimensional coherent spectroscopy for a magnetophononic sytstem.} Schematic representation of the 2DCS protocol implemented to probe magnetophononic dynamics. The two incident THz pulses, A and B (blue), are identical in amplitude and have temporal separation $\tau$. The system is probed at a later time $t$ by an entirely independent laser system (red). A detailed representation of the magnetophononic system may be found in Fig.~1 of Ref.~\cite{demazure2025}.} 
\label{fig:scheme}
\end{figure}

\subsection{2D Coherent Nonlinear Spectroscopy}

2DCS is based on a pump-pump-probe protocol characerized by two times, the delay $\tau$ between the two pulses and the total time $t$ that elapses before the detection measurement, as depicted in Fig.~\ref{fig:scheme}. In most 2DCS studies, the quantity detected after time $t$ is the THz light, upon which the nonlinear dynamics of the system are printed. In the magnetophononic protocol, however, the magnetic state of the system cannot be expected to have a direct effect on the incident laser fields, and its effect on the phonon motion may be extremely difficult to resolve. Hence we consider a more general framework (Fig.~\ref{fig:scheme}) in which the probe is a time-synchronized but otherwise completely independent laser system. This could be a coherent near-IR probe used to measure polarization rotation~\cite{giorg23} or even an x-ray diffraction probe at an x-ray laser source~\cite{gerber2017}. Nevertheless, we do not exclude that some of the lattice dynamics of the magnetophononic system may indeed leave a measurable signal in the THz light. 

The core of the 2DCS technique is to measure, and here to compute, the nonlinear response defined as \cite{Lu2017}
\begin{align} \label{eq:nldiff}
	q_{\rm NL}(t,\tau) = q_{\rm AB}(t,\tau) - q_{\rm A}(t) - q_{\rm B}(t - \tau).
\end{align}
In Ref.~\cite{demazure2025} we computed the time evolution of the response, $q_{\rm A}(t)$, to a single electric-field pulse and investigated the spectral features in its ``1D'' Fourier transform. To obtain $q_{\rm NL}(t,\tau)$, we compute the response of the system to two incident pulses, centered at $t = 0$ (A) and $t = \tau$ (B), and subtract the response to each individual pulse; for economy of variables we limit our considerations to identical pulses A and B, although this is not necessary. The driving electric field is then 
\begin{subequations}
	\begin{align}\label{eq:pulse} 
		E(t,\tau) & = \tfrac{1}{2} E_{0}  \Big[ 1 + \cos (\tfrac{2\pi t}{T_{p}}) \Big] \! \cos(\omega_{d} t) B(t) \\
		& + \tfrac{1}{2} E_{0} \Big[ 1 + \cos ( \! \tfrac{2\pi (t-\tau)}{T_{p}} \! ) \! \Big] \! \cos(\omega_{d} (t \! - \! \tau)) B(t \! - \! \tau) \nonumber \\
		\text{with } B(t) & = \Theta (t + \tfrac{1}{2} T_{p})  - \Theta(t - \tfrac{1}{2} T_{p}),
	\end{align} 
\end{subequations}
where \(E_{0}\) is the peak field amplitude, \(T_{p} = 2\pi n/\omega_{0}\) is the pulse length, and \(\omega_{d}\) is the central frequency of the driving field. Here we focus on one value of the pulse length, $n = 3$, which is a narrow pulse but not quite in the single-cycle limit \cite{demazure2025}. Below and in App.~\ref{app:pw} we comment briefly on the situation for longer pulses. A pulse as narrow in time as $n = 3$ has a wide spectral content, but nevertheless we avoid introducing another parameter by centering the frequency distribution of the driving pulse ($\omega_d$) on the phonon frequency, \(\omega_{0}\). We also avoid the added complexity of overlapping driving pulses by setting the minimum inter-pulse delay to \(\tau_i = T_{p}\).

\begin{figure}[t]
\includegraphics[width=0.96\linewidth]{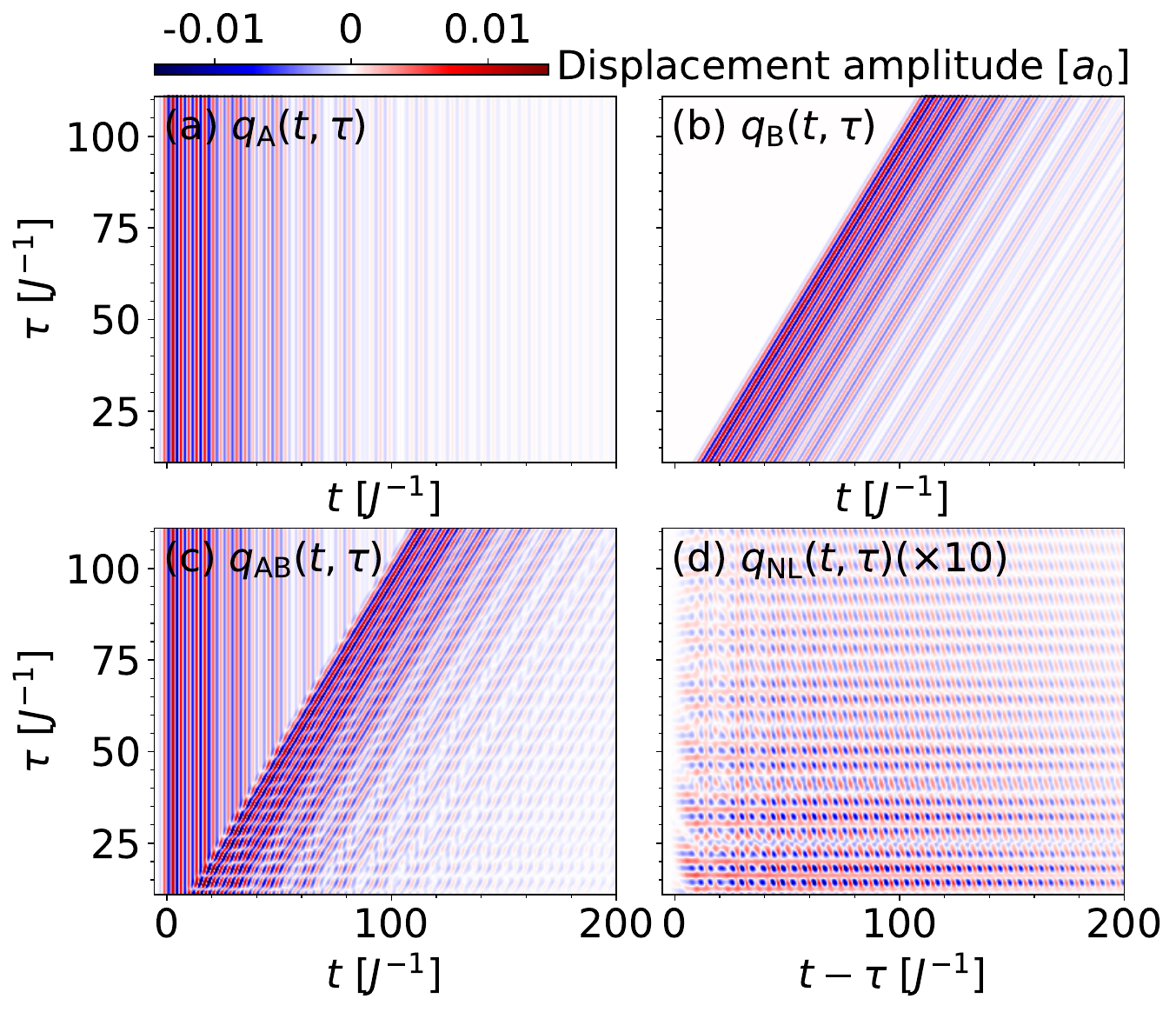}
 \caption{{\bf Four displacement signals in the two-dimensional time plane.} Phonon displacements \(q_{\rm A}(t)\) (a), \(q_{\rm B}(t -\tau)\) (b), \(q_{\rm AB}(t, \tau)\) (c), and \(q_{\rm NL}(t,\tau)\) (d), each computed using standard driving pulses of peak amplitude \(E_{0} = 2 \times 10^{-2} \omega_{0}\) incident on a spin chain coupled to a single phonon mode of frequency \(\omega_{0} = 1.7 J\) with coupling strength \(g = 0.5J\). $q$ is normalized to the dimension $a_0$ of the dimer unit cell.}
\label{fig:2dts_time_domain_2d}
\end{figure}

We integrate the equations of motion \eqref{eq:eom} numerically with the same system parameters as in Ref.~\cite{demazure2025}, which allow not only a full characterization of 2DCS but also a comparison with our pump-probe (linear-response or 1D) spectra. The interaction parameters of the spin chain are \(J = 1.0\) and \(\lambda = 0.5\), which sets the lower and upper bitriplon band edges at $\omega_{\rm lbe} = \sqrt{2} J$ and $\omega_{\rm ube} = \sqrt{6} J$. The damping coefficients are \(\gamma = 0.02\omega_{0}\) for the phonon and \(\gamma_{s} = 0.01 J\) for the spin system. We test the four spin-phonon coupling strengths $g = 0.1J$, 0.3$J$, 0.5$J$, and 0.7$J$ for the three illustrative phonon frequencies \(\omega_0 = 1.35J\), \(1.45J\), and \(1.7J\), and we vary the peak driving field from a representative low value of  $E_0 = 4\times 10^{-3} \omega_0$ to a high of $E_0 = 6 \times 10^{-2} \omega_0$.

Numerically, we consider a chain of \(N =1000\) dimers and a maximum delay of \(\tau_f = 1000/J\), discretizing \(\tau\) into \(N_{\tau} = 5000\) steps such that the step size is \(\delta \tau = 0.2/J\). We compute the equations of motion \eqref{eq:eom} over a  time span from \(t_{i} = - \tfrac{1}{2} T_{p} - 1/J\) to \(t_{f} = 2000/J\) with a step size of \(\delta t = 0.1/J\), using the fourth-order Runge-Kutta algorithm implemented in the language \textit{Julia} \cite{bezanson17} and using the package \textit{DifferentialEquations.jl} \cite{rackauckas17}.

\begin{figure*}[t]
\includegraphics[width=0.92\linewidth]{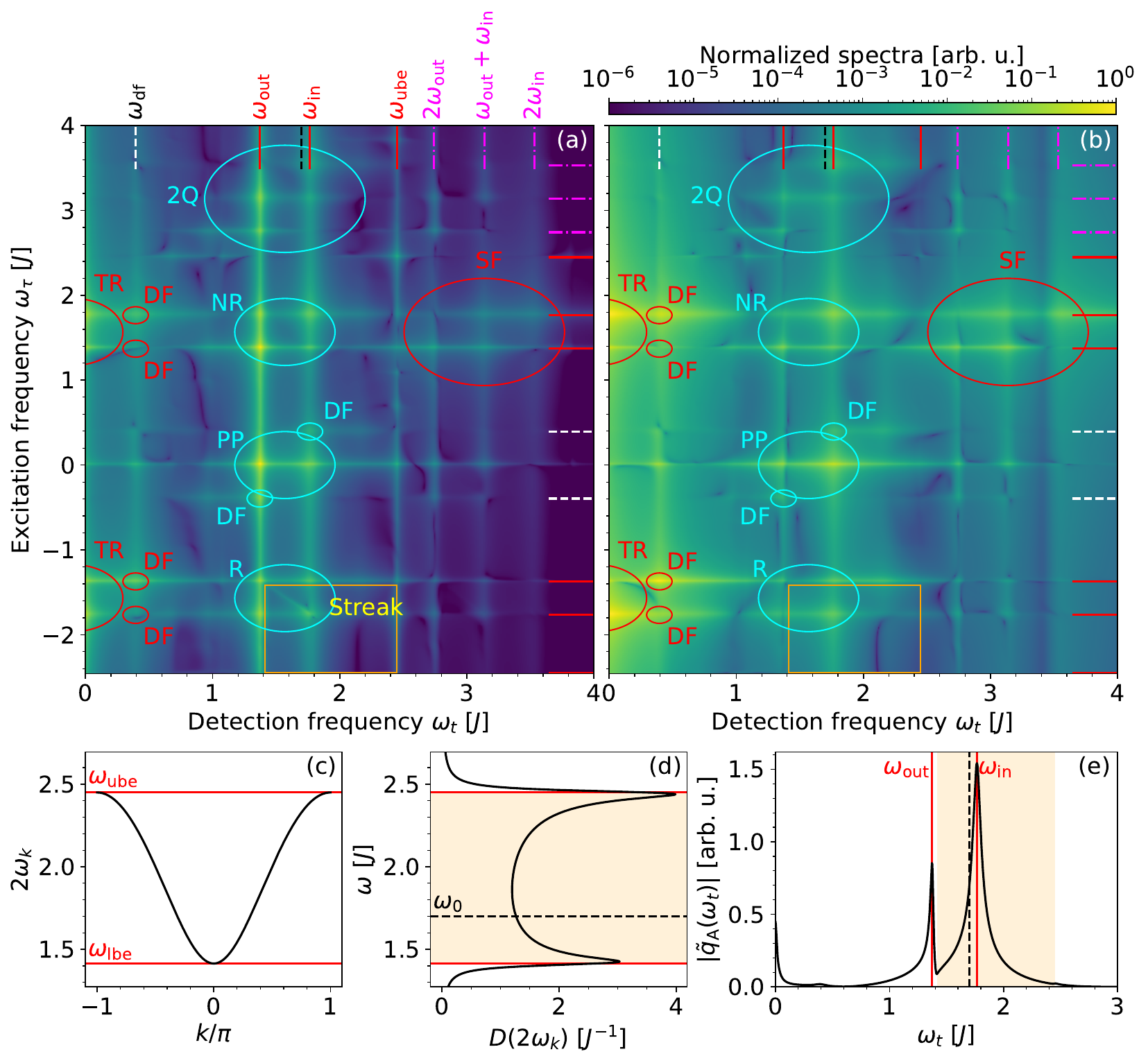}
\caption{{\bf 2DCS spectra of phonon displacement and phonon number.} (a) Spectrum obtained by performing a 2D FFT on the nonlinear signal \(q_{\rm NL}(t,\tau)\) shown in Fig.~\ref{fig:2dts_time_domain_2d}(d). (b) Analogous spectrum obtained from \(n_{\rm ph,NL}(t,\tau)\). Ellipses guide the eye to groups of peaks constituting the different nonlinear response features at second order (\(\chi^{(2)}\)) and at third order (\(\chi^{(3)}\)). Second-order features (red ellipses) include the pairs of Terahertz Rectification (TR) peaks at $\omega_t = 0$, the difference frequency (DF, $\omega_{\rm df}$), and the three sum frequencies (SF, $2\omega_{\rm out}$, $\omega_{\rm out} + \omega_{\rm in}$, and $2\omega_{\rm in}$). Third-order features (blue ellipses) are from top to bottom the six two-quantum (2Q) peaks, the four Non-Rephasing (NR) peaks in a square formation, the two Pump-Probe (PP) peaks at \(\omega_\tau = 0\), and the four Rephasing (R) peaks, which again form a square but with an additional streak on its diagonal. Lines at top and right indicate the characteristic system frequencies \(\omega_{\rm out}\) and \(\omega_{\rm in}\) (red), \(\omega_{\rm df}\) (white), and the three SFs (magenta). The orange box in the R quadrant marks the lower and upper edges of the bitriplon band in both $\omega_t$ and $\omega_\tau$. (c) Illustration of the bitriplon dispersion relation, $2\omega_k$, of the dimerized chain for coupling ratio $\lambda = 1/2$, which defines $\omega_{\rm lbe}$ and $\omega_{\rm ube}$. (d) Corresponding bitriplon density of states, $D(2\omega_k)$, computed with linewidth $\gamma_{\rm s} = 0.01 J$. The black dashed line marks a driving phonon frequency $\omega_0 = 1.7J$. (e) Linear response function for spin-phonon coupling $g = 0.5J$, illustrating the sharp phonon-bitriplon mode centered at $\omega_{\rm out}$ and the broader excitation centered at $\omega_{\rm in}$ [Fig.~\ref{fig:realqspectrum}(a)]. }
\label{fig:spec_decomp}
\end{figure*}

In Fig.~\ref{fig:2dts_time_domain_2d} we show the four terms of the 2DCS protocol for $q$ [Eq.~\eqref{eq:nldiff}] in the time plane $(t,\tau)$. A single pulse centered at $t = 0$ [Fig.~\ref{fig:2dts_time_domain_2d}(a)] or $t = \tau$ [Fig.~\ref{fig:2dts_time_domain_2d}(b)] shows the dynamics studied in Ref.~\cite{demazure2025}, with no dependence on $\tau$ other than the linear ramp of $q_{\rm B}$. When both pulses are incident on the system [Fig.~\ref{fig:2dts_time_domain_2d}(c)], the displacement is $q_{\rm A}(t)$ until the arrival of the second pulse creates clear interference effects, the most obvious being destructive interference when the second pulse arrives in antiphase (the first example we show being at $\tau=15/J^{-1}$). If the reaction of the system to the incident pulses were that of a perfect harmonic oscillator, $q_{\rm AB}(t,\tau)$ would be a simple superposition and $q_{\rm NL}(t,\tau)$ would vanish, whence the subtraction shown in Fig.~\ref{fig:2dts_time_domain_2d}(d) captures only the nonlinear effects, and to gauge their magnitude we draw attention to the factor of 10 on the intensity axis. The subtraction of the initial pulse leaves the triangle of zero values at short times $t$, and we follow the standard procedure of defining the shifted time variable $\tilde{t} = t - \tau$ in order to transform the quadrilateral of Fig.~\ref{fig:2dts_time_domain_2d}(d) into a data square; we then drop the notation $\tilde{t}$ and refer to the 2D time data as a square in $(t,\tau)$. We note that \(q_{\rm NL}(t,\tau)\) decreases as \(\tau\) increases, as expected because interference effects can only become weaker as the displacement due to the first pulse decays, until the large-$\tau$ limit is that of two independent incident pulses. 

\subsection{Spectral content and classification}

For a qualitative discussion of the 2DCS spectrum, we apply a straightforward fast Fourier transform (FFT) to the $t > 0, \tau > 0$ data square and defer a quantitative analysis to Sec.~\ref{sec:td}. We obtain the 2DCS spectrum by a 2D FFT of the real quantity \(q_{\rm NL}(t,\tau)\) and consider only the absolute value of the resulting quantity, $|\tilde{q}_{\rm NL}(\omega_t,\omega_\tau)|$. Although many authors preserve the sign or even the phase information of this output signal, for our purposes it is sufficient to analyze the amplitude information. Thus we perform one FFT of $q_{\rm NL}(t,\tau)$ in $t$ to conjugate frequency $\omega_t$, known as the detection frequency, and a second FFT of $\tau$ to the conjugate excitation frequency $\omega_\tau$. An example of the spectrum $\tilde{q}_{\rm NL}(\omega_t,\omega_\tau)$ (henceforth we omit the absolute value notation) is shown in Fig.~\ref{fig:spec_decomp}(a), and the corresponding spectrum obtained from the phonon number,  $\tilde{n}_{\rm ph,NL}(\omega_t,\omega_\tau)$, is shown in Fig.~\ref{fig:spec_decomp}(b). Positive and negative values of $\omega_\tau$ (or equivalently $\omega_t$) signal a phase difference in the driving effects, separating the 2D spectrum into rephasing ($\omega_\tau < 0$) and non-rephasing quadrants ($\omega_\tau > 0$). 

As noted in Sec.~\ref{sec:intro}, it is conventional \cite{Liu2025} to discuss 2DCS spectra in terms of isolated peaks. However, in many condensed-matter systems, and also in our calculations, the peaks are accompanied by extended features of two different types. The strong horizontal and vertical lines of intensity extending over sometimes wide ranges in both frequencies are a consequence of the FT and their origin and treatment is the topic of Sec.~\ref{sec:td}. Occasional diagonal streaks are one of the most interesting consequences of the intrinsic system dynamics and are discussed in detail in Sec.~\ref{sec:g}. Focusing here only on the peaks, a quite general \cite{Keeler2005} interpretation of a peak at frequency $(\omega_m, \omega_n)$ in the coordinate plane $(\omega_t,\omega_\tau)$ is that a signal was evolving with frequency $\omega_\tau = \omega_n$ in the time between the two pulses ($\tau$), and then was transferred by frequency $\omega_t = \omega_m$ as a result of its interaction with the second pulse. These frequency transfers arise due to nonlinear processes, and multiple peaks on the same horizontal line indicate that a signal can be transferred to different frequencies by different processes. 

By analogy with nonlinear optics, the nonlinear response can be expressed schematically as 
\begin{equation}
F(t,\tau) = \chi^{(1)} \! \otimes \! E_\tau (t) + \chi^{(2)} \! \otimes \! E_\tau^2 (t) + \chi^{(3)} \! \otimes \! E_\tau^3(t) + \dots, \nonumber
\label{eq:nl}
\end{equation}
where causality is obeyed. The peaks in the 2D frequency plane may then be classified as different wave-mixing processes, where the power of $E$ gives the number of waves involved (i.e.~the order of the nonlinear process) and hence the corresponding response function, \(\chi^{(n)}\). In keeping with this use of $E$ as the basis for an order-by-order analysis of the nonlinear response, henceforth we measure driving strength by the field rather than the fluence. The dominant feature of the spectrum in Fig.~\ref{fig:spec_decomp}(a) is the presence of two lines of peaks at $\omega_t = \omega_{\rm out}$ and \(\omega_{\rm in}\) and four lines at $\omega_\tau = \pm \omega_{\rm out}$ and \( \pm \omega_{\rm in}\). The splitting of these two frequencies is the fundamental consequence of strong hybridization in the magnetophononic model, and it increases the peak count in all of the characteristic 2DCS processes from a single peak to clusters of two, four, or six peaks. Additional vertical features visible over a significant fraction of the $\omega_\tau$ range appear at \(\omega_t = \omega_{\rm ube}\), the upper edge of the bitriplon band, and at the DF \(\omega_t = \omega_{\rm df}\). All these descriptive statements are also true of the phonon-number spectrum in Fig.~\ref{fig:spec_decomp}(b), except with a significant drop in the dominance of the  $\omega_t = \omega_{\rm out}$ and \(\omega_{\rm in}\) lines, and hence a relative enhancement in the visibility of many (but certainly not all) of the other features.

\subsubsection{Second order}

While it is often stressed that the second-order nonlinear response vanishes in an inversion-symmetric system, this statement applies to the electric-dipole response, but neither to the magnetic sector nor to the magnetophononic problem, where inversion symmetry is broken by the coupling of the driven IR phonon to the spin interaction term. Both the DF and the three SFs are parts of the second-order response, \(\chi^{(2)}\), which one may verify by showing that both the maximal and integrated intensities of each peak scale according to \(E_{0}^{2}\) at low $E_0$. We defer this demonstration, and a discussion of nonlinear departures from the perturbative scaling form, to Sec.~\ref{sec:E}. Four DF peaks appear where the \(\omega_t = \omega_{\rm df}\) line crosses the lines $\omega_\tau = \pm \omega_{\rm out}$ and \( \pm \omega_{\rm in}\), with their intensities dependent on the (non-)rephasing nature of the transfer process. Four SF peaks appear around \(\omega_t = 2\omega_{0}\), where the SFs cross with \(\omega_\tau = \omega_{\rm out}\) and $\omega_{\rm in}$; although six such peaks might be anticipated, processes leading to peaks at \((2\omega_{\rm out}, \omega_{\rm in})\) and \((2\omega_{\rm in}, \omega_{\rm out})\) are not possible with only two-wave mixing \cite{Mukamel1999}. A further second-order response feature, generally given the name Terahertz Rectification (TR) in the condensed-matter context, appears at frequencies $\omega_\tau = \pm \omega_{\rm out}$ and \( \pm \omega_{\rm in}\), on the vertical line \(\omega_t = 0\). TR processes are similar to DF ones, except in that they originate from a difference between identical frequencies. 

\subsubsection{Third order}

The primary features of the third-order response, \(\chi^{(3)}\), carry the historical names 2Q, NR, PP, and R, and contribute a significant  fraction of the physical information added by the 2DCS spectrum \cite{Liu2025}. Their extraction from different terms (different time-orderings) in the third-order susceptibility is a standard exercise that can be found in a number of textbooks \cite{Mukamel1999,Hamm2012}. All generally appear on the vertical line(s) where $\omega_t$ is equal to the primary resonant frequency or frequencies of the system, and hence in the magnetophononic model are all split into one, two, or three peak-pairs (Fig.~\ref{fig:spec_decomp}). 

The 2Q response is the fingerprint of second-order nonlinear processes arising from the initial pulse alone, and so this six-peak cluster again reflects the sum frequencies. The NR peaks are generally the strongest third-order response, and like the R peaks arise when both pulses excite the system in the same way, meaning that the second pulse creates a nonequilibrium population that is then changed to a superposition (``coherence'') \cite{Liu2025}. In the magnetophononic model, the NR and R peaks form two relatively intense squares at $(\omega_t,\omega_\tau) = (\omega_{\rm out}, \pm \omega_{\rm out})$, $(\omega_{\rm in}, \pm \omega_{\rm out})$, $(\omega_{\rm out}, \pm \omega_{\rm in})$, and $(\omega_{\rm in}, \pm \omega_{\rm in})$. In the R square, we find in addition an antidiagonal intensity streak at $\omega_t = - \omega_\tau$, which starts (for this choice of $\omega_0$) when both frequencies lie at the lower edge of the bitriplon band and terminates where both are equal to $\omega_{\rm in}$. This streak is also a feature of the third-order response, whose origin and significance we explore in detail in Sec.~\ref{sec:g}C. The PP response arises when a nonequilibrium population is created by the first pulse alone, whence its appearance at $\omega_\tau = 0$, and its transfer to $\omega_{\rm out}$ or $\omega_{\rm in}$ by the second pulse causes the double-peak structure observed in both panels of Fig.~\ref{fig:spec_decomp}. Finally, the peaks appearing next to the PP ones at $(\omega_{\rm out}, - \omega_{\rm df})$ and $(\omega_{\rm in}, \omega_{\rm df})$ are similar third-order processes where the effect of the first pulse involves the difference frequency.  As for the second-order peaks, we observe \(E_{0}^{3}\) intensity scaling for all of the third-order peaks at sufficiently low $E_0$ (Sec.~\ref{sec:E}).  

Despite the fact that $q$ is inherently linear in the phonon operator and $n_{\rm ph}$ inherently bilinear, we observe by comparing the two panels of Fig.~\ref{fig:spec_decomp} that the 2DCS spectra of both $q$ and \(n_{\rm ph}\) contain every peak at each order. This can be ascribed schematically to the fact that the feedback term from the spin sector, $g [U(t) + V(t)]$, appears in the equations of motion for both the linear and bilinear phonon expectations. The result is that the spectra of both quantities have the same frequency content, only with different peak intensities, and in fact this situation was also evident in the pump-probe spectra \cite{demazure2025}. More specifically, $\tilde{n}_{\rm ph,NL}(\omega_t,\omega_\tau)$ in Fig.~\ref{fig:spec_decomp}(b) has more intense second-order features, such as the TR and DF peaks, whereas the relative intensity of its third-order peaks is generally lower. Most notably, the R streak that is so clear in $\tilde{q}_{\rm NL}(\omega_t,\omega_\tau)$ [Fig.~\ref{fig:spec_decomp}(a)] is in essence completely invisible in $\tilde{n}_{\rm ph,NL}(\omega_t,\omega_\tau)$, which can be read as a consequence of the very much weaker R peaks in this spectrum (the vertical \(\omega_t = \omega_{\rm out}\) line is almost absent here and the \(\omega_t = \omega_{\rm in}\) line much weaker). While both spectra are useful for targeting specific response features, and \(\tilde{n}_{\rm ph, NL} (\omega_t,\omega_\tau)\) is more readily accessible in experiment, here we will focus primarily on $\tilde{q}_{\rm NL}(\omega_t,\omega_\tau)$ because of its more uniform coverage of all the nonlinear peaks. 

We close our qualitative comments by remarking briefly on the response obtained for longer driving pulses. In App.~\ref{app:pw} we show what happens as we change the pulse length to $n = 12$ for the same set of parameters as in Fig.~\ref{fig:spec_decomp}. In the time domain, such long pulses can obscure the visual fingerprints of the sub-cycle case due to the destructive interference of phononic feedback in antiphase to the ongoing driving \cite{demazure2025}. However, we observe in Fig.~\ref{fig:spec_decomp_lp} that all the nonlinear response features are present in the 2DCS spectrum, albeit with a generalized shift of weight out of the sharp $\omega_{\rm out}$ lines and into the broad $\omega_{\rm in}$ lines. The loss of weight at $\omega_{\rm out}$ is largely a consequence of the sharper frequency distribution within the longer pulse, which for the parameters chosen leads to weaker driving so far from $\omega_0$. However, the same nonlinear (mode-coupling) processes are at work as in the short-pulse case, meaning that energy is still transferred throughout the excitation spectrum in the same way.

\section{Quantitative Analysis of 2DCS}
\label{sec:td}

Following the conventional understanding of 2DCS features (Sec.~\ref{sec:mm}), any contributions from truly nonresonant frequencies should be neglible and any intrinsic dynamics we observe should be a consequence of processes taking place at frequencies inherent to the magnetophononic system. By contrast, the presence of the horizontal and vertical lines in Fig.~\ref{fig:spec_decomp}, most notably at \(\omega_{\rm out}\) and \(\omega_{\rm in}\), would imply that excitations with a continuous range of nonresonant initial frequencies are present in the system.  We will demonstrate that these lines do not reflect excitation continua, but rather are extrinsic consequences of two primary issues. The first of these is the sharp data edges in time, which mandate many Fourier components for an accurate representation, and the second lies in the generic shape of 2DCS peaks.

Considering first the sharp leading edges of the data square, the times $t = 0$ (or $\tilde{t} = 0$) and $\tau = 0$ are not defined precisely in experiment, or in our numerical experiment, because of the finite pulse widths, and hence some artifacts from these edges are to be expected.  Other than the pulse width, the vertical edge at $t = 0$ (or $\tilde{t} = 0$) in Fig.~\ref {fig:2dts_time_domain_2d} is a real consequence of the rapid excitation of the phononic system by the incident light pulses. This contributes to the horizontal lines in the same way that a large $\omega = 0$ peak appeared, and obscured low-frequency features such as $\omega_{\rm df}$, in the pump-probe spectra \cite{demazure2025}. Nevertheless, it is a valid physical question to separate the response of the system into different time ranges, in order to investigate the evolution of energy between the different nonlinear coupling channels. For this we will begin by introducing a windowing treatment that suppresses the initial transients in order to focus on the medium- and long-time post-pulse oscillations, and then turn to a procedure for performing the 2D FT in a sliding time window.

The horizontal data edge at $\tau = 0$ is not a real physical effect, but rather purely a consequence of the data display. This very abrupt step is primarily responsible for the strong vertical lines in Fig.~\ref{fig:spec_decomp} and we will apply a rounding window in order to suppress these artificial effects. While one might consider removing this step simply by including data from negative $\tau$, meaning that the pulses arrive in the opposite order, in fact Fourier-transforming this symmetrized data removes the phase information that specifies the difference between the rephasing and nonrephasing quadrants. Thus we follow the standard procedure of considering the data square obtained from Fig.~\ref{fig:2dts_time_domain_2d}(d) but removing the resulting artifacts.

\begin{figure}[t]
\includegraphics[width=\linewidth]{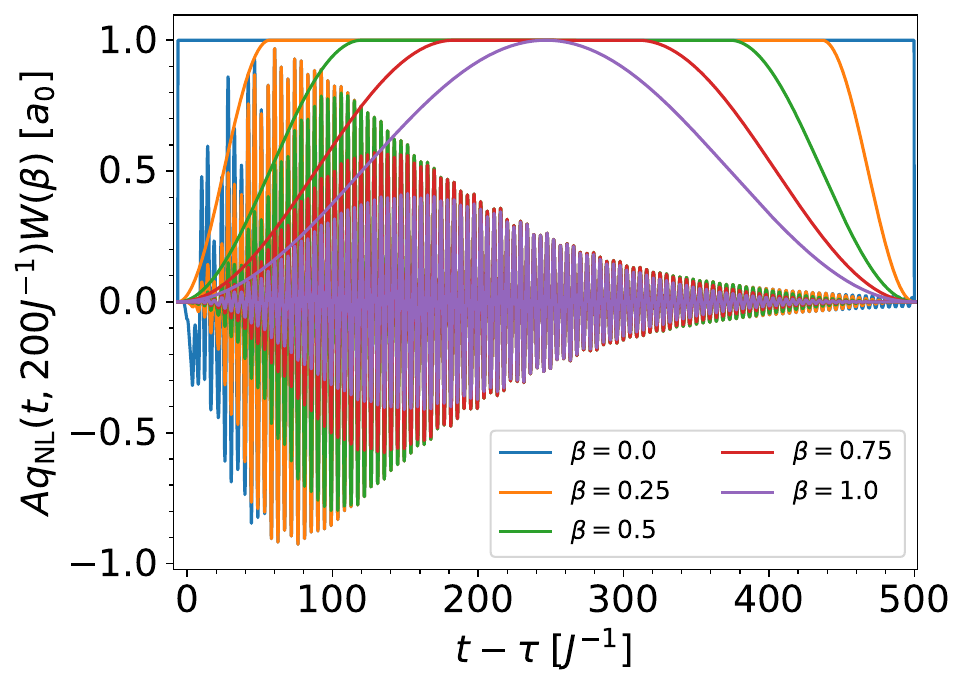}
\caption{{\bf Data windows for Fourier transformation.} Real-time data for $q_{\rm NL} (t,\tau)$, computed with $\omega_0 = 1.7J$ and $g = 0.5J$, multiplied by Tukey window functions $W(\beta)$ with $\beta = 0$, 0.25, 0.5, 0.75, and 1.0. The time range is $0 \le t \le T$ with $T = 500/J$, the fixed value of $\tau$ is $200/J$, and the constant multiplying the intensity is $A = 1.5 \times 10^4$.}
\label{fig:ftwindow}
\end{figure}

Turning to the second contribution to the appearance of horizontal and vertical lines, a four-ridged peak aligned along the $\omega_t$ and $\omega_\tau$ axes is in fact the generic form of the 2DCS response function. As we show below, this is a straightforward consequence of performing two 1D Fourier transforms for excited states with a finite lifetime, $\delta$. We will apply this insight to devise a means of further suppressing the line intensities arising due to broadening effects, which can be used to focus on intrinsic contributions to the formation of continuous streaks in 2DCS spectra.

\begin{figure}[t]
\includegraphics[width=\linewidth]{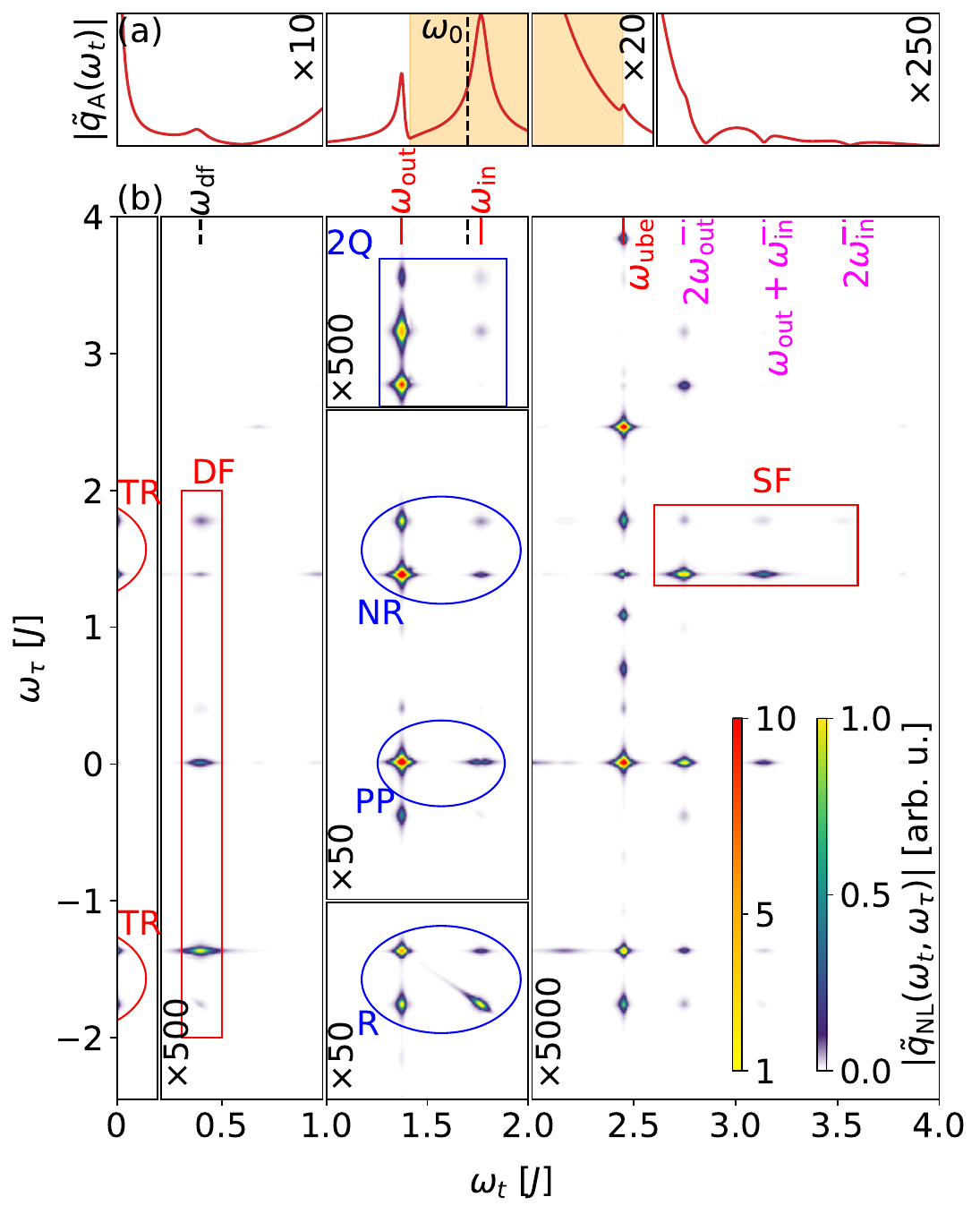}
\caption{{\bf 2DCS spectrum displaying only intrinsic dynamics.} (a) Phonon displacement spectrum, $\tilde{q}(\omega_t)$, obtained from a pump-probe protocol with $E_0 = 0.02 \omega_0$, $\omega_0 = 1.7J$, and $g = 0.5J$ \cite{demazure2025}. Beige coloring marks the continuum of bitriplon energies. (b) FT of $q_{\rm NL} (t,\tau)$ using Tukey window functions with $\beta = 0.25$ and $T = 1000$ in both $t$ and $\tau$. Because the different peak clusters correspond to quite different physical processes, it is to be expected that their intensities span a very wide range, and here $\tilde{q}_{\rm NL} (\omega_t,\omega_\tau)$ is shown on a variable linear scale that assures the visibility of features in every region of the spectrum. Red labels indicate the second-order and blue labels the third-order nonlinear response features.}
\label{fig:realqspectrum}
\end{figure}

\subsection{Time Windowing}

As noted in Sec.~\ref{sec:mm}, 2DCS spectra in the form of Fig.~\ref{fig:spec_decomp} are appropriate for qualitative purposes such as identifying peak positions in 2D frequency, but for a more quantitative analysis of peak shapes and intensities it is necessary to remove data-format and FT artifacts. To suppress the effects of the data edges, we apply a windowing technique using separate Tukey windows in both $t$ and $\tau$. The Tukey window is a cosinusoidal increase [$W(\beta) = [1 - \cos (\beta t/T)]/2$] from 0 to 1 at the start of the dataset, followed by a flat top and an equivalent decrease at the end (defined as $t = T$); between the limits of the box ($\beta = 0$) and the pure cosine ($\beta = 1$), shown in Fig.~\ref{fig:ftwindow} for a data square with $T = 500$, the figure of merit for physical analysis is the actual switch-on or switch-off time, $\beta T$.

Before quantifying the effects of the window-width parameter, in Fig.~\ref{fig:realqspectrum} we show an example of the 2DCS spectrum obtained by applying a double Tukey window with $\beta = 0.25$ that rounds the edges of our standard data square, which we take to be $0 \le t,\tau \le 1000/J$. This makes very clear that the dominant contributions to the horizontal and vertical lines are indeed artificial, in the sense that most of their intensity arises only from the data edges, and is not part of the intrinsic nonlinear dynamics. Removal of these lines from the 2DCS spectrum results in very well defined peaks at the energetic positions corresponding to the expected nonlinear processes (Sec.~\ref{sec:mm}C), and indeed at additional positions. We will analyze the physical properties revealed by such a spectrum in detail in Sec.~\ref{sec:g}.

Quite generally, the 2DCS spectrum contains contributions from very different nonlinear processes, whose intensities differ massively, to the extent that it is not necessarily meaningful to analyze these on a single intensity scale. In an attempt to illustrate the peak shapes in each cluster while retaining the cluster juxtaposition of Fig.~\ref{fig:spec_decomp}, we show the data in Fig.~\ref{fig:realqspectrum} with a variable multiplicative constant and two separate linear color scales. Later we will focus primarily on the individual peak clusters, each of which represents one family of nonlinear processes, and will normalize the cluster spectra to unity at the strongest peak.

\begin{figure}[p]
\includegraphics[width=\linewidth]{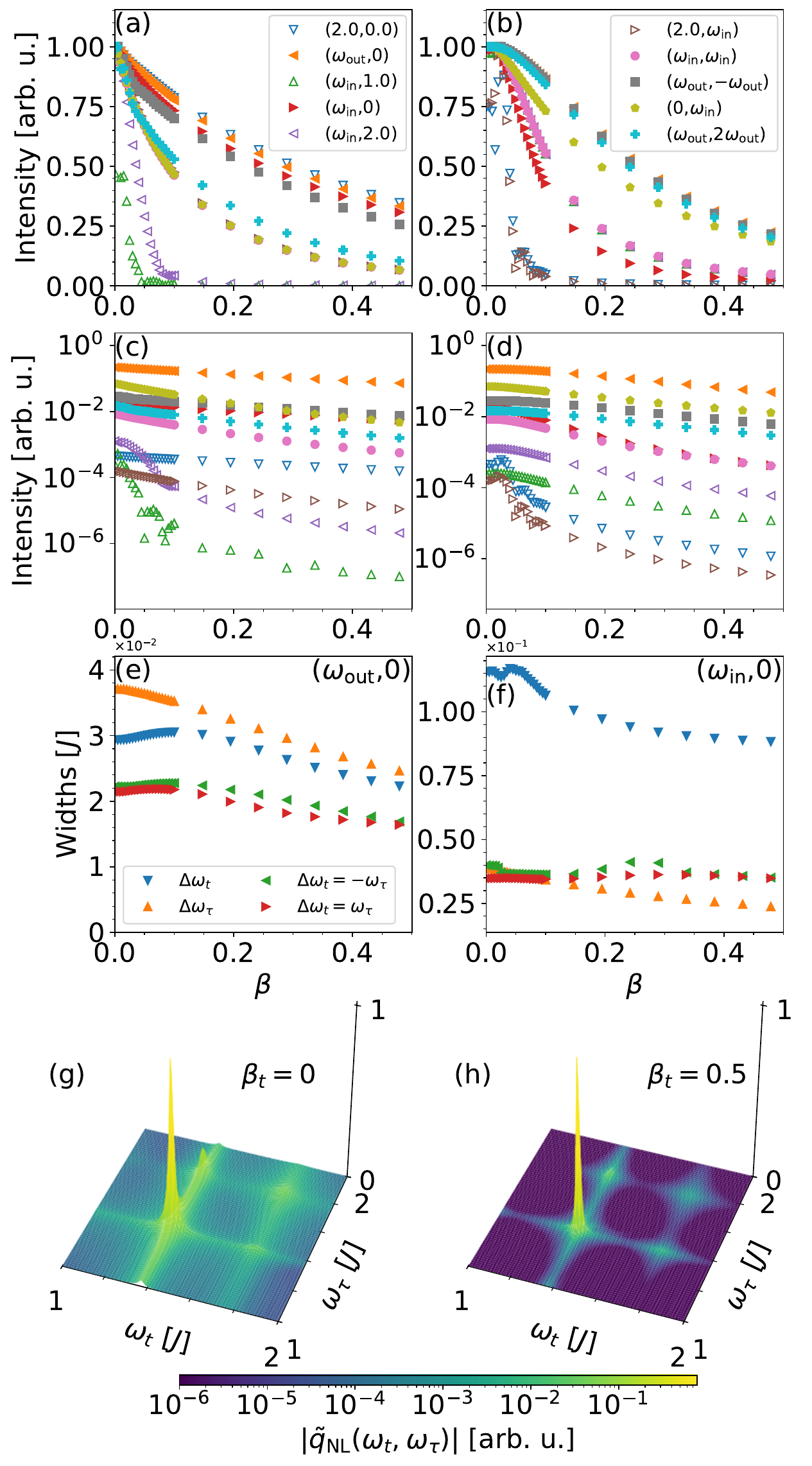}
\caption{{\bf Modification of the 2DCS spectrum by windowing the edges of the data square.} (a) Variation of selected 2DCS peak and line intensities under the application of Tukey windows of variable width $\beta$ in the $\tau$ direction only. (b) Intensity variation obtained with Tukey windows in the $t$ direction only. The legends in panels (a) and (b) list all the peak (solid symbols) and line intensities (open symbols) shown in panels (a-d).  All intensities are normalized to unity at $\beta = 0$. (c) Variation of the PP and R peak and line intensities under the application of Tukey windows of width $\beta$ in the $\tau$ direction only. (d) Peak and line intensity variation obtained with Tukey windows in the $t$ direction only. (e) Horizontal, vertical, and diagonal peak widths obtained for the  ($\omega_{\rm out},0$) PP peak with Tukey windowing in $\tau$ only. (f) Peak widths obtained for the  ($\omega_{\rm in},0$) PP peak with Tukey windowing in $t$ only. (g) Three-dimensional representation of the R square within the 2DCS spectrum computed with no window in $t$ and a $\beta = 0.05$ Tukey window in $\tau$. (h) R square computed with $\beta = 0.5$ Tukey windows in both $t$ and $\tau$.}
\label{fig:tukeywindow}
\end{figure}

To gauge the effects of different window parameters on the 2DCS spectrum, we first consider the intensities of a number of different peaks and lines in the presence of a Tukey window of width $\beta$ applied only in the $\tau$ direction [Fig.~\ref{fig:tukeywindow}(a)] and only in the $t$ direction [Fig.~\ref{fig:tukeywindow}(b)]. At fixed $E_0$, one obtains the same results by considering integrated peak intensities or the intensities at a fixed value of ($\omega_\tau$, $\omega_t$), so for convenience in line comparisons we choose the latter in this section. Although we find considerable quantitative variations among the different 2DCS peaks, the qualitative properties we highlight here and below can be regarded as generic. We observe that applying any Tukey window (i.e.~with $\beta >0$) in the $\tau$ direction reduces the intensities of the peaks and lines in the FT [Fig.~\ref{fig:tukeywindow}(a)], as would be expected when truncating the signal (Fig.~\ref{fig:ftwindow}).  In the $t$-direction, there is an effective timescale for the magnetophononic physics to build up to its full effect, which is governed by the transfer of phonon energy to the spin system \cite{yarmo23}. In Fig.~\ref{fig:tukeywindow}(b) we observe that Tukey windows with a short rise time have a minimal effect on the peak and line intensities, because they suppress none of the signal in 2D time space (Fig.~\ref{fig:ftwindow}), and one may read that this timescale is around $40/J$, which corresponds to $\beta = 0.04$ for the width of our data square ($T = 1000/J$). One may define this value as an effective Tukey window width in $\tau$ that removes the unphysical data step in the conventional one-quadrant procedure for displaying and Fourier-transforming 2D time data. We comment in addition that the intensities of the $\omega_{\rm in}$ peaks in different clusters fall much more rapidly with $\beta$ when a window is applied in the $t$ direction than do the $\omega_{\rm out}$ intensities, whereas the decrease is much more similar for windowing in $\tau$, and we return to this contrast below.

For further quantitative analysis, we choose as representative nonlinear processes the two PP peaks at ($\omega_{\rm out},0$) and ($\omega_{\rm in},0$), and study the intensities of the horizontal and vertical lines around these peaks by selecting the points ($\omega_{\rm in},1.0$) and $(2.0,0)$. In Figs.~\ref{fig:tukeywindow}(c) and \ref{fig:tukeywindow}(d) we observe again that applying any Tukey window in $\tau$ reduces both the peak and line intensities (shown respectively by the solid and open symbols), whereas the effect in $t$ sets in only above $\beta = 0.04$. By displaying the intensities on a logarithmic scale, we find that the line intensities fall largely into two categories, depending on the peak and the windowing direction. For some, the line intensities scale with the peak intensities, indicating that, while the lines are certainly suppressed, the Tukey windowing process is not actually improving the peak visibility for a particular line segment in 2D frequency space. By contrast, other lines are suppressed very strongly with $\beta$, indicating that their intensities have very strong contributions from the data edges; removing these contributions leads to a dramatic improvement in the visibility of all intrinsic features in the spectrum, and we will make use of this effect in what follows.

Turning to the effects of windowing on 2DCS peak widths, in Figs.~\ref{fig:tukeywindow}(e) and \ref{fig:tukeywindow}(f) we show the four different full widths at high-maximum height (FWHM) of the PP peaks, ($\omega_{\rm out},0$) and ($\omega_{\rm in},0$), namely in the horizontal ($\omega_t$), vertical ($\omega_\tau$), and diagonal directions ($\omega_t + \omega_\tau$ and $\omega_t - \omega_\tau$), choosing the latter to ascertain whether the former are dominated by data-edge effects alone. The relative sizes of these four widths will be analyzed for a wider array of 2DCS peaks in Sec.~\ref{sec:td}C. At the ($\omega_{\rm out},0$) peak we find a result we will see is somewhat generic, that the horizontal and vertical widths exceed the diagonal ones, which indicates a partial role for data-edge effects; regarding the influence of $\beta$, a full cosine window can reduce the horizontal or vertical widths, the latter by up to a factor of two, but the diagonal widths show that the peaks sharpen only rather slightly. At the ($\omega_{\rm in},0$) peak we find that the vertical width is unaffected by the presence of a line in the spectrum, whereas the much larger horizontal width shows a noticeable data-edge effect. From these results we deduce that the Tukey window has a rather minimal influence on the intrinsic dynamics at the level of decay times, and that its effect is rather to modify the nature of the tails of the intensity distribution. To show this effect most clearly, we compare the visibility of the four R peaks with only the minimal ($\beta = 0.05$) Tukey window in $\tau$ [Fig.~\ref{fig:tukeywindow}(g)] and with $\beta = 0.5$ Tukey windows in both $t$ and $\tau$ [Fig.~\ref{fig:tukeywindow}(h)].

\begin{figure*}[t]
\includegraphics[width=0.96\linewidth]{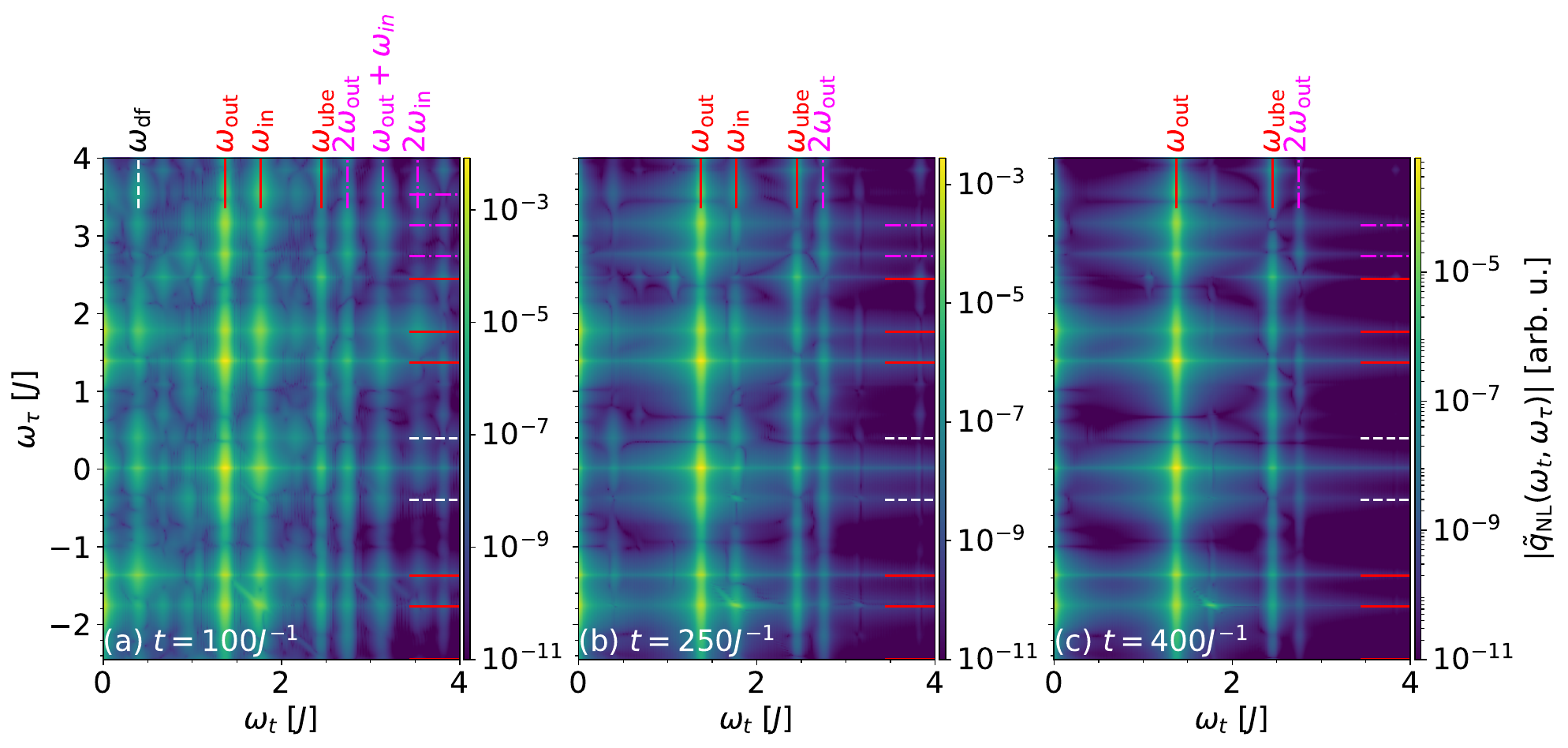}
\caption{{\bf 2DCS spectra with a sliding $t$ window.} FT of $q_{\rm NL} (t,\tau)$ obtained by applying a sliding, single-cycle cosine window of width $200/J$ in the $t$ direction; the $\tau$ direction is treated with a $\beta = 0.1$ Tukey window. We draw attention to the weakening of the horizontal line intensities and the loss of both the vertical and horizontal lines related to $\omega_{\rm in}$, whereas those dependent on $\omega_{\rm out}$ persist over the same timescale.}
\label{fig:slidingwindow}
\end{figure*}

Clearly the peak intensities in the 2DCS spectrum decline when a window is applied, the factor of four between Figs.~\ref{fig:tukeywindow}(g) and \ref{fig:tukeywindow}(h) being a case in point, and become rather small when a full cosine window removes much of the early-time intensity (Fig.~\ref{fig:ftwindow}). Because it is not guaranteed that all nonlinear processes develop in the same way as the system is driven, the relative intensities between groups of peaks no longer have a clear meaning. However, applying specific Tukey windows allows a definitive pathway for the analysis of artifacts and the isolation of the intrinsic response. Some horizontal and vertical lines will still appear in the datasets to follow, where some of the intrinsic features would otherwise be invisible, but they will not affect our analysis of the dynamics.

In the remainder of this article we apply $\beta = 0.1$ Tukey windows in both $t$ and $\tau$ as a standard that eliminates data-edge effects (short-time transient signals) without suppressing any of the intrinsic dynamics, by which is meant the excitations of the magnetophononic system that persist over timescales on the order of $1/\gamma_{\rm s}$. In this we profit from the ability to set narrow linewidths in our calculations and obtain many orders of magnitude between our peak intensities and the numerical noise floor, enabling a quantitative analysis of 2DCS physics. This approach may certainly differ from the present state of the art in 2DCS experiments, where signal-to-noise ratios are two to three orders of magnitude and it is important to preserve every coherent contribution to the peak intensities. In Sec.~\ref{sec:qmat} we discuss one experimental application of our considerations.

\subsection{Sliding Time Window}

One of the primary goals of our 2DCS study is to investigate the time-evolution of nonlinear phenomena, specifically the rates at which excitations that are the consequence of different nonlinear processes both form and decay. The use of a sliding FT window for this purpose is common practice in the experimental community, and we will discuss the physics revealed by this approach in Sec.~\ref{sec:g}. Here we provide the technical details, using our experience with Tukey windows (Sec.~\ref{sec:td}A) to avoid introducing window artifacts. In general the Fourier transform of a Tukey window is a modified Bessel function, in which all harmonics beyond $\beta T$ vanish as $\beta \rightarrow 1$, and hence artifacts are minimized by applying a cosine window.

\begin{figure*}[t]
\includegraphics[width=\linewidth]{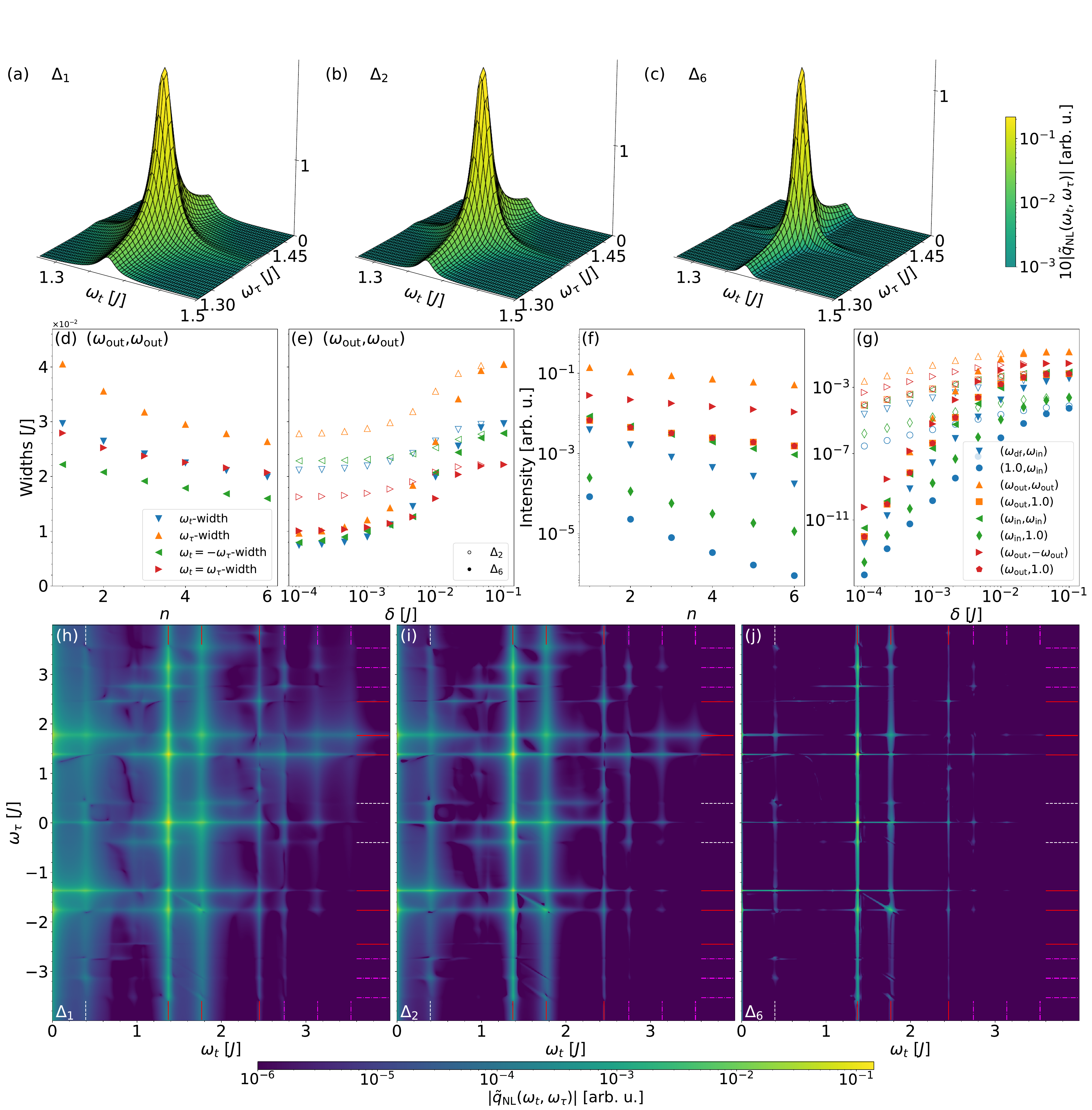}
\caption{{\bf Differencing method to improve peak visibility.} (a-c) Shape of a single 2DCS peak, obtained from a standard FT of $q_{\rm NL} (t,\tau)$, denoted $\Delta_1$ (a), by taking a single difference ($\Delta_2$) with $\delta = 0.01 J$ (b), and by taking $\Delta_6$ with $\delta = 0.01 J$ (c). (d) Horizontal, vertical, and diagonal peak widths shown as functions of $n$ at fixed $\delta = 0.01J$. (e) Horizontal, vertical, and diagonal peak widths shown as functions of $\delta$ at fixed $n = 2$ and 6. (f) Peak and line intensities shown as functions of $n$ at fixed $\delta = 0.01J$. (g) Peak and line intensities shown as functions of $\delta$ at fixed $n = 2$ and 6. (h-j) Complete 2DCS spectrum obtained by applying standard Tukey windows in $t$ and $\tau$ (h), by taking one difference (i), and by taking the quantity $\Delta_6$ (j).}
\label{fig:deltadiff}
\end{figure*}

The optimal width of this single-period cosine window is a compromise between short times that allow one to resolve the dynamics and long times that minimize window effects. We restrict our considerations of the  time-dependent dynamics to a sliding window in $t$ only, treating the $\tau$ data with our standard $\beta = 0.1$ Tukey window that smooths the edges of the dataset (Sec.~\ref{sec:td}A). Such a broad window is equivalent to summing the dynamics at all inter-pulse timescales. In Fig.~\ref{fig:slidingwindow} we show full 2DCS spectra obtained at three different times by this technique.

Qualitatively, the three spectra reveal significant changes that can be traced to two factors. At the technical level, the horizontal lines of intensity at all $\omega_\tau$ values become significantly weaker as the cosine window in $t$ cuts out the high-intensity initial transients to leave only the long-lived dynamics; by contrast, the vertical lines remain constant because of the fixed window in $\tau$. At the physical level, it is evident [Fig.~\ref{fig:slidingwindow}(c)] that half of the vertical lines disappear at longer times, doing so even before the diagonal streaks; these are the lines associated with peaks at the frequency $\omega_{\rm in}$, and those involving $\omega_{\rm in}$ as part of a sum or difference. We defer a quantitative analysis of this observation to Sec.~\ref{sec:g}D. 

\subsection{Quasiparticle Lifetimes}

If the initial pulse establishes an oscillatory mode at frequency $\omega_n$ and the second pulse transfers the excitation by $\omega_m$, Fourier transformation of $\tilde{t} = t - \tau$ and $\tau$ to $\omega_t$ and $\omega_\tau$ gives the form
\begin{eqnarray}
\tilde{q} (\omega_t,\omega_\tau) & = & \! \int_0^\infty \!\!\! d \tilde{t} \! \int_0^\infty \!\!\! d \tau \, e^{i(\omega_t + i\delta) \tilde{t} + i(\omega_\tau + i\delta) \tau - i \omega_n \tau - i \omega_m \tilde{t}} \nonumber \\
& = & \frac{-1}{(\omega_t - \omega_m + i \delta)(\omega_\tau - \omega_n + i \delta)}.
\end{eqnarray}
We remark that this function is not a Lorentzian. It has the shape of a four-ridged peak, shown in Fig.~\ref{fig:deltadiff}(a), whose width is notably greater in the $\omega_t$ and $\omega_\tau$ directions than in the $\omega_t + \omega_\tau$ and $\omega_t - \omega_\tau$ directions. It also has the property that the modulus of $\tilde{q}$ at any value of $(\omega_t, \omega_\tau)$ increases when $\delta$ becomes smaller. For our primary goal of characterizing maximally prominent peaks, this lends itself to a subtraction technique whereby the difference function $\tilde{q}_{\delta_1} (\omega_t,\omega_\tau) - \tilde{q}_{\delta_2} (\omega_t,\omega_\tau)$, with $\delta_2 > \delta_1$, has ridges that are weaker relative to the remaining peak height, as illustrated in Fig.~\ref{fig:deltadiff}(b). To the extent that the ridges contribute to the horizontal and vertical lines in the FTs of Fig.~\ref{fig:spec_decomp}, this differencing process reduces the relative ridge intensities and thereby increases the visibilities of the different 2DCS peaks.

This insight can be applied to the output of our calculations, or indeed of any experimental pump-pump-probe data. We define the quantity 
\begin{equation}
\Delta_{2} = \big| \mathcal{F}[S(t,\tau)] \big| - \big| \mathcal{F}[S(t,\tau)e^{-\delta (t+\tau)}] \big|, 
\end{equation}
where $S(t,\tau)$ is the complex signal in the 2D time plane and the parameter $\delta$ can be considered as an additional multiplicative damping term that augments the intrinsic damping of the system. Although one would like to devise an iterative procedure to improve the peak visibility by multiple applications of this differencing process, the difference function involves two absolute values and hence does not admit a well defined back-transformation to 2D time space in order to construct the next step. However, one may emulate the effect of multiple steps by constructing the higher differences 
\onecolumngrid
\begin{align}
\Delta_{3} & = \big| \mathcal{F}[S(t,\tau)] \big| - 2 \big| \mathcal{F}[S(t,\tau)e^{-\delta (t+\tau)}] \big|
                               + \big| \mathcal{F}[S(t,\tau)e^{-2\delta (t+\tau)}] \big|,  \nonumber  \\
\Delta_{4} & = \big| \mathcal{F}[S(t,\tau)] \big| - 3 \big| \mathcal{F}[S(t,\tau)e^{-\delta (t+\tau)}] \big|
                               + 3 \big| \mathcal{F}[S(t,\tau)e^{-2\delta (t+\tau)}] \big| - \big|\mathcal{F}[S(t,\tau)e^{-3\delta (t+\tau)}] \big|,  
                               \nonumber \\
\Delta_{5} & = \big| \mathcal{F}[S(t,\tau)] \big| - 4 \big| \mathcal{F}[S(t,\tau)e^{-\delta (t+\tau)}] \big|
                               + 6 \big| \mathcal{F}[S(t,\tau)e^{-2\delta (t+\tau)}] \big| - 4 \big| \mathcal{F}[S(t,\tau)e^{-3\delta (t+\tau)}] \big|
                               + \big| \mathcal{F}[S(t,\tau)e^{-4\delta (t+\tau)}] \big|,  \nonumber \\
\Delta_{n} & = \dots,  \nonumber 
\end{align}
\twocolumngrid
\noindent
following the Pascal triangle. We note that in the transformation of numerical data some very small negative values can be generated, and these are set to zero. The intensity data for $n = 6$, shown in Fig.~\ref{fig:deltadiff}(c), make clear that the ridges become successively less prominent. 

Taking the example of the NR peak ($\omega_{\rm out},\omega_{\rm out}$), we show the $n$-dependent progression of the different peak widths in Fig.~\ref{fig:deltadiff}(d) and of the peak and line intensities in Fig.~\ref{fig:deltadiff}(f). We observe a systematic reduction in the widths of the four-ridged peaks, which is stronger in the $\omega_t$ and $\omega_\tau$ directions than in the diagonal ($\omega_t = \omega_\tau$) and antidiagonal directions ($\omega_t = - \omega_\tau$) [Fig.~\ref{fig:deltadiff}(d)]. While this overall sharpening improves the peak visibility relative to the horizontal and vertical lines, its selective nature is important because the horizontal and vertical widths contain additional (artificial) broadening whereas the diagonal widths should reflect only the physical linewidth. The overall loss of peak intensity [Fig.~\ref{fig:deltadiff}(f)] is a disadvantage of the differencing technique, but by comparing the peak intensities with those of selected points on the horizontal and vertical lines we demonstrate again an improvement in visibility. 

To determine the optimal value of $\delta$ for the differencing procedure, in Fig.~\ref{fig:deltadiff}(e) we show the dependence of the four peak widths on $\delta$ at fixed $n = 2$ and 6, and in Fig.~\ref{fig:deltadiff}(g) the $\delta$-dependence of the intensities for multiple peaks and lines. While the linewidth decrease tends to saturate at very small $\delta$, the intensity continues to fall dramatically, and with our numerical data we find that values $\delta \approx \gamma_{\rm s}$ present the optimal combination of appreciable width reduction with limited intensity loss, sharpening the peak while retaining its statistics. In all the panels of Fig.~\ref{fig:deltadiff} we show a $\delta$ analysis performed with no additional windowing of the data edges (Sec.~\ref{sec:td}A). 

We stress again that this technique can be applied to any kind of MDCS experimental data. Analytically, the lifetimes of the composite quasiparticles arising from nonlinear processes in the magnetophononic model are consequences of the two damping coefficients, \(\gamma\) and \(\gamma_{s}\). Not only the four peak widths at all of the different 2DCS peaks but also the intensities of the horizontal and vertical lines (which are governed in part by the peak widths in these directions), and the widths of these lines, are related to \(\gamma\) and \(\gamma_{s}\). In Sec.~\ref{sec:g} and App.~\ref{app:gamma} we will investigate how the effective quasiparticle lifetimes encoded in these widths vary for representative 2DCS peaks, and discuss the results using the terminology of ``homogeneous broadening.'' 

With this quantitative aim, in the remainder of the manuscript we do not apply any differencing methodology to our data. The reason for this is that, in our theoretical calculations, the data have no error, the peak widths are in the 1\% range, and our noise floor is at 10$^{-12}$. Thus we have no problem to identify 2DCS peaks, even those from very high-order processes. By contrast, we suggest the differencing procedure as an important contribution to identifying 2DCS peaks in potentially broad and noisy experimental data, where the visibility of peaks arising from certain nonlinear processes is important in establishing the relevant physics. 

\begin{figure*}[t]
\includegraphics[width=0.96\linewidth]{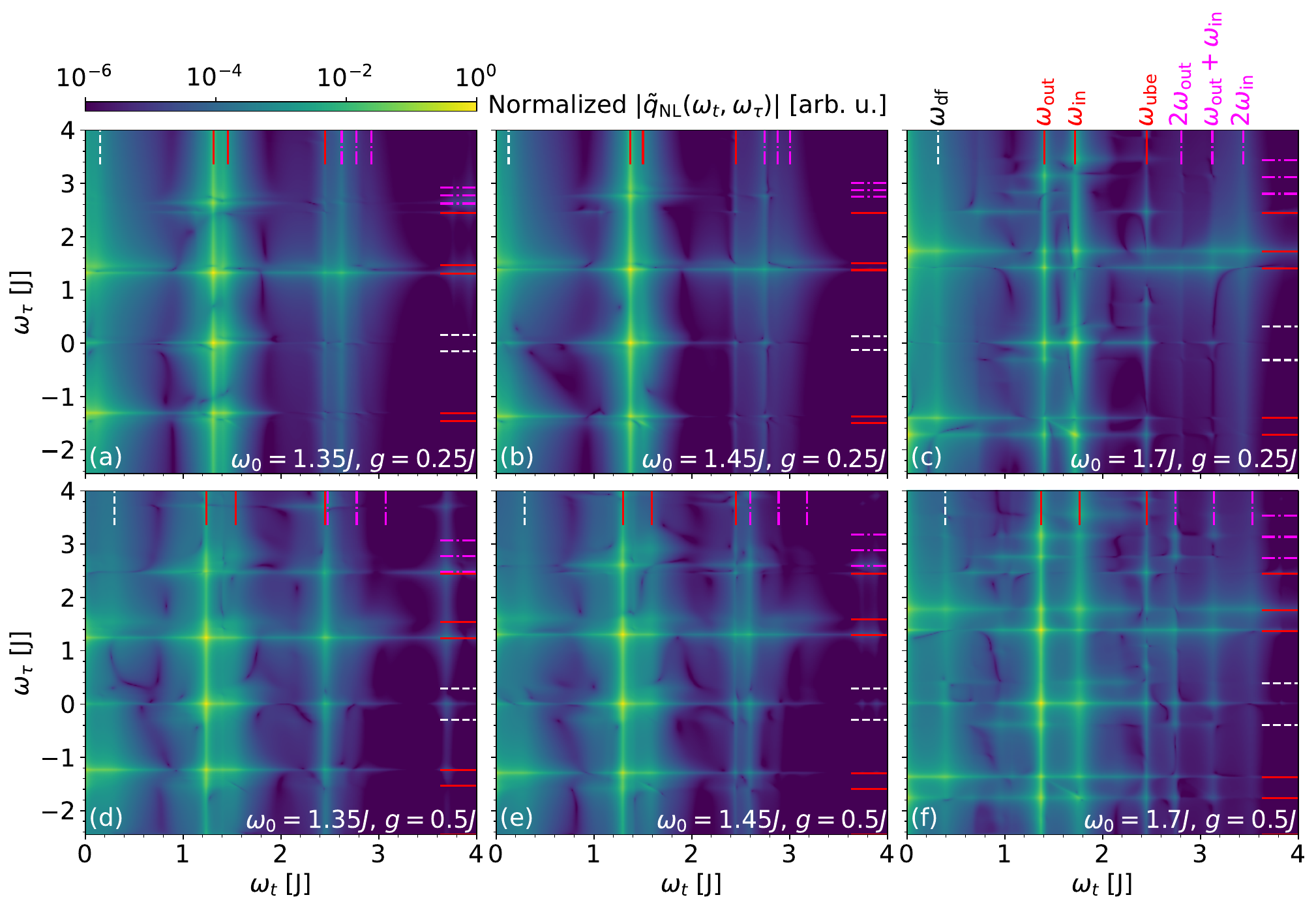}
\caption{{\bf Dependence of 2DCS spectrum on driven phonon frequency and spin-phonon coupling.} 2DCS spectra $\tilde{q}_{\rm NL}(\omega_t,\omega_\tau)$ calculated with \(\omega_{0} = 1.35J\) (a,d), \(1.45J\) (b,e), and \(1.7J\) (c,f) for couplings \(g = 0.25J\) (a-c) and $0.5J$ (d-f). All spectra are normalized to the highest value reached in any one and the line colors follow the convention of Fig.~\ref{fig:spec_decomp}.}
\label{fig:2dcs_3w0}
\end{figure*}

\section{Intrinsic nonlinear response}
\label{sec:g}

\subsection{Dependence on system parameters}

The evolution of magnetophononic excitation frequencies with the spin-phonon coupling ($g$) and the relative positions of the phonon and bitriplon energies (which we abbreviate $|\omega_0 - \omega_{\rm lbe}|$) has been analyzed in the pump-probe context \cite{demazure2025}. For quantitative purposes, we computed the 2DCS spectrum \(\tilde{q}_{\rm NL}(\omega_t,\omega_\tau)\) using the same four spin-phonon couplings, $g = 0.1J$, $0.3J$, $0.5J$, and $0.7J$, and the same driven phonon frequencies \(\omega_{0} = 1.35J\), $1.45J$, and $1.7J$ \cite{demazure2025}. For a qualitative illustration of the effects of $g$ and $\omega_0$, in Fig.~\ref{fig:2dcs_3w0} we add the value $g = 0.25 J$ and show the intensities on a logarithmic scale applying no windows. 

At any $\omega_0$, increasing $g$ leads to a much more intense nonlinear response over the entire spectrum, with a difference of three orders of magnitude between $g = 0.1J$ and $0.7J$. A first qualitative remark is that nonlinear features are nevertheless discernible even at modest $g$ values [Figs.~\ref{fig:2dcs_3w0}(a-c)]. At weak couplings ($g < 0.3J$) and driving fields, the TR peaks are the strongest nonlinear features, but increasing $g$ causes their intensities to be surpassed by those of the PP and NR peaks with $\omega_t = \omega_{\rm out}$. The intensities of features on the line \(\omega_t = \omega_{\rm in}\) are very weak at small $g$, but increase dramatically with \(g\) compared to those on the line \(\omega_t = \omega_{\rm out}\). At the two $g$ values shown in Fig.~\ref{fig:2dcs_3w0}, these features are only discernible on a logarithmic intensity scale at $g = 0.25J$, but become comparable to the strongest peaks in the spectrum at $g = 0.5J$.

Turning to the peak positions, the side length of the R and NR squares is determined by the DF, and it is clear that the stronger hybridization, and hence mutual repulsion, at larger $g$ creates larger squares (Fig.~\ref{fig:2dcs_3w0}). This effect is also visible in the DF being displaced to higher $\omega_t$ and in the SF and 2Q peaks becoming increasingly separated; as noted above, these separations are accompanied by increasing nonlinear intensities. In general, the DF is controlled by the frequency difference between the driven phonon and the peaks in the bitriplon density of states, which in one spatial dimension are found at the lower and upper band edges. However, when $\omega_0$ is placed close to a band edge, both linear and nonlinear magnetophononic effects are at their strongest \cite{yarmo23,demazure2025}, and here the DF is controlled largely by $g$. Figures \ref{fig:2dcs_3w0}(a,b) and \ref{fig:2dcs_3w0}(d,e) provide a clear illustration of the way in which the small splittings at weaker $g$ for phonon frequencies placed just outside or just inside the bitriplon band are boosted by $g$ alone.

\begin{figure*}[t]
\includegraphics[width=0.88\linewidth]{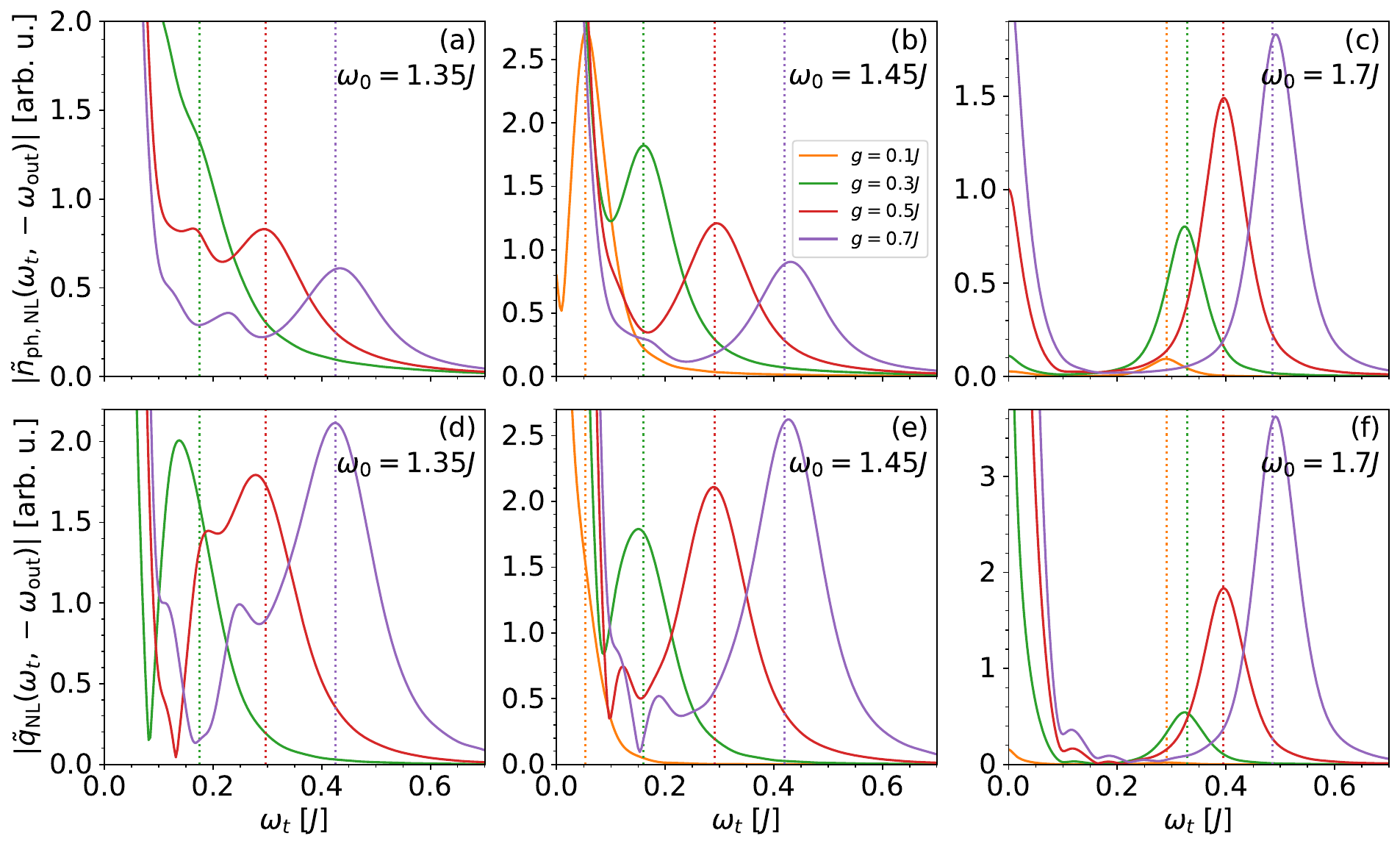}
\caption{{\bf Identifying difference-frequency peaks.} (a-c) Cuts through the 2DCS spectrum $\tilde{n}_{\rm ph,NL}(\omega_t,\omega_\tau)$ taken along the detection frequency, $\omega_t$, at excitation frequency $\omega_\tau = - \omega_{\rm out}$ for the three driving phonon frequencies \(\omega_{0} = 1.35J\) (a), \(\omega_{0} = 1.45J\) (b), and \(\omega_{0} = 1.7J\) (c). (d-f) The same cuts through the 2DCS spectrum \(\tilde{q}_{\rm NL} (\omega_t,\omega_\tau)\). Each panel shows the four spin-phonon coupling values \(g = 0.1J\), $0.3J$, $0.5J$, and $0.7J$. Difference frequencies estimated from conventional pump-probe spectroscopy are indicated by the dotted lines.}
\label{fig:low_g_visibility}
\end{figure*}

The effect of the high density of bitriplon states can be seen in the stronger nonlinear intensities at $\omega_0 = 1.35J$ and $1.45J$ [Figs.~\ref{fig:2dcs_3w0}(d,e)] compared with $\omega_0 = 1.7J$ [Fig.~\ref{fig:2dcs_3w0}(f)]. At the band-edge driving frequencies, most of the intensity is found in the TR peaks and in the peaks on the \(\omega_t = \omega_{\rm out}\) line, in fact regardless of whether the driven phonon lies inside or outside the bitriplon band. At small $g$, the \(\omega_t = \omega_{\rm in}\) line remains narrow and hence has an intensity similar to the \(\omega_t = \omega_{\rm out}\) line, whereas the peaks on this line become broad and relatively weak at large $g$. This contrast reflects again the embedding of the $\omega_{\rm in}$ response within the bitriplon band, which contributes an intrinsic damping absent at $\omega_{\rm out}$. When the driven phonon lies well inside the bitriplon band, the \(\omega_t = \omega_{\rm in}\) line is much stronger at small $g$, where little hybridization takes place with the lower band edge [Fig.~\ref{fig:2dcs_3w0}(c)], but at large $g$ the  \(\omega_t = \omega_{\rm out}\) line has become much more intense (albeit partly as a result of being narrower).

In general, the widths of the DF and SF peaks are determined by the width of the \(\omega_{\rm in}\) peak, making these broader at $\omega_0 = 1.35J$ and $1.45J$ and more clearly visible at $\omega_{0} = 1.7J$. The exception here is the sum frequency \(2\omega_{\rm out}\), which gives the corresponding SF and 2Q peaks a good relative intensity and clear visibility also in the \(\omega_{0} = 1.35J\) and \(\omega_{0} = 1.45J\) spectra. On the quantitative level, we remark that mismatches can arise between the characteristic frequencies read from a pump-probe protocol \cite{demazure2025} and those read from 2DCS; this is a consequence of the matrix elements governing the different  linear or nonlinear channels, and is more apparent for peaks involving processes within the broad  \(\omega_{\rm in}\) peak. Overall, one may state that the structure of the 2DCS spectrum does not change dramatically as a function of the parameters of the magnetophononic model, other than in the relative intensities of the different features. However, the large number of different peaks in the spectrum certainly makes it possible to choose specific examples that optimize the visibility of certain features.

\subsection{Identifying characteristic frequencies}

One of the most intense peaks in the pump-probe spectrum of the phonon number, \(\tilde{n}_{\rm ph}(\omega)\), appears at the DF, \(\omega_{\rm df}\) \cite{demazure2025}. Such a DF peak counts among the key qualitative signatures of nonlinear response arising from spin-phonon hybridization, and quantitatively as one of the most direct measurements of frequency shifts and splittings. However, by its nature it lies at low frequency, particularly at smaller $g$ and smaller $|\omega_0 - \omega_{\rm lbe}|$, and as a result for spectra in a single frequency dimension it can be hidden by the $\omega = 0$ component, which dominates the FT. Thus it is important both to find quantities in which \(\omega_{\rm df}\) can be determined accurately and to identify further spectral features whose frequencies characterize the different channels for nonlinear dynamics. 

From this standpoint, 2DCS is the ideal experimental probe, in that all of the nonlinear processes are laid out on a 2D frequency grid.
Starting with the DF, it is clear from Figs.~\ref{fig:spec_decomp} and \ref{fig:2dcs_3w0} that this can be measured in multiple ways, both directly based on peak positions in $\omega_t$ and $\omega_\tau$ and indirectly based on peak spacings in different clusters (arising from both second- and third-order processes). The nature of nonlinear spectra [Eq.~\eqref{eq:nldiff}] is such that it is not necessary to follow the pump-probe logic of focusing on a second-order quantity, namely $n_{\rm ph}$, to best characterize a second-order response such as $\omega_{\rm df}$, and here we will use the 2DCS spectra of both \(\tilde{n}_{\rm ph,NL}(\omega_t,\omega_\tau)\) and  \(\tilde{q}_{\rm NL}(\omega_t,\omega_\tau)\) to obtain complementary means of cross-checking features that, in principle, may differ considerably in height, shape, and background due to the different matrix elements involved.

Taking the direct approach, a qualitative demonstration of nonlinear response at the DF can always be obtained by examining the intensity as a function of $\omega_\tau$ at $\omega_t = \omega_{\rm df}$, where peaks at \(\omega_\tau = \pm \omega_{\rm out}\) and \(\pm \omega_{\rm in}\) can be found for all $g$ values. However, this exercise does not guarantee a peak as a function of $\omega_t$, and to test this we fix $\omega_\tau$ to one of these four values and analyze the intensity as a function of $\omega_t$ for all values of $g$ and $\omega_0$. In \(\tilde{n}_{\rm ph,NL}(\omega_t,\omega_\tau)\), we find that the clearest DF features appear for \(\omega_\tau = - \omega_{\rm out}\), as shown for our three driven phonon frequencies in Figs.~\ref{fig:low_g_visibility}(a-c). Here the dashed lines show the expected value of $\omega_t = \omega_{\rm df}$ taken from the difference between $\omega_{\rm out}$ and $\omega_{\rm in}$ in the quantity $\tilde{q}_{\rm NL}(\omega)$ obtained by pump-probe spectroscopy. These values are clearly close to linear in $g$ when $|\omega_0 - \omega_{\rm lbe}|$ is small and otherwise increase largely quadratically in $g$ from a constant value set by $|\omega_0 - \omega_{\rm lbe}|$. We note that these spectra were obtained by appling a standard window (Sec.~\ref{sec:td}A) that suppresses both line intensities and the low-frequency divergence.

\begin{figure}[t]
\includegraphics[width=\linewidth]{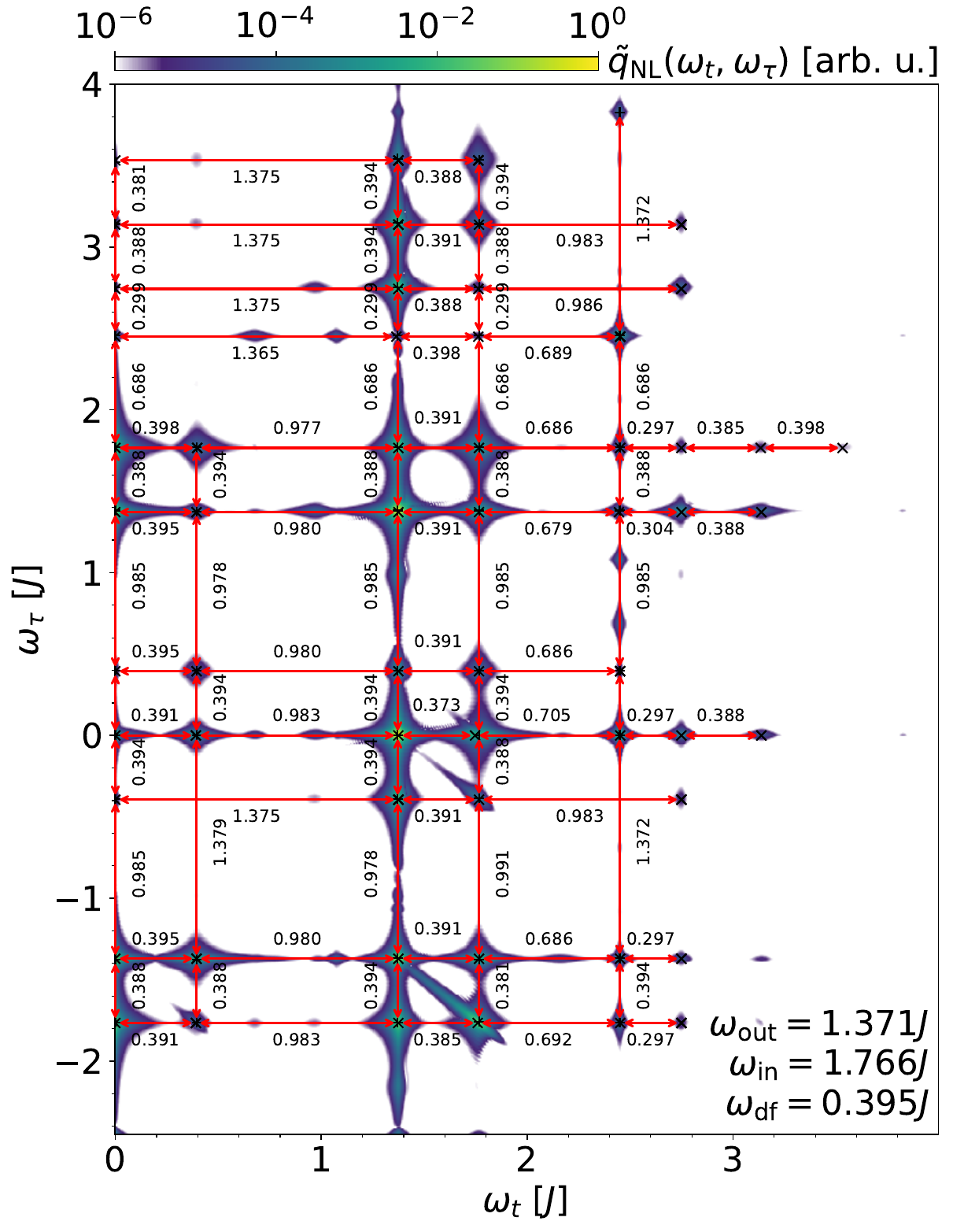}
\caption{{\bf Map of peak separations throughout the 2DCS spectrum.} Frequency differences $\omega_t^b - \omega_t^a$ and $\omega_\tau^b - \omega_\tau^a$ between all pairs of adjacent peaks in the 2DCS spectrum of $\tilde{q}_{\rm NL}(\omega_t,\omega_\tau)$, calculated at \(\omega_{0} = 1.7J\) for $g = 0.5J$. For a clear representation of the frequency separations, here we used broader Tukey windows with $\beta = 0.5$. Differences are taken from the peak heights only, and the criterion to define a peak is an intensity exceeding 10$^{-7}$ times the intensity of the strongest peak in the spectrum. The values of $\omega_{\rm in}$, $\omega_{\rm out}$, and $\omega_{\rm df}$ quoted in the legend are taken from the peak maxima in the corresponding pump-probe calculation \cite{demazure2025}.}
\label{fig:alldifferences}
\end{figure}

In general the spectra shown in Figs.~\ref{fig:low_g_visibility}(a-c) have robust DF peaks at exactly the expected positions; these peaks are significantly sharper when $\omega_{\rm df}$ is dictated by $|\omega_0 - \omega_{\rm lbe}|$ [Fig.~\ref{fig:low_g_visibility}(c)]. Because part of our aim is to focus on the most challenging cases, both Figs.~\ref{fig:low_g_visibility}(a) and \ref{fig:low_g_visibility}(b) show examples with small $|\omega_0 - \omega_{\rm lbe}|$, and here we find a clear peak even at the smallest $g$ value when $\omega_0 = 1.45 J$, but this is absent at $\omega_0 = 1.35 J$. In fact Fig.~\ref{fig:low_g_visibility}(a) is representative of multiple spectra at the other $\omega_\tau$ values, where the missing $g = 0.1J$ peak indicates that a nonlinear magnetophononic response in materials with no special spin-phonon coupling values will require a special choice of phonon and probe frequencies. For comparison, in Figs.~\ref{fig:low_g_visibility}(d-f) we show the corresponding spectra obtained from the phonon displacement, \(\tilde{q}_{\rm NL}(\omega_t,\omega_\tau)\), which demonstrate that, when suitably windowed, the two quantities do reflect essentially similar nonlinear properties. We remark that many of the high-$g$ curves in Fig.~\ref{fig:low_g_visibility} display one additional low-frequency peak, which as we discuss below is a separate difference-frequency contribution related to the lower band edge. 

In principle, the peaks and characteristic frequencies in the nonlinear response are not necessarily identical to those deduced from the linear response. Physical reasons for a discrepancy can include matrix-element effects and contributions to the nonlinear response from frequencies that are masked in the linear response. Extrinsic reasons for a discrepancy could include the construction of the data square (Sec.~\ref{sec:td}) and artifacts arising from the numerical solution of the equations of motion and the subsequent FTs. The very close correspondence between the DFs obtained from the linear response and deduced from two different nonlinear response functions in Fig.~\ref{fig:low_g_visibility} indicates first that we have minimized extrinsic effects in our calculations and second that the physical effects are manifestly small. Under these circumstances, we do not present examples of small matrix-element effects and we discuss the appearance of additional frequencies in the 2DCS spectrum below. 

Turning now to a different means of accessing the DF, in Fig.~\ref{fig:alldifferences} we measure the spacings in $\omega_t$ and $\omega_\tau$ between all pairs of adjacent peaks throughout the 2DCS spectrum. In this exercise we consider only the absolute maxima of every peak, rather than modelling an overall shape and center, and neglect intensity maxima if they are below 10$^{-7}$ times the intensity of the strongest peak in the spectrum. The peak separations in every second- and third-order cluster (TR-DF, SF, PP, R, NR, 2Q) should be dictated by the DF, which provides a means both of measuring $\omega_{\rm df}$ far from the low-frequency regime and of investigating departures from simple frequency addition arising from higher-order nonlinear processes. 

\begin{figure*}[t]
\includegraphics[width=\linewidth]{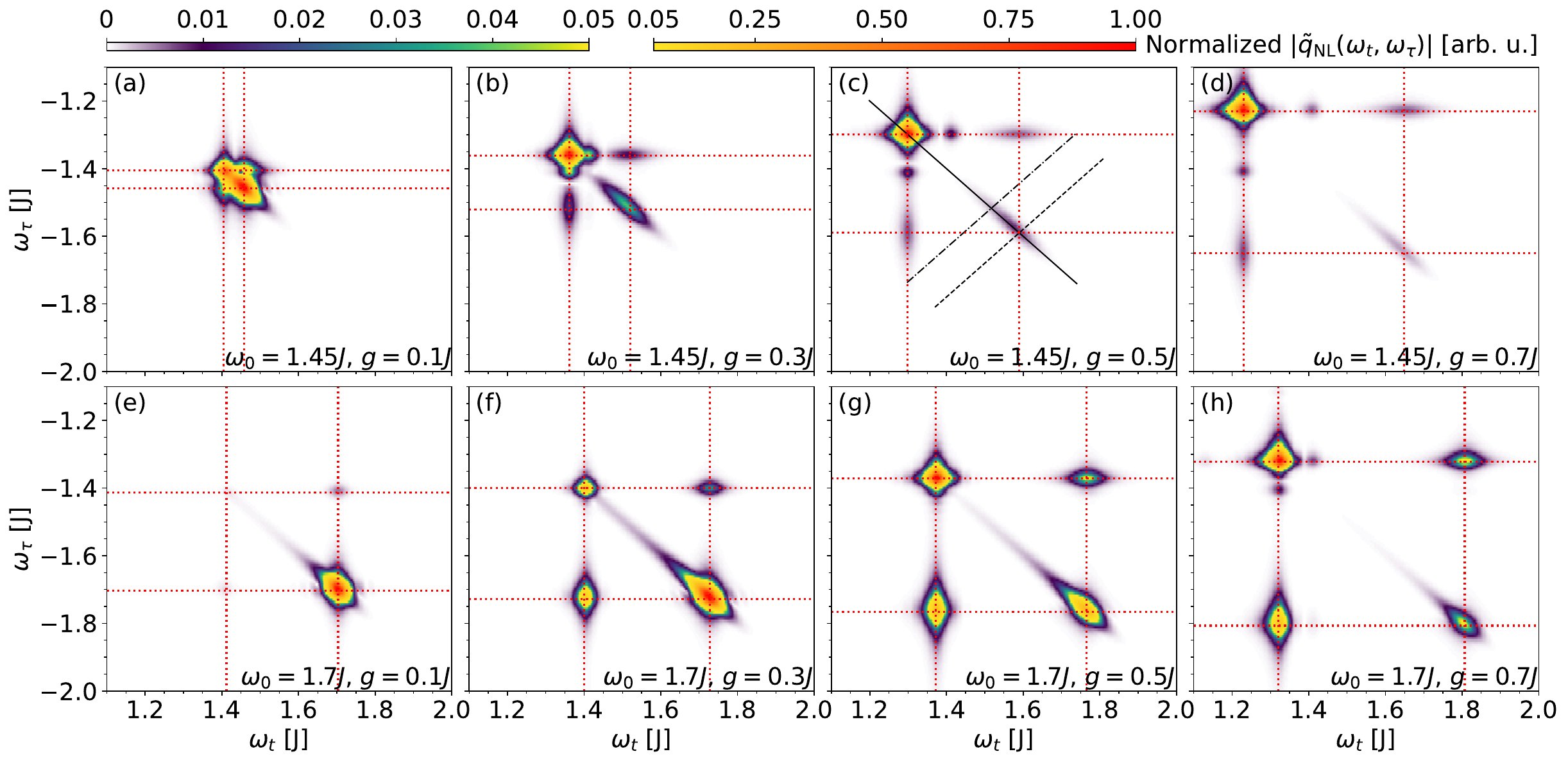}
\caption{{\bf Rephasing streaks.} 2DCS spectra of the phonon displacement, \(\tilde{q}_{\rm NL}(\omega_t,\omega_\tau)\), in the energy window of the R square. We compare driving phonon frequencies $\omega_0 = 1.45J$ (a-d) and \(\omega_{0}=1.7J\) (e-h) at fixed driving electric field \(E_{0} = 2 \times 10^{-2}\omega_{0}\). The spin-phonon coupling values are \(g = 0.1J\) (a,e), \(g = 0.3J\) (b,f), \(g = 0.5J\) (c,g), and \(g = 0.7J\) (d,h). For clear visualization we have used Tukey windows in $t$ and $\tau$ with $\beta = 0.5$. The red dotted lines indicate the values of \(\omega_{\rm out}\) and \(\omega_{\rm in}\) in each panel. The three black lines in panel (c) represent the paths on which the peak and streak widths are shown in Fig.~\ref{fig:alongacross}.}
\label{fig:rstreak}
\end{figure*}

Addressing first the peak separations as an estimate of $\omega_{\rm df}$, we observe in every cluster that the spacings in both $\omega_t$ and $\omega_\tau$ lie within 2-3\% of the value $\omega_{\rm df} = 0.395 J$ obtained from the  pump-probe spectrum \cite{demazure2025}. It is safe to ascribe these small deviations to peak-width effects (Sec.~\ref{sec:td}), a good example being the estimated spacing of $0.371J$ between the two PP peaks, which results from the exceptional width of the $(\omega_{\rm in},0)$ peak in $\omega_t$. A detailed modelling of peak pairs may then be used to provide up to 30 different estimators of $\omega_{\rm df}$. All other peak spacings in Fig.~\ref{fig:alldifferences} are consequences of the parameters setting $\omega_{\rm lbe}$ and $\omega_{\rm ube}$. 

Using the peak separations as an indicator of nonlinear processes, one may ask \cite{Liu2025} whether the 2Q peaks in particular show nontrivial frequency shifts, on the grounds that they reflect processes in which two excitation quanta are taken from the same pulse, rather than from different pulses as in the case of the SF peaks \cite{Mukamel1999}. Inspecting the separations within the upper and lower 2Q clusters in Fig.~\ref{fig:alldifferences} reveals no evidence for anomalous spacings, and indeed no other clusters give grounds for a more detailed inspection of their peak frequencies. We conclude that hybridization and frequency-renormalization effects in the magnetophononic model are dominated by the basic spin-phonon hybridization that produces the mutually repelling phonon-bitriplon modes at $\omega_{\rm out}$ and $\omega_{\rm in}$. These composite excitations are ``fundamental'' in the sense that nonlinear processes have only negligible effects in producing higher types of composite lying beyond the phonon-bitriplon. In the simplest case, there is no discernible binding or antibinding energy for phonon-bitriplon pairs. The effective confirmation of simple frequency-addition and -subtraction rules in every cluster greatly simplfies the interpretation of the 2DCS spectrum in terms of phonon-bitriplons and shifts the search for nonlinear phenomena away from peak positions. Before studying peak widths and intensities in more detail, in Sec.~\ref{sec:g}C we will first look at the spectral features appearing entirely away from the peaks. 

Before this, we conclude our survey of characteristic frequencies by noting that the 2DCS spectra also show significant peak and line features at frequencies corresponding to the lower and upper edges of the bitriplon band, $\omega_{\rm lbe}$ and $\omega_{\rm ube}$. For the system parameters we have chosen, strong hybridization effects around the lower band edge shift the linear response frequencies in this regime very strongly, and hence it is noteworthy to find features at $\omega_{\rm lbe}$ in our nonlinear spectra. One example is  evident in the R square, shown in Fig.~\ref{fig:rstreak}, at the stronger $g$ values where $\omega_{\rm out}$ is pushed well below the lower band edge and $\omega_{\rm in}$ lies well inside the band; in fact the peaks concentrated precisely at the lower band edge, i.e.~at $(\omega_t,\omega_\tau) = (\sqrt{2}J,- \sqrt{2}J)$ in this case, can be more intense than the somewhat broadened features around \(\omega_{\rm in}\), which is the strongest peak in the linear response. From this perspective one may understand how $\omega_{\rm lbe}$ can become a characteristic frequency for the formation of DF processes visible in Fig.~\ref{fig:low_g_visibility}.

Less surprising is the presence of features at $\omega_{\rm ube}$, which are a consequence of the high density of bitriplon states here combined with the strong spin-phonon coupling distributing driving effects throughout the band. Peaks and lines at $\omega_{\rm ube} = \sqrt{6}J$ are quite ubiquitous in our 2DCS spectra, and indeed rather strong in some instances (Fig.~\ref{fig:realqspectrum}). Later we will include some representative $\omega_{\rm ube}$ features in our study of peak intensities while investigating whether these have the same $t$-dependence as the $\omega_{\rm out}$ or the $\omega_{\rm in}$ peaks, or possibly a behavior different from both.

\subsection{2DCS streaks}

It is clear in Figs.~\ref{fig:spec_decomp}, \ref{fig:realqspectrum}, \ref{fig:slidingwindow}, \ref{fig:deltadiff}, \ref{fig:2dcs_3w0}, and \ref{fig:alldifferences} that antidiagonal streak features are present within multiple peak clusters. While they are clearest on a logarithmic intensity scale, the linear scale of Fig.~\ref{fig:realqspectrum} demonstrates that these are not simply properties of the peak shape, but genuine features of the 2DCS response that lie beyond the ``NMR'' description of isolated peaks, reflecting rather the transitions between continuously distributed energy levels \cite{demaz26a}. Because the streaks in our magnetophononic model are most prominent in the R square, we will analyze these in detail to develop a full understanding of the streaking phenomenon. 

In Fig.~\ref{fig:rstreak} we show the R streak in the 2DCS sprectum of \(\tilde{q}_{\rm NL}(\omega_t,\omega_\tau)\) on two linear intensity scales for two choices of $\omega_0$ and the usual four $g$ values ranging from weak to very strong spin-lattice coupling. A streak is present around the $(\omega_{\rm in}, -\omega_{\rm in})$ point for all $g$ and, with some intensity profile, for any $\omega_0$, the two values we have chosen exemplying the cases where (i) $\omega_{\rm df}$ is driven by $g$ when $\omega_0$ lies near the band edge [Figs.~\ref{fig:rstreak}(a-d)] and (ii) $\omega_{\rm df}$ is set by the separation $|\omega_0 - \omega_{\rm lbe}|$ for $\omega_0$ rather far from the band edge [Figs.~\ref{fig:rstreak}(e-h)]. In the former case we observe a rather uniform distribution of streak intensity about $(\omega_{\rm in}, -\omega_{\rm in})$, a significant horizontal elongation of the $(\omega_{\rm in}, -\omega_{\rm out})$ peak and vertical elongation of $(\omega_{\rm out}, -\omega_{\rm in})$, and a clear intensity peak at the lower band-edge frequency for large $g$ (as noted in Sec.~\ref{sec:g}B). In the latter we find very strong streak intensity, until increasing $g$ transfers significant weight to the lower band edge and hence $\omega_{\rm out}$, and a quite asymmetric streak intensity with most weight remaining inside the R square. 

\begin{figure}[t]
\includegraphics[width=\linewidth]{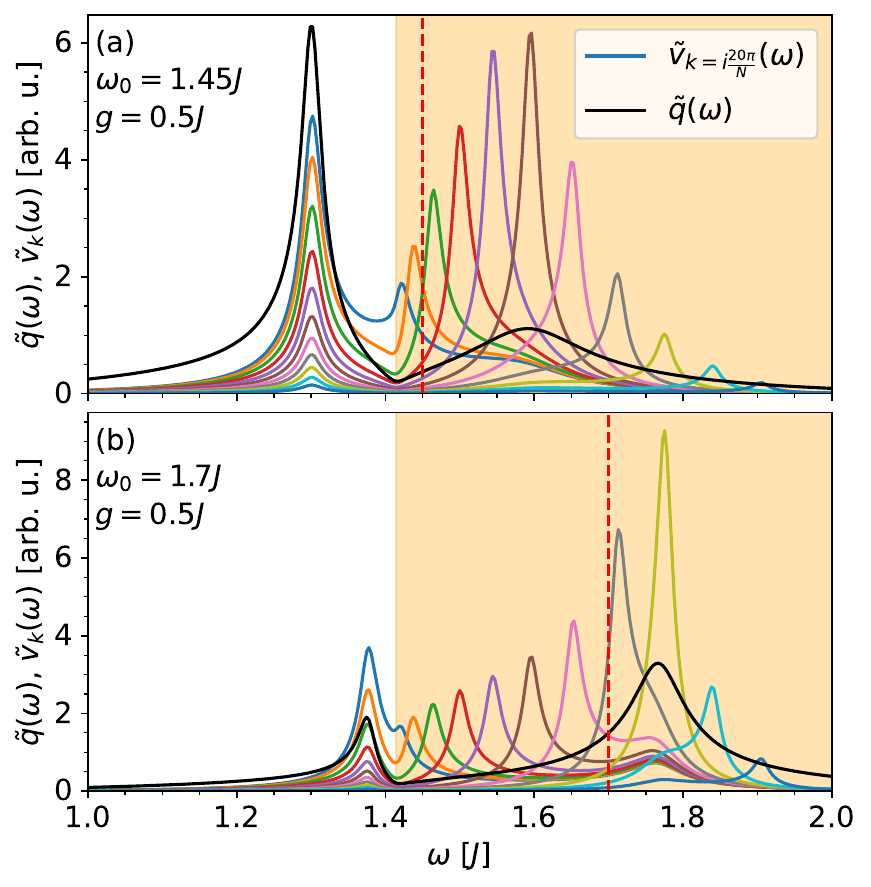}
\caption{{\bf Interpretation of streak phenomenology from pump-probe spectra.} Components of the hybrid-state response shown in the quantities $\tilde{q} (\omega)$ (black lines) and $\tilde{v}_{k} (\omega)$ (colored lines), calculated with $g = 0.5J$ for driving phonon frequencies $\omega_0 = 1.45 J$ (a) and $\omega_0 = 1.7J$ (b). Only a selection of  $\tilde{v}_{k} (\omega)$ lines is shown (the true bitriplon density in our calculations being 20 times higher).}
\label{fig:1dcomparison}
\end{figure}

The elongation of all three peaks involving the composite collective $\omega_{\rm in}$ excitation demonstrates clearly that streaking is a general phenomenon related to an underlying energetic continuum, in this case of the (bi)triplon states \cite{demaz26a}. However, elongation in $\omega_t$ and $\omega_\tau$ alone would produce a 2D patch of intensity in the 2DCS spectrum around $(\omega_{\rm in}, -\omega_{\rm in})$, which is clearly not the physics of the antidiagonal streak. Rather, the fact that rephasing, or echo, processes take place over a continuous range of frequencies $\omega_\tau = - \omega_t$ contained within the composite phonon-bitriplon excitation ensures the antidiagonal nature of the streak. A formal derivation of the echo term from the third-order response function is described in Refs.~\cite{Wan2019,Choi2020} for the case of spin fractionalization, which we review next.

Similar physics is found in exactly soluble magnetic models whose single spin-flip ($\Delta S = 1$) processes are composite objects that fractionalize into the elementary spinonic ($\Delta S = 1/2$) excitations of the system. The antidiagonal streaks through the R point demonstrated in the transverse-field Ising \cite{Wan2019} and Kitaev models \cite{Choi2020} have now been extended to other chain models \cite{watan24,watan25,breni25pp} and to a spin-ice model \cite{Potts24sg}. In most of these systems, the spinons are gapped and hence the R streak is centered at finite frequencies, whereas in the Kitaev model the energy scales are very small, causing all the 2DCS spectral features to cluster near $(\omega_t,\omega_\tau) = (0,0)$. What we show here is that, at a completely general level, composite objects formed from the hybridization of multiple sets of degrees of freedom will also show streaks as they are ``fractionalized'' back into their elementary constituents \cite{demaz26a}. In the specific example of magnetophononic dynamics, the interaction vertex is a phonon creating two triplons of opposite momenta, such that the resulting composite produces an R-cluster  2DCS streak arising from the continuous energy distribution of the bitriplons involved.

\begin{figure*}[t]
\includegraphics[width=\linewidth]{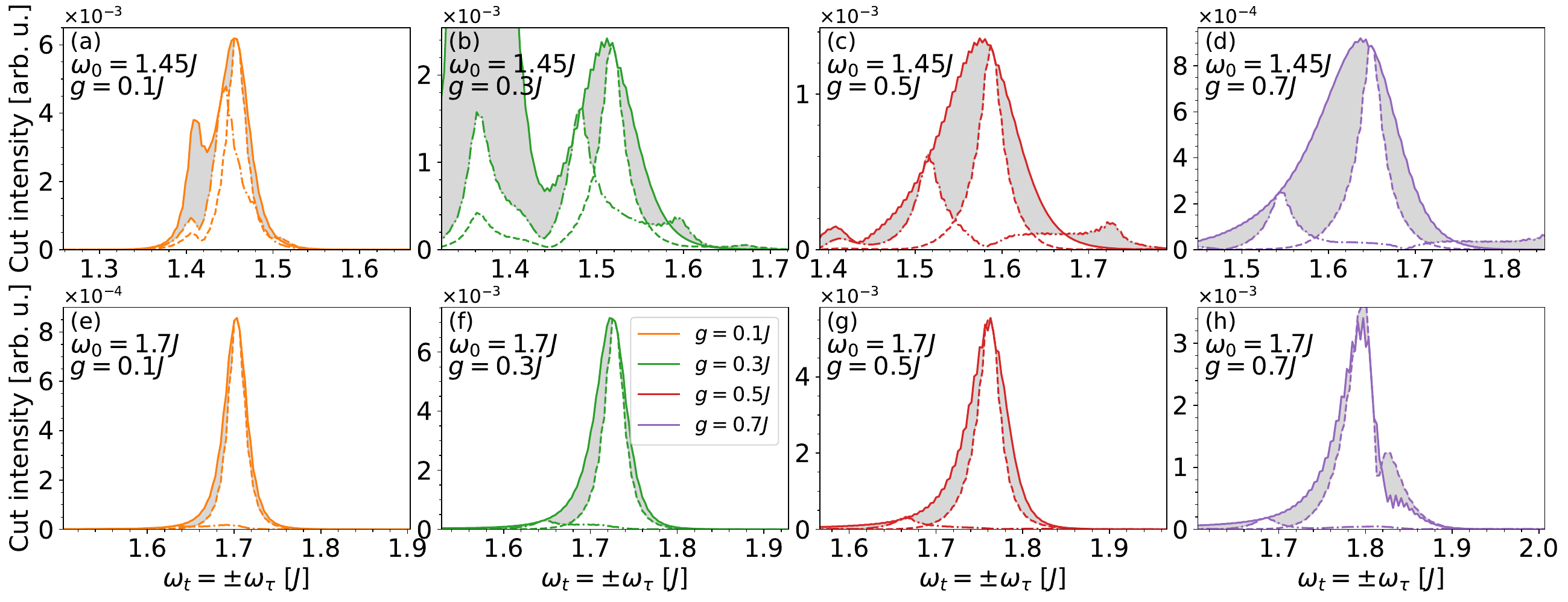}
\caption{{\bf Quantifying streak profiles and linewidths.} Phonon displacement, \(\tilde{q}_{\rm NL}(\omega_t,\omega_\tau)\), shown along diagonals in the R square for the same $\omega_0$ and $g$ values as in Fig.~\ref{fig:rstreak}. Solid lines show the displacement along the antidiagonal $\omega_\tau = - \omega_t$. Dashed lines show the displacement along the diagonal $\omega_\tau = \omega_t - 2 \omega_{\rm in}$, i.e.~the width of the streak at $(\omega_{\rm in},-\omega_{\rm in})$. Dot-dashed lines show the displacement along $\omega_\tau = \omega_t - {\textstyle \frac12} \omega_{\rm out} - {\textstyle \frac{3}{2}} \omega_{\rm in}$, i.e.~the width of the streak 1/4 of the way into the square. These three paths are shown by the lines of the corresponding type in Fig.~\ref{fig:rstreak}(c). Gray shading is added to improve visual contrast.}
\label{fig:alongacross}
\end{figure*}

To develop a microscopic understanding of streak intensities, we turn to the pump-probe spectrum in order to separate the phononic and triplonic contributions. In Fig.~\ref{fig:1dcomparison} we superpose the phonon response, $\tilde{q} (\omega)$, and the bitriplon response, quantified using $\tilde{v}_k (\omega)$ for a selected set of $k$ values, illustrating again the two cases represented by $\omega_0 = 1.45J$  and $\omega_0 = 1.7J$ for $g = 0.5J$. Regarding the extent of the streak, it terminates at the lower band edge, $\omega_t = \omega_\tau = \sqrt{2}J$, where the continuous bitriplon support ends. Regarding the intensity, in the case of $g$-induced splitting of the hybrid peaks [Fig.~\ref{fig:1dcomparison}(a)], both $\tilde{q} (\omega)$ and the $\tilde{v}_k (\omega)$ distribution are quite symmetrical about their maximum, which by definition is $\omega_{\rm in}$. For a splitting set by $|\omega_0 - \omega_{\rm lbe}|$ [Fig.~\ref{fig:1dcomparison}(b)], $\tilde{q} (\omega)$ is again symmetrical but the streak profile [Figs.~\ref{fig:rstreak}(f-h)] is set by $\tilde{v}_k (\omega)$; this retains a significant value over the full range between $\omega_{\rm lbe}$ and $\omega_0$, but is suppressed rapidly beyond its maximum by the $k$-dependent coefficient $y'_k = J (1 - \omega_k^2/J^2)/2 \omega_k$ that enters the matrix elements~\cite{yarmo23}, which vanishes at the band center to cut off phonon-bitriplon coupling at $\omega = 2J$ \cite{demazure2025}. Beyond the presence of states in a continuum of energies, streak visibility therefore depends on the matrix elements contributing to the formation of composite excitations. 

For a quantitative analysis of streak shapes, in Fig.~\ref{fig:alongacross} we show the nonlinear phonon displacement along diagonal cuts through the R squares of Fig.~\ref{fig:rstreak}. The antidiagonal cut highlighted by the gray shading shows the profile along each streak on a single linear scale. At $\omega_0 = 1.45J$, the full streak length at half-maximum height (FLHM) is a significant fraction of the side length of the R square, and the profile remains close to symmetrical about $(\omega_{\rm in},-\omega_{\rm in})$ even at $g = 0.7J$ [Figs.~\ref{fig:rstreak} and \ref{fig:1dcomparison}]. By contrast, the streaks at $\omega_0 = 1.7J$ are much more concentrated, their FLHM barely exceeding the FWHM (dashed lines in Fig.~\ref{fig:alongacross}, below) by more than a factor of two. Thus the product of the phonon and bitriplon weights along the antidiagonal of the R square shown in Fig.~\ref{fig:1dcomparison}(b) is never particularly large away from $(\omega_{\rm in},-\omega_{\rm in})$. This effect also limits the peak asymmetry caused by the $y'_k$ factors to a property of the streak tails. 

The widths of the streaks are measured by the diagonal cuts through their maxima at the point $(\omega_{\rm in},-\omega_{\rm in})$ (dashed lines in Fig.~\ref{fig:alongacross}) and through a representative streak ``midpoint'' offset 1/4 of the way into the R square from $(\omega_{\rm in},-\omega_{\rm in})$ (dot-dashed lines). These cross-streak profiles have a clear Lorentzian shape and are nearly identical for both cuts, both phonon frequencies, and all values of $g$. The FWHM is approximately $0.03J$ in every case, which is not far from the value $2\gamma_{\rm s} = 0.02J$ expected as a consequence of the bitriplon lifetime. 

In 2DCS, peak widths arising from quasiparticle lifetimes are known as ``homogeneous broadening,'' and the near-constant widths of our 2DCS peaks (Figs.~\ref{fig:tukeywindow} and \ref{fig:deltadiff}) and lines (Fig.~\ref{fig:deltadiff}) also reflect this conventional physics. In an extended correlated system with no disorder, the quasiparticle lifetimes are a consequence of their mutual interactions, but in our minimal magnetophononic model the damping effect of triplon-triplon interactions is approximated by $\gamma_{\rm s}$. The phonon damping ($\gamma$) has a less clear role in the linewidths of the composite collective excitations, but can be expected to play a part in the observed broadening of peak and streak widths beyond $2\gamma_{\rm s}$, a question we investigate quantitatively in App.~\ref{app:gamma}. In summary, where the streak widths are governed by the same homogeneous broadening as the peak widths, their lengths are dictated by the quite different physics of hybridization ($g$) into composite excitations, a continuous bitriplon spectrum, the weights of the elementary constituents, and matrix-element effects. 

We close our remarks on streaks by noting that the continuous bitriplon energy distribution underlies every $\omega_{\rm in}$ peak in the 2DCS spectrum, and indeed antidiagonal streaks in the $(\omega_t,\omega_\tau)$ plane are not unique to the R cluster. Some of our figures with logarithmic intensity scales indeed show several visible streaks at negative $\omega_\tau$ (i.e.~in the rephasing quadrant), including below the PP peaks, within the SF peaks, and in the 2Q cluster. Their intensities are in general weaker than the R streaks by two to three orders of magnitude. While driving with a higher electric-field amplitude can be expected to reveal further streaks, we do not pursue this investigation.

Although 2DCS streaks have often been thought of as a type of peak shape, here we have shown that they are more than just broadened peaks. Rather they constitute an intrinsic response feature at excitation frequencies away from those of the primary peaks, which are ubiquitous to composite excitations and are a consequence of nonlinear processes more complex than those giving rise to discrete peaks. We are not the first authors to discuss the need for a treatment of 2DCS that is more general than the picture of many isolated two-level systems (ITLS) in order to analyze the dispersive excitations of extended systems. However, the authors of Ref.~\cite{salvador2025} extended their discussion directly to disordered extended systems, and hence bypassed the points we make here for pure (disorder-free) systems with continuous distributions of quasiparticle energies. Under these circumstances, the language of ``inhomogeneous broadening'' is not at all appropriate as an explanation of streak features, and we propose to replace it simply by referring to continua. 

\subsection{Nonlinear peak intensities}

\begin{figure}[t]
\includegraphics[width=\columnwidth]{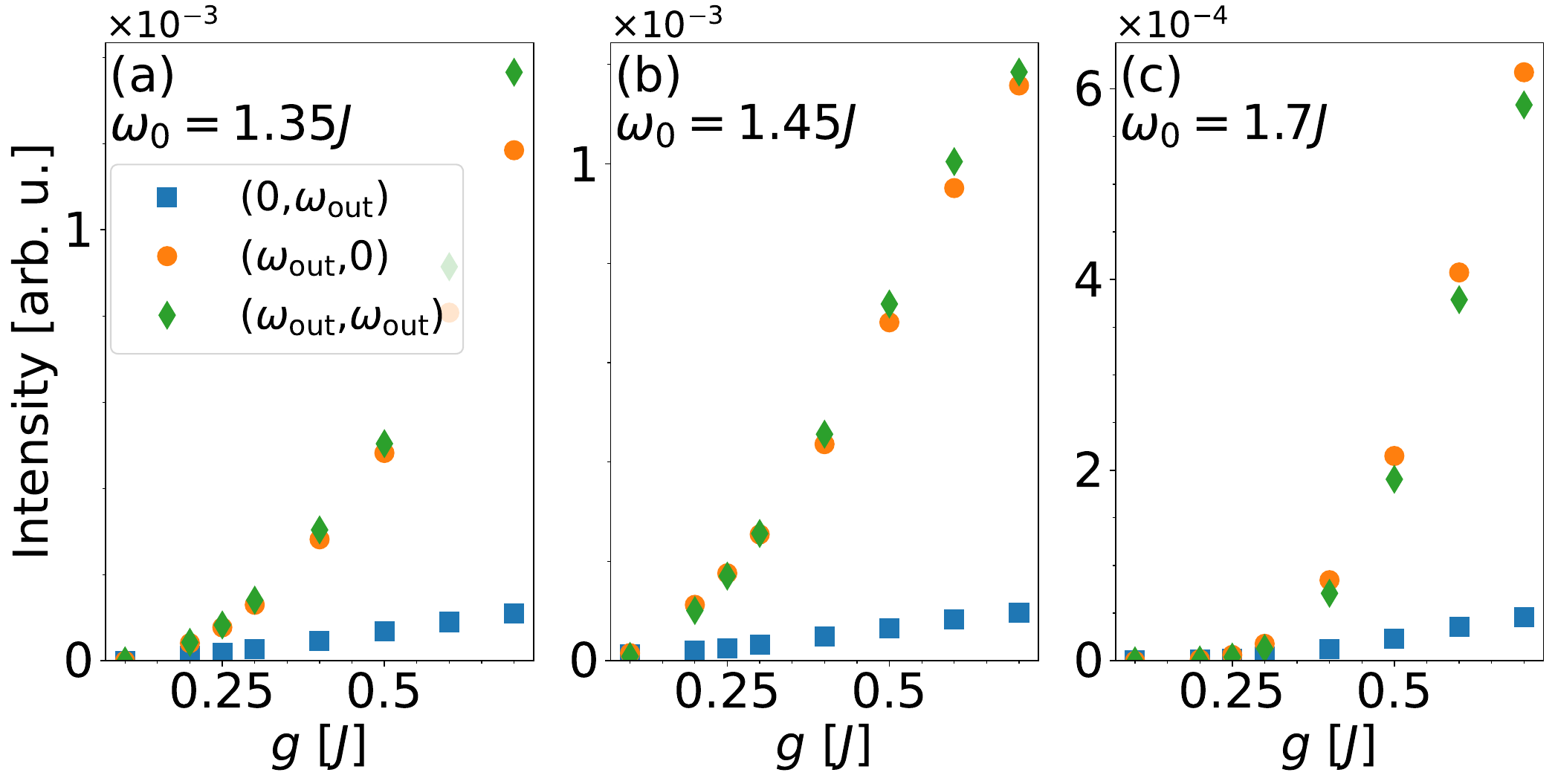}
\caption{{\bf {Dependence of nonlinear intensities on spin-phonon coupling.}} Integrated intensities of the strongest TR, PP, and NR peaks shown as functions of $g$ for the three driving phonon frequencies \(\omega_{0} = 1.35J\) (a), \(\omega_{0} = 1.45J\) (b), and \(\omega_{0}=1.7J\) (c). For comparison with App.~\ref{app:E} we note that the electric field amplitude is $E_0 = 0.02 \omega_0$.}
\label{fig:gdepi}
\end{figure}

To quantify the evolution of nonlinear intensity with the system parameters, in Fig.~\ref{fig:gdepi} we show the $g$-dependent integrated intensities of the strongest (i.e.~$\omega_{\rm out}$-dominated) peaks in the TR, PP, and NR clusters at our three standard values of $\omega_0$. Following the qualitative comment in Sec.~\ref{sec:g}A, at the value of $E_0$ used, the leading third-order peaks are significantly stronger than the second-order ones. At all frequencies, the intensities show a monotonic increase with $g$, which appears quasi-linear when $\omega_0$ lies near the band edge [Figs.~\ref{fig:gdepi}(a,b)] but more quadratic when $\omega_0$ lies well inside the bitriplon band [Fig.~\ref{fig:gdepi}(c)]. These results change only minimally when a standard Tukey window is applied to suppress the data effects responsible for the horizontal and vertical lines in the 2DCS spectrum (Sec.~\ref{sec:td}A), indicating that the intensity in the initial transients is similarly distributed across all the different nonlinear response channels.

\begin{figure}[t]
\includegraphics[width=\columnwidth]{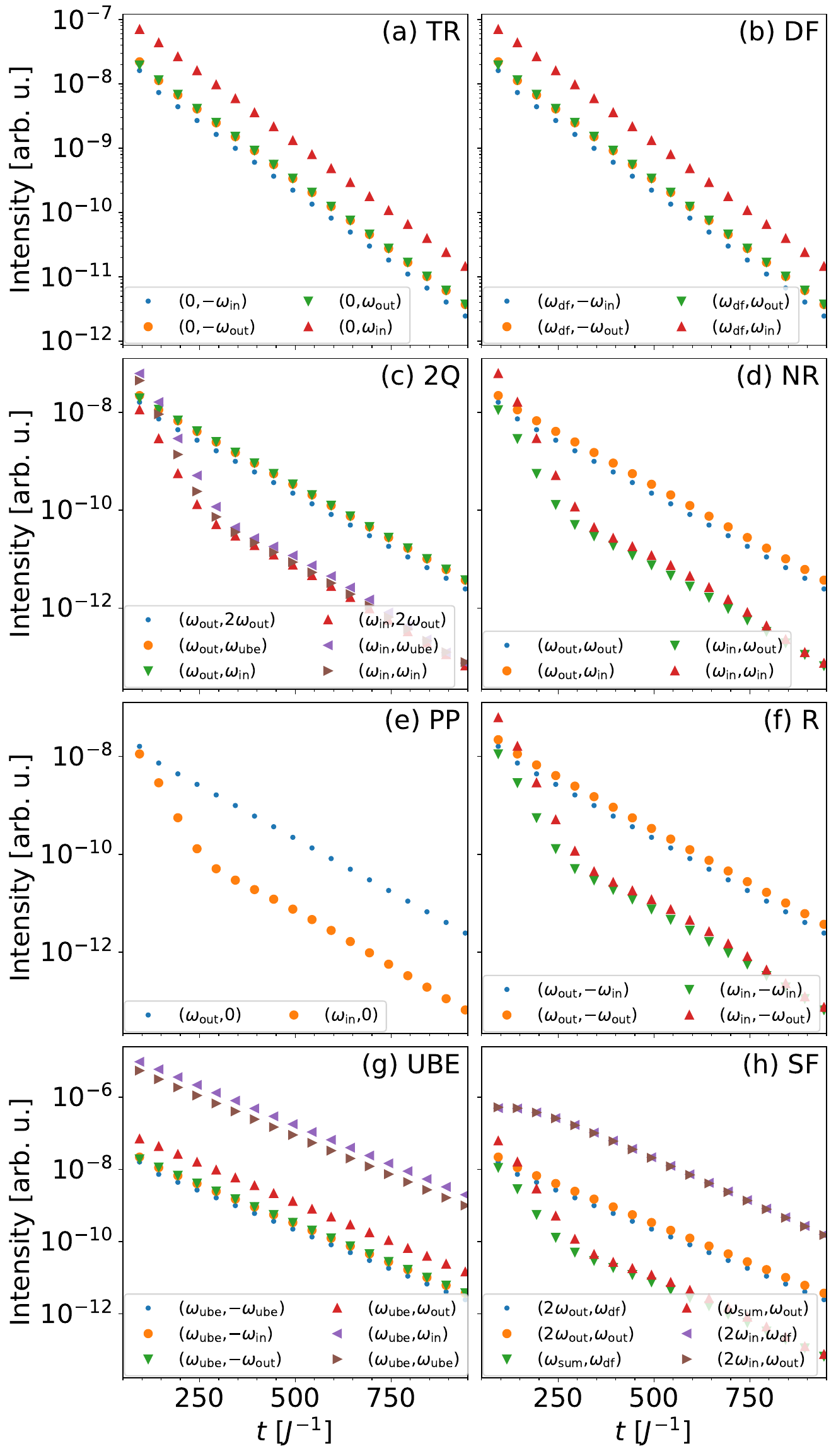}
\caption{{\bf {Decay rates of nonlinear response peaks.}} Integrated intensities of all second- and third-order peaks shown as functions of the midpoint time of the sliding cosine window, computed using a window of total width 200$J^{-1}$ (Sec.~\ref{sec:td}B) with $\omega_0 = 1.7J$ and $g = 0.5J$. $\omega_{\rm sum}$ denotes $\omega_{\rm out} + \omega_{\rm in}$.}
\label{fig:timedecay}
\end{figure}

In a time-dependent experiment, one of the most important physical questions is the timescale required to develop a nonlinear response at each order, and the timescale for this to decay. From the viewpoint of composite collective excitations, it would certainly be plausible that more time is required to develop a higher-order response, and that the resulting multi-component excitation might decay faster. To address these questions, we perform the 2D FT by applying a sliding cosine window in $t$ (and a standard Tukey window in $\tau$), as discussed in Sec.~\ref{sec:td}B. The minimum cosine width that avoids undue numerical artifacts is a single period of 200$J^{-1}$, which means that we cannot use this approach to distinguish any differences between processes leading to the formation of coherent dynamics. Thus windowing reveals only the generic activation timescale of the spin sector, which is approximately 50$J^{-1}$ (Sec.~\ref{sec:td}A), and one may only hypothesize that all types of nonlinear process arising from phonon-bitriplon hybridization can take place rather quickly once the driven phonon has populated sufficiently many states in the bitriplon sector. 

Turning to the decay processes, in Fig.~\ref{fig:timedecay} we show the intensities of all the primary peaks in the 2DCS spectrum as functions of the center time of the sliding window. For this example we have chosen a situation in which the driven phonon lies well inside the bitriplon band. The logarithmic intensity axis helps to identify one single slope that governs the decay processes of the majority of the peaks, and it is easy to read off the time axis that their form is precisely $e^{-\gamma_{\rm s} t}$. For a minority of the peaks there is a significantly steeper initial decay, until a time $t \approx 300 J^{-1}$, at which an abrupt crossover restores the $\gamma_{\rm s}$ decay; the ratio of the two decay rates is close to 3.4, which for this parameter choice is precisely $\gamma/\gamma_{\rm s}$.  

It is equally straightforward to establish that the majority peaks are those with $\omega_t = 0$, $\omega_{\rm df}$, $\omega_{\rm out}$, and $\omega_{\rm ube}$; in all of these cases, the decay rate is simply that of the bitriplons that form the single mode contributing to the nonlinear response. The minority of peaks are those with $\omega_t = \omega_{\rm in}$ and $\omega_{\rm out} + \omega_{\rm in}$; in these cases, the composite $\omega_{\rm in}$ excitation clearly decays with the phonon damping, $\gamma$, until its phonon content has in essence vanished at $t = 300 J^{-1}$, beyond which only the bitriplons formerly hybridized with the phonon leave a remanent signal. This reasoning alone does not explain why the peaks at $\omega_t = \omega_{\rm df} = \omega_{\rm in} - \omega_{\rm out}$ and $\omega_t = 2 \omega_{\rm in}$ have purely bitriplon decay, and this requires a deeper analysis of the pathways contributing to their nonlinear excitation channels. In the event that the driving phonon lies outside the bitriplon band, the different decay characters of $\omega_{\rm out}$ and $\omega_{\rm in}$ will clearly exchange. One universal result is that in magnetophononic dynamics the decay behavior does not change according to the nonlinear process or its order, with the TR, DF, SF, 2Q, NR, PP, and R peaks all showing the same physics. This is governed by the mode being a single ($\omega_{\rm out}$ in Fig.~\ref{fig:timedecay}) or a composite ($\omega_{\rm in}$) excitation, which dictates the dependence on $\gamma_{\rm s}$ or $\gamma$.

\begin{figure}[t]
\includegraphics[width=\columnwidth]{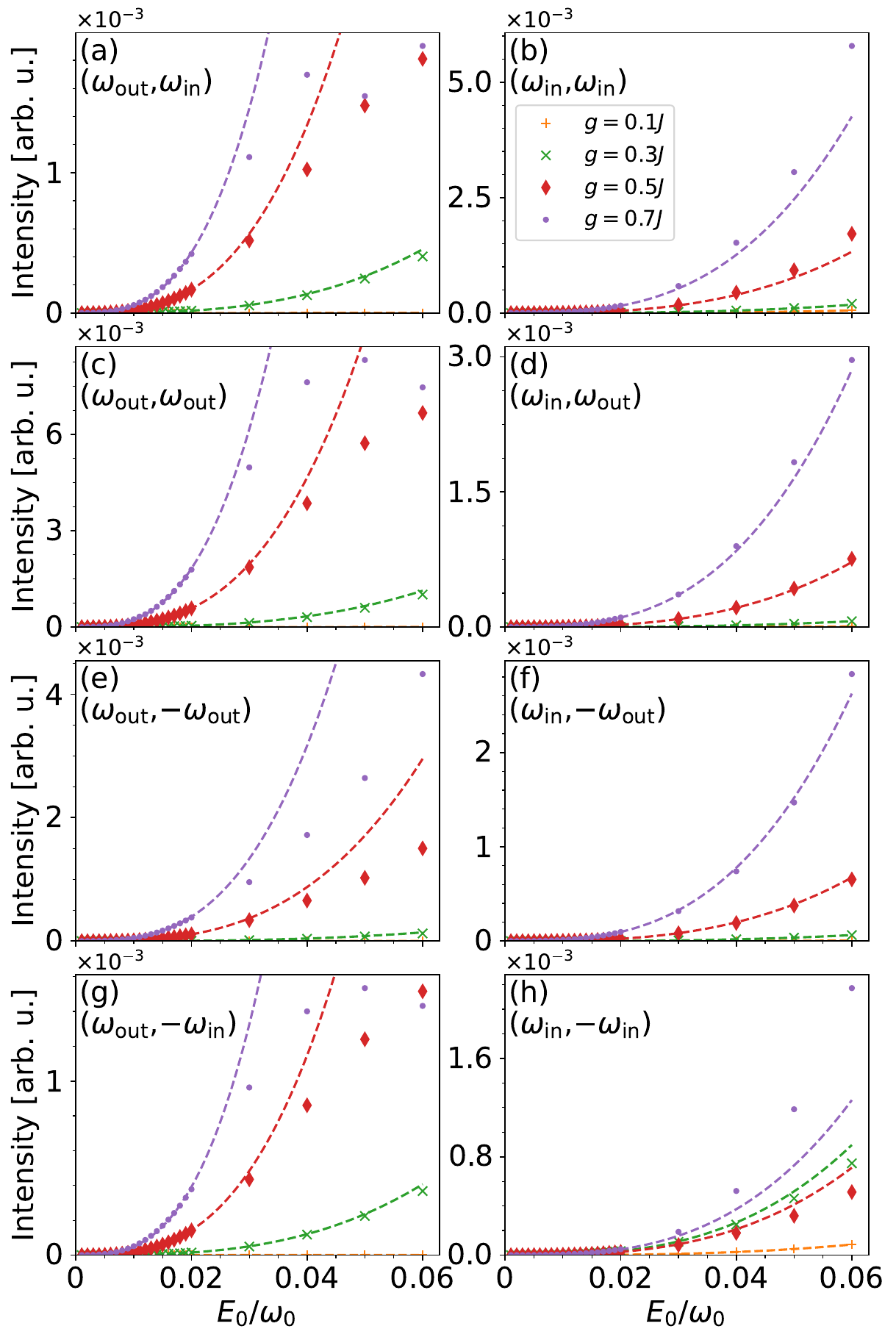}
\caption{{\bf {Electric-field scaling of 2DCS peaks.}} Scaling in the driving-field amplitude, \(E_{0}\), of the integrated areas under the four NR peaks (a-d) and the four R peaks (e-h) in the 2DCS spectrum obtained with phonon frequency \(\omega_{0} = 1.7J\) and spin-phonon coupling $g = 0.5 J$. The dashed lines are fits to the expression \(AE_0^{3}\), where \(A\) is a free parameter.}
\label{fig:scaling_NR_R}
\end{figure}

\section{Driven nonlinear response}
\label{sec:E}

As stated in Sec.~\ref{sec:intro} and formulated in Eq.~\eqref{eq:nl}, the driving electric field is conventionally the basis for a systematic analysis of the nonlinear response at each order. In this regard it represents an axis for nonlinear phenomena that is largely independent of the $(g,\omega_0)$ combination studied in Sec.~\ref{sec:g}. In Ref.~\cite{demazure2025} we showed how a strong electric field, $E_0$, causes a nontrivial renormalization of the characteristic energies of the phonon-bitriplon hybrids, and hence of their composites, in the pump-probe response. Here we do not repeat these results, but begin App.~\ref{app:E} with a brief summary of $E_0$ effects in the linear response. 

Because the contributions to the nonlinear response are separated so clearly in the $(\omega_t,\omega_\tau)$ plane, 2DCS allows a systematic study of the $E_0$-dependence of the intensities of individual peaks, and hence of specific nonlinear processes (Sec.~\ref{sec:g}D). The effect of $E_0$-induced frequency shifts is readily avoided by considering only the integrated peak intensities. Having discussed the evolution of peak intensities as a function of time in Secs.~\ref{sec:td}B and \ref{sec:g}D, here we study their evolution with $E_0$ by considering the FT of the full time window, applying only the standard ($\beta = 0.1$) narrow Tukey windows in $t$ and $\tau$ (Sec.~\ref{sec:td}A). In Fig.~\ref{fig:scaling_NR_R} we show only the NR and R peaks as representative examples of third-order processes, placing the other processes in App.~\ref{app:E}.

In all cases the integrated intensities are well behaved for all \(E_{0}\) within our range and all follow the expected perturbative field-scaling expectation at low $E_0$ before deviations set in. These deviations are systematically downward, indicating a universal negative feedback in magnetophononic dynamics, which arises from the spin sector suppressing the phonon amplitude that drives it \cite{yarmo21,yarmo23}. The field values at which the intensity departs from perturbative scaling vary significantly between response peaks, and only three clear rules seem to emerge from Fig.~\ref{fig:scaling_NR_R} and App.~\ref{app:E}. The first is that no combination of $\omega_0$, $g$, and $E_0$ can drive a departure from perturbative scaling below $E_0 \approx 0.02 \omega_0$. The second is that anomalous scaling sets in at lower pulse amplitudes for higher coupling strengths, indicating as expected that nonlinear behavior is a combination of high \(E_{0}\) and high \(g\). 

The third is that when \(\omega_t = \omega_{\rm in}\), the peaks in Fig.~\ref{fig:scaling_NR_R} follow a cubic law in \(E_{0}\) for every $g$ and $\omega_0$. However, when \(\omega_t = \omega_{\rm out}\), anomalous scaling sets in for higher $g$ values. In App.~\ref{app:E} it is also clear that perturbative scaling persists to significantly higher $E_0$ for $\omega_{\rm in}$-related peaks than for $\omega_{\rm out}$-related ones, with $\omega_t$ being much more important in this regard than $\omega_\tau$. Heuristically, the discrepancy in the behavior between \(\omega_{\rm out}\) and \(\omega_{\rm in}\) can be understood by their difference in nature. The spectral weight at \(\omega_{\rm out}\) is concentrated in a single mode that lies outside the bitriplon continuum, which reaches the anomalous scaling regime at lower \(E_{0}\) than any of the multiple modes making up the composite \(\omega_{\rm in}\) excitation, where the pulse energy is distributed over many different constituent bitriplon modes. We remark that the R-streak intensities scale in the same way as the $\omega_{\rm in}$ peaks, and hence the visibility of these streaks relative to the peaks is largely independent of $E_0$.

\section{2DCS in a quantum magnetic material: C\lowercase{u}G\lowercase{e}O$_{\bf 3}$}
\label{sec:qmat}

Observing magnetophononic phenomena in experiment requires a quantum material with strong spin-lattice coupling, and for the one-phonon driving we consider here, this material should have phonon modes lying close to or inside the band of magnetic excitations. One clear statement of strong spin-lattice coupling in a quasi-1D and $S = 1/2$ antiferromagnetic material is the presence of a spin-Peierls transition, which is the low-temperature ($T < T_{\rm SP}$) distortion of the lattice to a dimerized configuration that optimizes the magnetic energy \cite{pytte74,cross79}. Among inorganic spin-chain systems, the prime example of a spin-Peierls material is  CuGeO$_3$, in which \(T_{\rm SP} = 14\)~K \cite{hase93}. 

We have considered CuGeO$_3$ in our previous magnetophononic studies \cite{yarmo23,demazure2025} and refer the reader to Sec.~VI of Ref.~\cite{demazure2025} for a detailed introduction to an effective model, which was used to discuss the pump-probe response. Summarizing the most important details, the spin chains are aligned in the \(c\) direction and the superexchange interactions involve pairs of Cu-O-Cu pathways forming a rhombus; below $T_{\rm SP}$, the static lattice distortion causes the Cu-O-Cu bond angles to become alternately larger or smaller, forming respectively the stronger intradimer bond ($J$) and the weaker interdimer one ($J'$). A weak interchain coupling in the \(b\) direction is mediated by Cu-O-O-Cu pathways. Inelastic neutron scattering measurements in the spin-Peierls phase \cite{regna96a,arai96,ikeuc13} reveal a clear triplon excitation with a small gap of only 2~meV (0.5~THz) compared to the upper band edge of 16~meV. The interchain coupling modulates the lower band edge from 2 to 6~meV but has only a tiny effect on the upper band edge \cite{uhrig97a}. The de facto 2D nature of this dispersion means that there is no accumulation of states at the lower band edge, whereas two peaks are present in the density of states at the 6~meV saddle point and at the upper band edge; these values are doubled in the bitriplon spectrum. 

The phonon spectrum of CuGeO$_3$ has been characterized in great detail \cite{popov95,brade98a,brade02,Spitz2025}, and reveals a sequence of 30 IR and 30 Raman phonons, approximately half of which lie in the energy range up to 9~THz within which coupling effects to the bitriplon band might be possible \cite{Spitz2025}. Because the strength of the spin-lattice coupling depends on the phonon mode in question, in Ref.~\cite{demazure2025} we tested a range of possible values, but here we illustrate the phenomenology of 2DCS using only the value $g = 0.5J = 5.76$ meV $=$ 1.392~THz. We select three example phonons from the results of Ref.~\cite{Spitz2025}, each of which is optical and IR-active following the assumptions of Sec.~\ref{sec:mm}. The three phonons have $\Gamma$-point frequencies of \(\omega_{0} = 2.93\)~THz, which lies close to the bitriplon saddle point, $\omega_{0} = 5.57$~THz, which lies near the band center, and \(\omega_{0} = 7.64\)~THz, which lies almost precisely on the upper band edge; with reference to Table I of Ref.~\cite{Spitz2025}, these are modes 7, 16, and 22. 

\begin{figure*}[t]
\includegraphics[width=\linewidth]{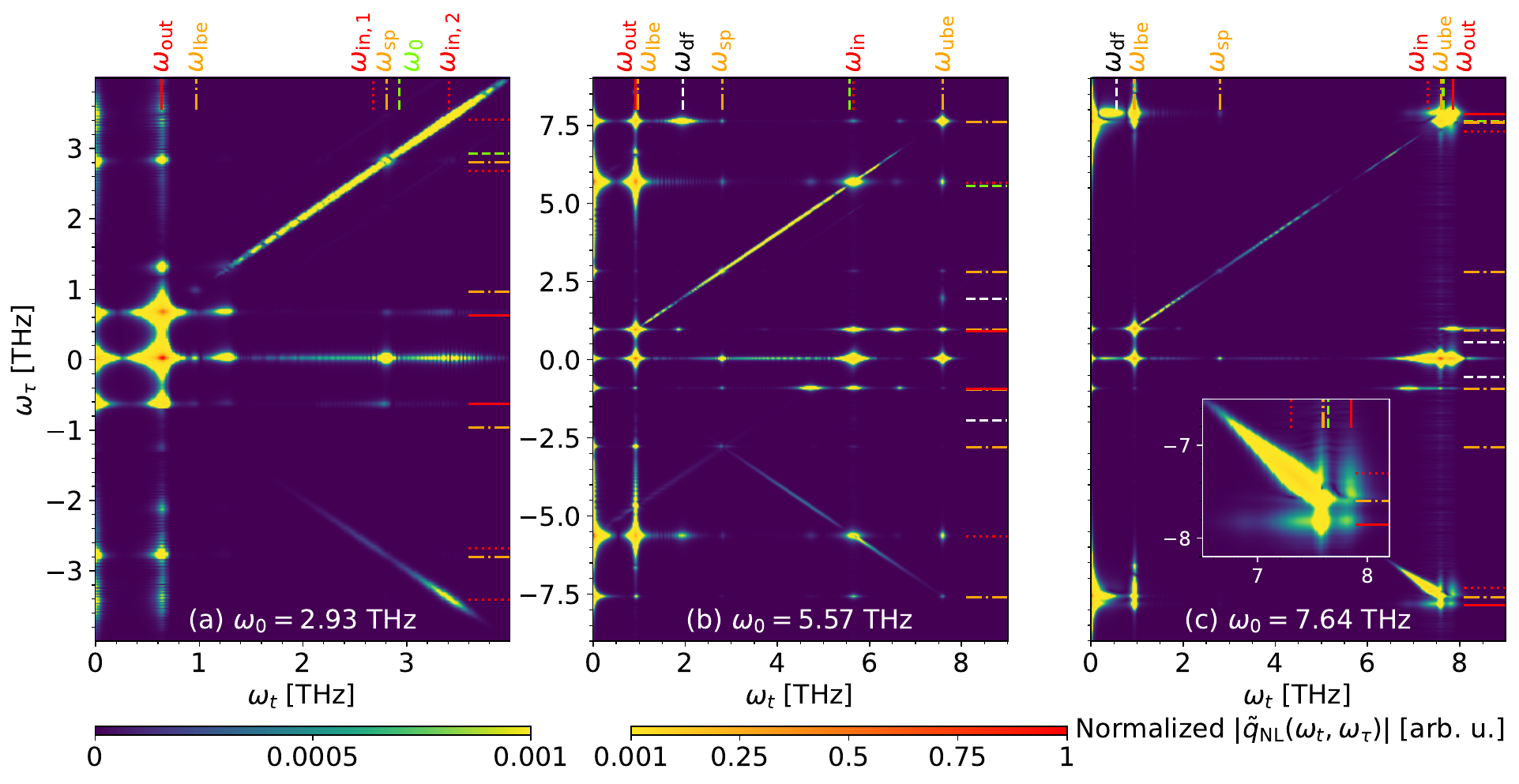}
\caption{{\bf {2DCS spectra of the quantum material \(\text{CuGeO}_{3}.\)}} Spectra of \(\tilde{q}_{\rm NL}(\omega_t, \omega_\tau)\) obtained by magnetophononic driving of a single phonon mode in the effective model for CuGeO$_3$. The selected phonon frequencies, shown by green lines, are \(\omega_{0} = 2.93\)~THz (a), \(\omega_{0} = 5.57\)~THz (b), and \(\omega_{0} = 7.64\)~THz (c). The coupling strength is $g = 0.5J = 5.76$ meV $=$ 1.392~THz. The \(\omega_{\rm in}\), \(\omega_{\rm out}\), and $\omega_{\rm df}$ values marked are taken from pump-probe spectroscopy \cite{demazure2025}. $\omega_{\rm sp} = 2.78$~THz denotes the saddle-point frequency. The intensity in panel (c) has been divided by a factor of 2 to match the intensity scale of the other panels. }
\label{fig:cugeo3_panel}
\end{figure*}

Before discussing the 2DCS spectra, we remark on three important features that were observed by pump-probe spectroscopy in the CuGeO$_3$ model \cite{demazure2025}. First, the fact that the density of states is more complex than in 1D means that the driven phonon may interact with several bitriplon concentrations simultaneously. Second, this leads to more distributed mutual repulsion effects and the possibility of two or more $\omega_{\rm in}$ (composite, in-band) excitation frequencies as well as of $\omega_{\rm out}$ peaks at both ends of the bitriplon band. Third, the resulting higher-order excitations can also multiply, with two or more $\omega_{\rm df}$ values characterizing the separations of these different peaks and many sum-frequency possibilities, possibly making it difficult to discern the origins of different weak spectral features. 

Three 2DCS spectra obtained from the phonon displacement, \(\tilde{q}_{\rm NL}(\omega_t,\omega_\tau)\), in the CuGeO$_3$ model are shown in Fig.~\ref{fig:cugeo3_panel}. The most striking features at low [Fig.~\ref{fig:cugeo3_panel}(a)] and mid-band phonon frequencies [Fig.~\ref{fig:cugeo3_panel}(b)] are the multiplicity of peaks and the presence of extremely extended antidiagonal and diagonal streaks. For driving at the upper band edge [Fig.~\ref{fig:cugeo3_panel}(c)], proximity to the single strong peak in the bitriplon density of states gives a more conventional picture (Sec.~\ref{sec:g}) of few peaks and short streaks. 

\subsection{Peaks: characteristic frequencies}

We begin with the case \(\omega_{0} = 2.93\)~THz, where the effect of placing the phonon mode at the saddle point of the bitriplon density of states ($\omega_{\rm sp} = 2.78$~THz) is to create two broad composite modes around the central frequencies $\omega_{\rm in,1} \approx 2.8$~THz and $\omega_{\rm in,2} \approx 3.4$~THz. The upper frequency matches well with the peaks in the linear (pump-probe) response, shown by the red lines in Fig.~\ref{fig:cugeo3_panel}(a), whereas the lower lies distinctly above its pump-probe counterpart (2.7~THz)  \cite{demazure2025} throughout the 2DCS spectrum. For these broad in-band collective excitations, in the absence of strong peaks in the bitriplon density of states, it is not unexpected to find such a mismatch between the linear and nonlinear response functions. 

The dominant frequency in the 2DCS spectrum of Fig.~\ref{fig:cugeo3_panel}(a) is found at \(\omega_t\) and \(\omega_\tau = 0.64\) THz, and this matches precisely with the value of $\omega_{\rm out}$ found in linear response as the single, sharp mode driven below the lower band edge is pushed from \(\omega_{\rm lbe} = 0.97\)~THz at weak coupling to 0.64 THz at the strong $g$ value shown. At second order, the spectrum shows clear TR and DF peaks. At third order, along the \(\omega_\tau = 0\) line one finds PP peaks at $(\omega_{\rm out}, 0)$, $(\omega_{\rm in,1}, 0)$, and $(\omega_{\rm in,2}, 0)$, as well as at approximately $(2\omega_{\rm out}, 0)$. The same four frequencies form weak R and NR squares, albeit with some members missing on the intensity scale shown. We do not show the SF and 2Q regimes, where the peaks are very much weaker. Concerning difference frequencies, there is no evidence for a nonlinear response at $\omega_{\rm in,1} - \omega_{\rm out}$ or $\omega_{\rm in,2} - \omega_{\rm out}$, and $\omega_{\rm in,2} - \omega_{\rm in,1}$ lies too close to $\omega_{\rm out}$ to determine whether it has a role.

Turning to the case of a driven mid-band phonon, in Fig.~\ref{fig:cugeo3_panel}(b) we observe a wealth of 2DCS peaks that match very well the characteristic frequences obtained from the linear response. In this case, the composite mode formed by the driven phonon, which has very weak coupling due to the vanishing band-center matrix elements \cite{demazure2025}, is pushed to a slightly higher frequency (which we call $\omega_{\rm in}$). One deduces that the mutual repulsion from states lower in the bitriplon band slightly outweighs that from the higher-lying states. 

The single mode driven below the bottom of the spectrum remains essentially at $\omega_{\rm out} = \omega_{\rm lbe}$, and lines of peaks at \(\omega_t\) and \(\omega_\tau = \omega_{\rm lbe}\) are again the strongest in the spectrum. The mode at the upper band edge could be called $\omega_{\rm in,2}$, because it is a composite formed by hybridization with the very large density of bitriplons at this edge, or $\omega_{\rm out,2}$, because one mode is pushed out of the band, but in either case appears at $\omega_{\rm ube}$. Additional characteristic frequencies are found at $\omega_t = 1.9$~THz, which is $\omega_{\rm in,2} - \omega_{\rm in,1}$, and at $\omega_t$ and $\omega_\tau = 2.8$~THz, which is the saddle point where the bitriplon density of states has a local maximum. These frequencies account for the PP peaks, with $(\omega_{\rm in}, 0)$ surrounded by some satellites that may reflect $\omega_{\rm lbe}$ taking the role of a difference frequency. Otherwise all the peaks in the spectrum can be classified as near-complete sets of NR and R peaks. 

Finally, driving the $\omega_0 = 7.64$~THz phonon should produce a response very similar to the 1D model of Secs.~\ref{sec:mm}-\ref{sec:E}, due to the strong peak in the bitriplon density of states at the upper band edge. In Fig.~\ref{fig:cugeo3_panel}(c), indeed we observe a nonlinear response with strong TR peaks around $\omega_\tau = \omega_{\rm ube}$ and all three of the PP, NR, and R clusters are dominated by the two conventional frequencies $\omega_{\rm in}$ and $\omega_{\rm out}$ expected from the linear response, as shown in the inset. Despite the somewhat conventional NR and R squares, there is only one dominant low frequency in the spectrum, and it lies at $\omega_{\rm lbe}$ rather than at $\omega_{\rm df} = \omega_{\rm out} - \omega_{\rm in} \approx 0.6$~THz, a frequency of which there is almost no sign on the intensity scale shown. 

\subsection{Streaks: antidiagonal and diagonal}

Possibly the most striking feature in our model for CuGeO$_3$ magnetophononics is the exceptional elongation of the streaks obtained at phonon driving frequencies in the lower and middle regions of the band. The most intense streak is found not across the R square (\(\omega_t = - \omega_\tau\)), as in the 1D model, but in the NR square (\(\omega_t = \omega_\tau\)). To the extent that the R streak is visible on the intensity scale of Fig.~\ref{fig:cugeo3_panel}(a), the streaks have discernibly different relative intensities, with the NR streak persisting to lower frequencies and being more uniform in intensity both below $(\omega_{\rm in,1}, \omega_{\rm in,1})$ and above it to $(\omega_{\rm in,2}, \omega_{\rm in,2})$. The R streak has its most significant intensity concentrated just below $(\omega_{\rm in,2}, - \omega_{\rm in,2})$,  We do not repeat the analysis of Fig.~\ref{fig:alongacross} to quantify the lengths and widths of these streaks. 

Turning to the mid-band phonon in Fig.~\ref{fig:cugeo3_panel}(b), there is again a nontrivial asymmetry in length as well as strength between the NR streak, which runs almost from ($\omega_{\rm lbe}, \omega_{\rm lbe}$) to ($\omega_{\rm in}, \omega_{\rm in}$), and the R streak, which runs from above $\omega_{\rm sp}$. The NR streak is more homogeneous in intensity over the range from $\omega_{\rm sp}$ to $\omega_{\rm in}$. Comparing the ``NR square'' defined by $\omega_{\rm in}$ and $\omega_{\rm ube}$ with its R-square counterpart, the four peak intensities are quite different but the streaks are rather similar, showing the form familiar from our minimal model (Sec.~\ref{sec:g}), namely that the intensity decreases with frequency above $(\omega_{\rm in}, \pm \omega_{\rm in})$. For driving at the upper band edge [Fig.~\ref{fig:cugeo3_panel}(c)] we find a fully conventional short streak in the R square, which is peaked around the ($\omega_{\rm in}, - \omega_{\rm in}$) point, whereas the NR square is dominated by the two peaks ($\omega_{\rm in},  \omega_{\rm in}$) and ($\omega_{\rm out}, \omega_{\rm out}$). While there is no significant diagonal streaking at these frequencies \cite{demaz26a}, a distinct diagonal streak crosses much of the rest of the bitriplon band, being strongest just above ($\omega_{\rm lbe}, \omega_{\rm lbe}$) and retaining visible weight on both sides of the band center. 

In summary, the very wide triplon band of CuGeO$_3$ and the relatively homogeneous density of states assured by the 2D nature of the triplon dispersion lead to very rich 2DCS spectra. Peaks appear at many characteristic frequencies when no single spectral feature is dominant (i.e.~resonant with the driven phonon). The presence of diagonal streaks shows that non-rephasing processes on the energy continuum away from the peak frequencies can have matrix elements at least as strong as the rephasing (echo) processes. The key to highly elongated streaks is to have collective excitations composed of a broad distribution of bitriplons, which is possible when their density of states has no strong changes over significant regions of the total bandwidth. 

We comment in closing that many of the well known quantum magnetic materials realizing paradigm theoretical models in 1D, 2D, or 3D do not have remarkable spin-phonon coupling, and indeed this is one of the attributes that makes them good model magnets. However, strong spin-lattice coupling at the level that makes CuGeO$_3$ remarkable can occur in quantum materials in a variety of ways, with striking magnetoelastic effects documented in multiferroics such as \(\text{HoMnO}_{3}\) \cite{Cruz2005}, \(\text{YMnO}_{3}\) \cite{Sharma2004}, and Y-type hexaferrite \cite{Ueda2023}. In some magnetic van der Waals materials, the 2D magnetism can be inordinately sensitive to the intra- and interlayer geometry, resulting in the strong spin-phonon coupling documented recently in \(\text{CrSiTe}_{3}\) \cite{Gohil2025} and \(\text{Mn}_{3}\text{Si}_{2}\text{Te}_{6}\) \cite{Martinez2025}, with the latter study already employing ultrafast phonon driving.

\section{Discussion and conclusion}
\label{sec:dc}

2DCS is a powerful experimental tool, offering a number of routes by which to probe the nonlinear response of complex quantum matter \cite{Liu2025}. In applying 2DCS to characterize magnetophononic dynamics, we have made use of its inherent ability to separate the many different nonlinear channels and to quantify these in the multidimensional space of time, intrinsic interactions, and electric field, to understand mode coupling, relaxation, and universal negative feedback in the regime of strong driving. Most importantly from the standpoint of many-body physics, we have used it to decompose composite collective excitations into their separate constituents, which in this case are the hybridized phonons and bitriplons. 

This decomposition process is the mechanism for the formation of 2DCS streaks. Proposed as a signature of the fractionalization of spin excitations into spinons \cite{Wan2019,Choi2020}, in fact they are a much more universal phenomenon applicable to any type of composite quasiparticle, not limited to one set of physical degrees of freedom (e.g.~spins represented as elementary spinons) but relevant whenever multiple sets are hybridized. Examples of composite excitations arising from the hybridization of different degrees of freedom in condensed matter include phonon-polaritons \cite{lin22}, magnon-polarons \cite{bao23}, exciton-magnons \cite{ciman26}, and electromagnons \cite{takah25}, making all of these candidates for THz pump-pump-probe experiments. Even within the realm of single sets of degrees of freedom, 2DCS streaks could be used to characterize nonlinear phononic systems \cite{foers11}, and quantum magnets contain many different types of composite excitation beyond the well known two-magnon Raman signal; this said, 2DCS probing of bimagnons in cuprates \cite{loren95a,loren95b,windt01}, two-magnon bound states in spin nematics \cite{koham18, fogh24, kim24, huang25}, or Larmor-shadow resonances in unfrustrated model materials \cite{hernandez2025,elson26} may require a magnetophononic mechanism to ensure adequate coupling to the spin systems. 

These considerations make clear that magnetophononics remains an emerging field, in which we have considered only the most minimal model, consisting of a single driven IR phonon whose energy coincides with the band of triplon pairs (one-phonon magnetophononics). Straightforward extensions of the model include driving multiple phonons and considering nonlinear phononics as a pathway to achieve different types of driving, such as coherently driven Raman modes. Beyond the Heisenberg spin model we have used, the orbital ($L$) part of the angular momentum \cite{matth23} can be used to produce phonon-orbiton excitations and effect the direct coupling of light to the spin sector. Although the momentum of light is always near zero in condensed matter, the phonon momentum or orbital sector can be used in these more general models to break the $k = - k$ restriction on pairs of excited spin modes. Other types of phonon-driven interaction, such as Dzyaloshinskii-Moriya terms, would generate polaritons (composite phonon-one-triplon excitations \cite{cerma19,bao23,sukha25}, and by extension phonon-bispinons) and further pathways for a direct probing of the spin sector by photons. One further key variable we have not discussed is the polarization of the photon, phonon, spin, or in other contexts the charge excitations, which offers a multitude of possibilities for differentiated mode excitation and detection. Helical, axial, and chiral modes are a topic of intense current interest, and chiral 2DCS would offer a valuable complement to the extensive research efforts currently being made to verify theoretical predictions \cite{juras19} and unveil the spin-lattice coupling mechanism \cite{Ueda2023} in chiral phonon-magnon systems \cite{cui23,ueda26,bao26}. 

The conventional 2DCS protocol is that two (identical) electric-field pulses drive the system and the transmitted light is measured at the later time $t$ \cite{Liu2025}; for spin systems, the magnetic field of the light takes the role of the pumps and the probe \cite{Lu2017,Zhang2024nl,Wan2019,Choi2020,Potts24sg}. By contrast, driven magnetophononic systems imprint only the most minimal information on the driving electric field and it becomes important to have more experimental flexibility, with the probing step performed by a separate (but synchronized) pulse that may be sensitive to quite different physics. Examples include the polarization rotation of a probe pulse that can be in a very different wavelength range \cite{giorg23}, FTIR and Raman probes, ultrafast Kerr effects \cite{freys10}, higher-order polarimetry, and magnetic circular dichroism (MCD) in wavelength ranges up to x-rays \cite{laan14}. Returning to the pump pulses, as noted in Sec.~\ref{sec:intro}, MDCS methods \cite{Tollerud2017,Liu2025} use three or more pump pulses both to eliminate the need for two-photon processes from a single pulse when studying the third-order response and to target higher-order nonlinearities. 

Quantum materials, with their oft-invoked range of coupled electronic, magnetic, orbital, and lattice degrees of freedom, offer a vast array of nonlinear interactions with which to create and observe composite collective excitations. Considering only the spin sector, the availability of 3$d$, 4$d$, and 4$f$ magnetic ions guarantees both a wide range of spin Hamiltonians and the full space of system geometries, symmetries, and embedding with additional sets of degrees of freedom. Even in our minimal example material, CuGeO$_3$, the high triplon bandwidth, its 2D nature, and the double-digit number of IR and Raman phonons whose energies lie close to the bitriplon spectrum create a multiplicity of different nonlinear spectral features that we have touched only briefly in Sec.~\ref{sec:qmat}. Finally, although we have illustrated magnetophononic 2DCS using generically large values of the spin-phonon coupling, an experimental frontier in modern condensed matter (with a view to devices) is materials control by embedding within cavities designed for the selective boosting of the photon-phonon coupling, spin-photon coupling, and any other channel enhancing the nonequilibrium response. 

In summary, we have performed an initial investigation of 2DCS as a route to analyze the nonlinear response of nonequilibrium quantum magnets. Within a minimal model of a phonon-driven quantum spin chain, we have characterized the complex spectrum of second- and third-order nonlinearities and quantified the streaking phenomenon that arises in the presence of composite collective excitations. Our results reveal a very rich field that literally opens additional (time and frequency) dimensions in exploring and controlling the nonequilibrium response of quantum materials.

\begin{acknowledgments}
We thank M.~Ernst, F.~Gao, S.~Gerber, F.~Johannesmann, G.~Jotzu, C.~Lange, Ch.~R\"uegg, L.~Spitz, and Z.~Zhang for helpful discussions. We are grateful to Swiss National Science Foundation (SNF) for financial support through project 200021\_207438 and to the German Research Foundation (DFG) for financial support through project UH 90-14/2. The numerical calculations in this work were performed on the Merlin 7 cluster.
\end{acknowledgments}

\section*{Data Availability}

The data that support the findings of this article are openly available \cite{datadump}.

\bigskip\bigskip

\begin{figure*}[t]
\includegraphics[width=0.88\linewidth]{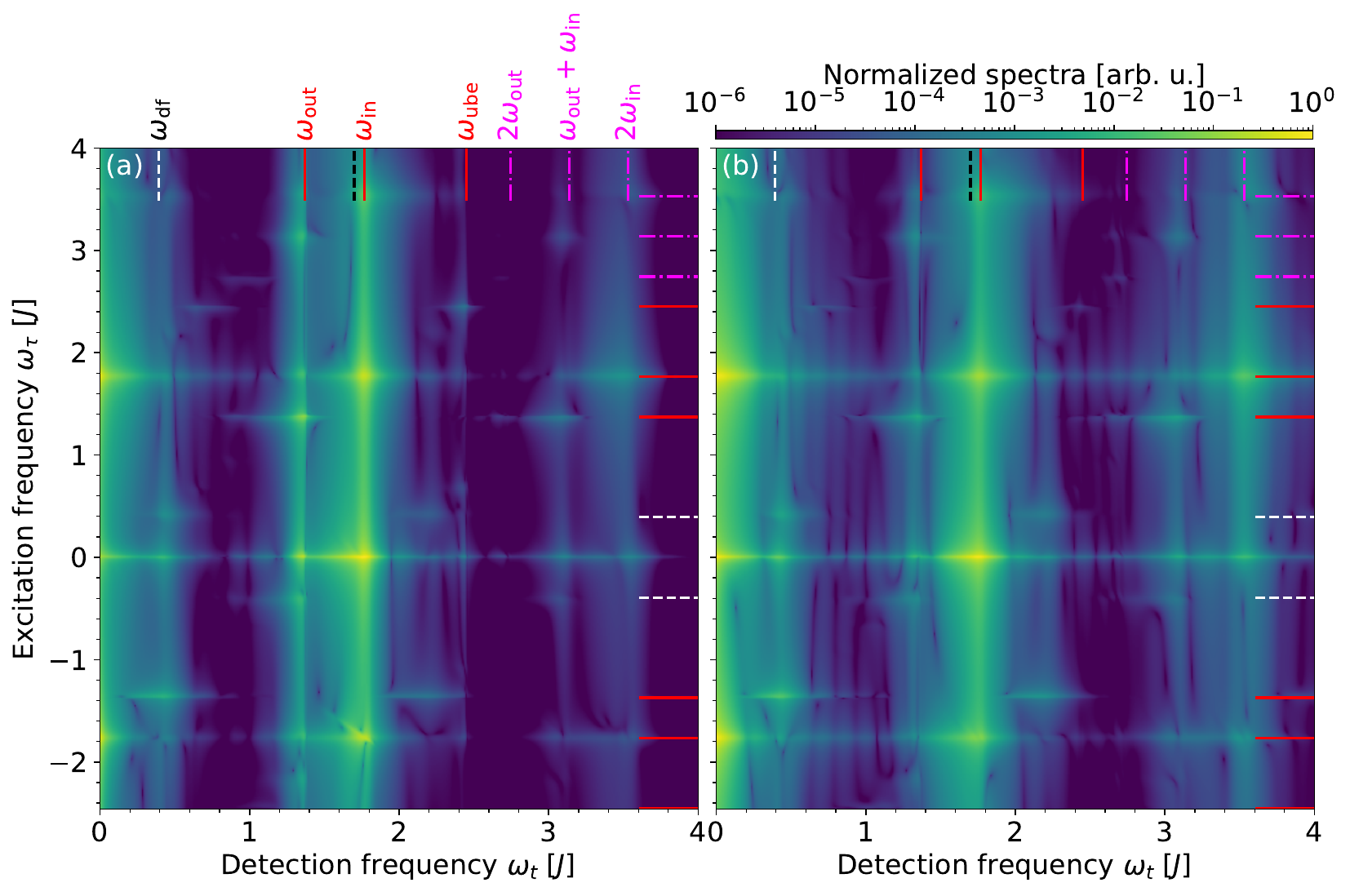}
\caption{{\bf 2DCS spectra obtained with longer driving pulses.} (a) Spectrum resulting from 2D FFT of the nonlinear signal \(q_{\rm NL}(t,\tau)\) obtained on driving by pairs of pulses with length $n = 12$ ($T_{p} = 2\pi n/\omega_{0}$). (b) Analogous spectrum obtained from \(n_{\rm ph,NL}(t,\tau)\). All markings are the same as in Fig.~\ref{fig:spec_decomp}.}
\label{fig:spec_decomp_lp}
\end{figure*}

\appendix

\section{Magnetophononic model and driven dissipative dynamics}
\label{app:model}

We consider the Hamiltonian
\begin{equation} 
\label{eq:h}
	H = H_{\text{s}} + H_{\text{p}} + H_{\text{sp}} +H_{\text{l}} ,
\end{equation}
where
\begin{equation} 
\label{eq:ham_s}
	H_{\text{s}} = \sum_{i=1}^{N} \big[ J \vec{S}_{1,i} \cdot \vec{S}_{2,i} + J'\vec{S}_{2,i} \cdot \vec{S}_{1,i+1} \big]
\end{equation}
describes the alternating spin-1/2 chain, 
\begin{equation} 
\label{eq:ham_p}
	H_{\text{p}} = \omega_{0} b_{0}^{\dagger} b_{0}
\end{equation}
is the $q = 0$ mode of the single optical phonon coupling to the magnetic system, 
\begin{equation} 
\label{eq:ham_sp}
	H_{\text{sp}} = \sum_j g  \big( b_{j} + b_{j}^{\dagger} \big) \vec{S}_{1,j} \cdot \vec{S}_{2,j}
\end{equation}
is the spin-phonon coupling, and 
\begin{equation} 
\label{eq:ham_l}
	H_{\text{l}} = \sqrt{N} \big( b_{0} + b_{0}^{\dagger}\big) E(t) 
\end{equation}
encodes the driving effect of the laser electric field. In a dimer bond-operator formulation, the dynamics of the spin chain are described by the three ``triplon'' excitations, $t_{k,\alpha}^\dag$, of a condensate of dimer singlets, giving at quadratic order (i.e.~without triplon-triplon interactions) 
\begin{align}
	H_{s} = & \sum_{k,\alpha} \big[ J t_{k,\alpha}^{\dagger}t_{k,\alpha}  \\ 
	& - \tfrac{1}{4} J' \cos k \big( 2 t_{k,\alpha}^{\dagger}t_{k,\alpha}
	+ t_{k,\alpha}^{\dagger}t_{-k,\alpha}^{\dagger} + t_{k,\alpha}t_{-k,\alpha} \big) \big],  \nonumber
\end{align}
which is diagonalized by a Bogoliubov transformation to obtain 
\begin{equation}
	H_{s} = \sum_{k,\alpha}\omega_{k}\tilde{t}_{k,\alpha}^{\dagger}\tilde{t}_{k,\alpha}
\end{equation}
with $\omega_{k} = J\sqrt{1 - \lambda \cos k}$. The three triplon branches may be labelled by $\alpha = 0, \pm1$, and remain degenerate in the absence of an applied magnetic field, but we retain the subscript $\alpha$ because the incident light can excite only spin-zero combinations of triplon pairs. 

\begin{figure*}[t]
\includegraphics[width=0.96\linewidth]{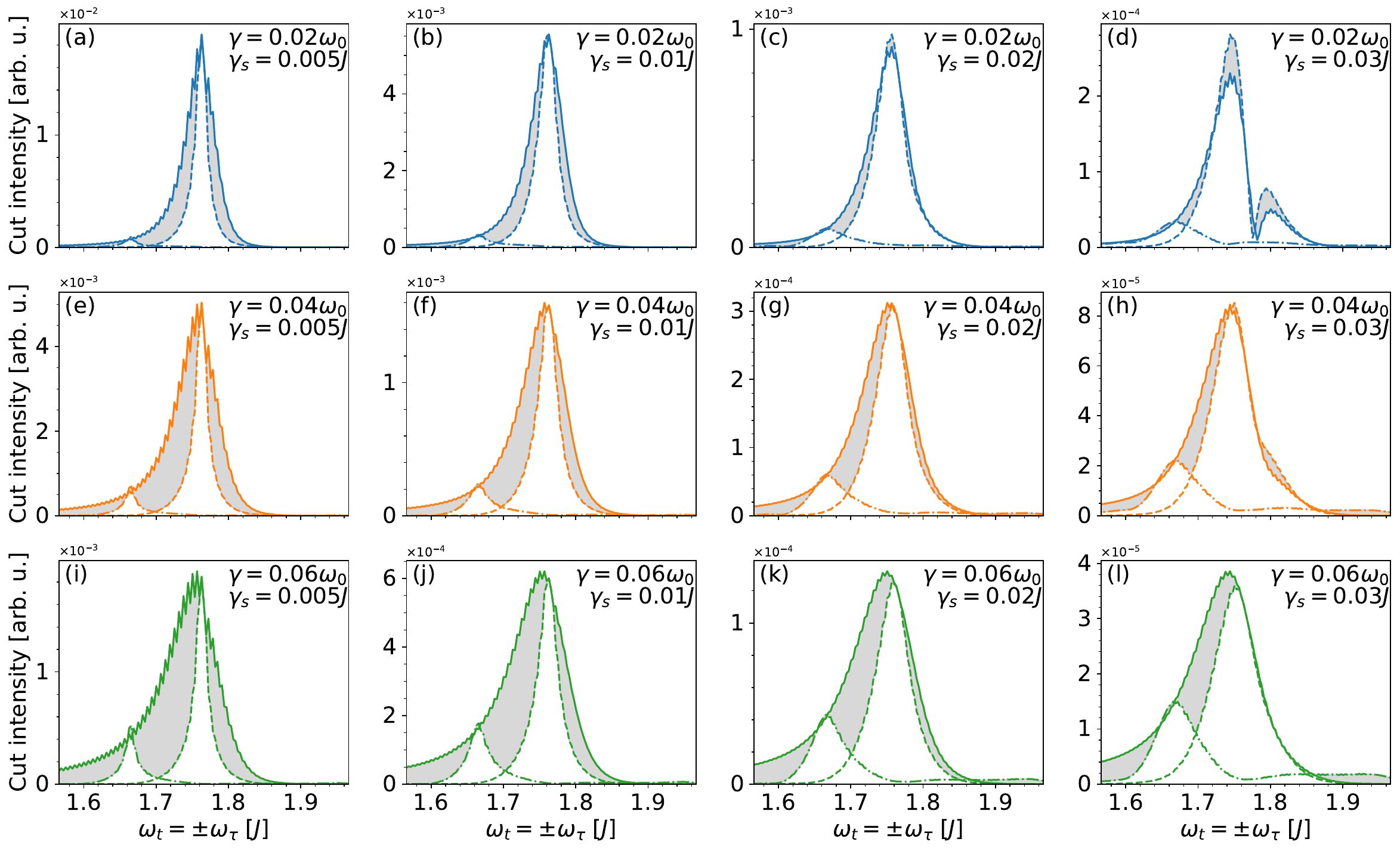}
\caption{{\bf Quantifying peak and streak widths.} Phonon displacement, \(\tilde{q}_{\rm NL}(\omega_t,\omega_\tau)\), shown along diagonals in the R square for four different values of the triplon damping ($\gamma_{\rm s}$) and three of the phonon damping ($\gamma$). The system parameters are $\omega_0 = 1.7J$ and $g = 0.5J$ [cf.~Fig.~\ref{fig:rstreak}(g)]. Solid lines show the displacement along the antidiagonal $\omega_\tau = - \omega_t$. Dashed lines show the displacement along the diagonal $\omega_\tau = \omega_t - 2 \omega_{\rm in}$, i.e.~the width of the streak at $(\omega_{\rm in},-\omega_{\rm in})$. Dot-dashed lines show the displacement along $\omega_\tau = \omega_t - {\textstyle \frac12} \omega_{\rm out} - {\textstyle \frac{3}{2}} \omega_{\rm in}$, i.e.~the streak width 1/4 of the way into the square. As in Fig.~\ref{fig:alongacross}, these three paths are shown by the lines of the corresponding type in Fig.~\ref{fig:rstreak}(c). Gray shading is added to improve visual contrast.}
\label{fig:gamma}
\end{figure*}

The spin-phonon term is expressed in this representation as 
\begin{align}
	\label{eq:hspbo}
	H_{\text{sp}} = \frac{1}{\sqrt{N}} g \big( b_{0} + b_{0}^{\dagger} \big) \sum_{k,\alpha} \big[ 
	& y_{k} \tilde{t}_{k,\alpha}^{\dagger} \tilde{t}_{k,\alpha} \\ & + \tfrac12 y'_{k} 
	\big( \tilde{t}_{k,\alpha}^{\dagger} \tilde{t}_{-k,\alpha}^{\dagger} + \text{H.c.} \big) \big], \nonumber
\end{align}
with 
\begin{equation}
y_k  =  J(1 \! - \! \lambda \cos k /2)/\omega_k \; {\rm {and}} \; y'_k =  J' \cos k /2 \omega_k. 
\end{equation}
We proceed by a mean-field decoupling of the phonon and spin parts \cite{yarmo21} in terms of the average phonon displacement, 
\begin{align} \label{eq:def_q}
	\expval{q} & = \big\langle \tfrac{1}{\sqrt{N}} \big( b_{0} + b_{0}^{\dagger}\big) \big\rangle,
\end{align}
and the summed spin expectation values,
\begin{subequations}
	\begin{align}
		U & = \frac{1}{N} \sum_{k,\alpha} y_{k} \expval{\tilde{t}_{k,\alpha}^{\dagger}\tilde{t}_{k,\alpha}} \! , \label{eq:U}\\
		V & = \frac{1}{N} \sum_{k,\alpha} y'_{k} \Re \expval{\tilde{t}_{k,\alpha}^{\dagger}\tilde{t}_{-k,\alpha}^{\dagger}} \! ,
	\end{align}
\end{subequations}
in terms of which the full Hamiltonian at the quadratic and mean-field level is 
\begin{align} \label{eq:Ham_decoupled}
	H & = \omega_{0} b_{0}^{\dagger} b_{0}
	+ \sum_{k,\alpha} \omega_{k} \tilde{t}_{k,\alpha}^{\dagger} \tilde{t}_{k,\alpha} \nonumber\\
	& \quad + g \expval{q} \sum_{k,\alpha} \big[ y_{k} \tilde{t}_{k,\alpha}^{\dagger} \tilde{t}_{k,\alpha}
	+ \tfrac12 y'_{k} \big( \tilde{t}_{k,\alpha}^{\dagger} \tilde{t}_{-k,\alpha}^{\dagger}
	+ \text{H.c.} \big) \big] \nonumber\\
	& \quad + \sqrt{N} \big( b_{0} + b_{0}^{\dagger} \big) \big[ E(t) + g \big( U + V \big) \big].
\end{align}

We describe the dynamics of this open (driven and dissipative) quantum system using the adjoint quantum master equation (``Lindblad formalism'' \cite{lindb76,breue07,weiss21}). In the magnetophononic model, the bath, or environment, is composed of all the other phonons that are not driven by the laser. However, the ``quantum jump operators'' governing how the driving energy proceeds from the system to the bath are by definition constructed only from combinations of the system operators $b_0$, $b_0^\dag$, $\tilde{t}_k$, and $\tilde{t}_k^\dag$. For the phonon, the textbook jump operators are $b_{0}^{\dagger}$ with damping coefficient \(\gamma_{1} = \gamma n(\omega_{0})\) and $b_0$ with damping \(\gamma_{2} = \gamma [1 + n(\omega_{0})]\), where $n(\omega)$ is the Bose occupation function. We work at $T = 0$, whence $\gamma_1 = 0$ and $\gamma_2 = \gamma$. The time-dependence is contained in the expectation values of the physical observables, which for the phonon are 
\begin{subequations}
	\begin{align}
	& q(t) = \tfrac{1}{\sqrt{N}} \big\langle \hat{b}_{0} + \hat{b}_{0}^{\dagger} \big\rangle, \\
	& p(t) = \tfrac{i}{\sqrt{N}} \big\langle \hat{b}_{0}^{\dagger} - \hat{b}_{0} \big\rangle, \\
	& n_{\text{ph}}(t) = \tfrac{1}{N} \big\langle \hat{b}_{0}^{\dagger}\hat{b}_{0} \big\rangle, 
	\end{align}
\end{subequations}
easily recognizable as the equations of motion of the damped harmonic oscillator \cite{breue07,weiss21}.

For the triplon dissipation we follow the simplified  treatment of Refs.~\cite{yarmo21,yarmo23} in order to abstract the leading ($k$-diagonal) terms in the equations of motion, taking as the jump operators $\tilde{t}_{k,\alpha}^{\dagger}$ with damping coefficient $\gamma_{1} = 0$ and $\tilde{t}_{k,\alpha}$ with $\gamma_{2} = \gamma_{s}$. The observables of the spin sector are
\begin{subequations}
	\begin{align}
		u_{k}(t) & = \sum_{\alpha} \expval{ \tilde{t}_{k,\alpha}^{\dagger} \tilde{t}_{k,\alpha}} \! , \\
		v_{k}(t) & = \Re \sum_{\alpha} \expval{ \tilde{t}_{k,\alpha}^{\dagger} \tilde{t}_{-k,\alpha}^{\dagger}} \! , \\
		w_{k}(t) & = \Im \sum_{\alpha} \expval{ \tilde{t}_{k,\alpha}^{\dagger} \tilde{t}_{-k,\alpha}^{\dagger}} \! ,
	\end{align}
\end{subequations}
where $u_{k}(t)$ is the $k$-resolved triplon number and $v_{k}$ and $w_{k}$ describe bitriplon creation and annihilation. Applying the Lindblad formalism using $H$ from Eq.~\eqref{eq:Ham_decoupled} leads to the \(3N+3\) equations of motion given in Eqs.~\eqref{eq:eom}.

\section{Effect of driving pulse length}
\label{app:pw}

We have focused the present study on short pulses, characterized by $n = 3$ in the general expression for the pulse length, $T_p = 2 \pi n/\omega_0$. For comparison with Fig.~\ref{fig:spec_decomp}, in Fig.~\ref{fig:spec_decomp_lp} we show the 2DCS spectra \(\tilde{q}_{\rm NL}(\omega_t,\omega_\tau)\) and \(\tilde{n}_{\rm ph,NL}(\omega_t,\omega_\tau)\) obtained by driving with a long pulse of $n = 12$ (pulse profiles are shown in Ref.~\cite{demazure2025}). Quite generally, driving with pulses whose length exceeds the timescale for exciting the phononic system can lead to signals that appear somewhat incoherent in the $(t,\tau)$ plane, once positive driving interferes with negative oscillations of the occupation. However, when the linear part is subtracted and the nonlinear signal Fourier-transformed, it is clear from Fig.~\ref{fig:spec_decomp_lp} that the characteristic frequencies are not different from those of short- or single-cycle-pulse driving. The primary difference in spectral content is that longer pulses are narrower in frequency, concentrating the intensity in the vicinity of the phonon frequency. For the system we illustrate in Figs.~\ref{fig:spec_decomp} and \ref{fig:spec_decomp_lp}, with $\omega_0$ inside the bitriplon band, much more energy is transferred to the $\omega_{\rm in}$ peaks than to $\omega_{\rm out}$, to the point where the $2\omega_{\rm out}$ SF and 2Q peaks become invisible relative to the other features. We remark that the antidiagonal streak does remain visible in the R square for \(\tilde{q}_{\rm NL}(\omega_t,\omega_\tau)\).

\begin{figure}[t]
\includegraphics[width=\linewidth]{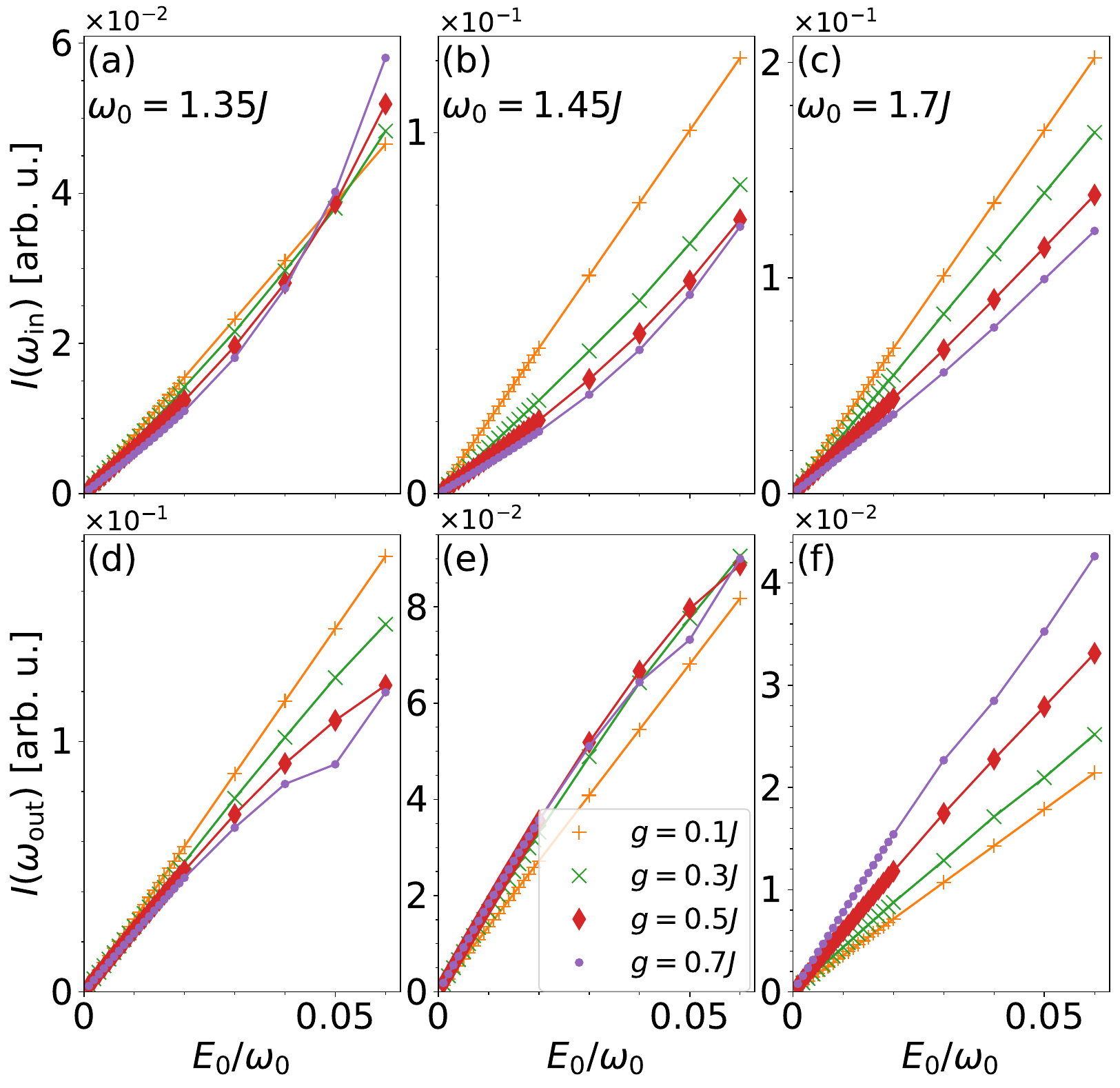}
\caption{{\bf {Driving-field effects in the pump-probe protocol.}} Maximal FT intensites, $I(\omega)$, reached by the peaks at \(\omega_{\rm in}\) (a-c) and \(\omega_{\rm out}\) (d-f), shown as functions  of the driving field, $E_0$, for the three phonon frequencies $\omega_0 = 1.35 J$ (a,d), $1.45 J$ (b,e), and $1.7J$ (c,f) at four different $g$ values. The $E_0$-driven evolution in peak positions is shown in Fig.~21 of Ref.~\cite{demazure2025}. We remark on the upward curvature of the $\omega_{\rm in}$ intensites in panels (a) and (b), which shows the nonlinear contributions becoming visible at stronger $g$ values.}
\label{fig:lin_scale}
\end{figure}

\section{Homogeneous broadening of peaks and streaks}
\label{app:gamma}

Following up from Fig.~\ref{fig:alongacross}, here we show more systematically how the phonon damping, $\gamma$, and triplon damping, $\gamma_{\rm s}$, influence the widths of representative peaks in the 2DCS spectra, as well as of the antidiagonal streaks. Figure \ref{fig:gamma} shows explicitly how the widths of the peaks and streaks depends only on $\gamma$ and $\gamma_{\rm s}$, whereas the streak lengths depend only on $g$ and $\omega_0$ as shown in Sec.~\ref{sec:g}C. The linear scaling of these widths with $\gamma_{\rm s}$ indicates a standard ``homogeneous broadening'' caused by the finite triplon lifetimes, while the additional effect of the phonon lifetime can be considered as modifying the scaling prefactor.

\begin{figure}[t]
\includegraphics[width=\columnwidth]{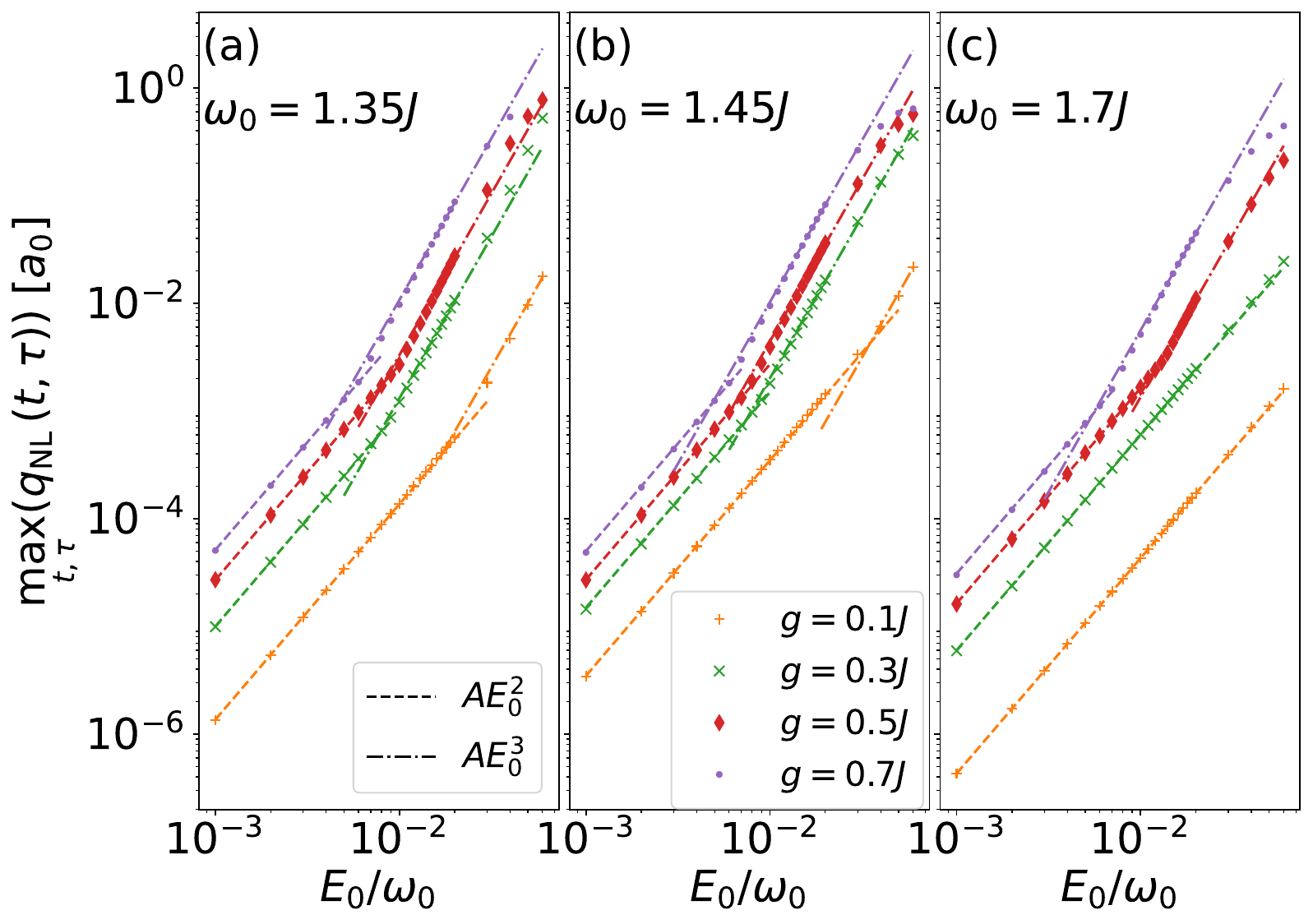}
\caption{{\bf {Field-dependence of nonlinear response peaks.}} Maximum value reached by \(q_{\rm NL}(t,\tau)\) as a function of the electric-field amplitude, \(E_{0}\), shown for the three driving phonon frequencies \(\omega_{0} = 1.35J\) (a), \(\omega_{0} = 1.45J\) (b), and \(\omega_{0}=1.7J\) (c) at four values of \(g\). The slopes of the dashed lines illustrate $E_0^2$ field-dependence at low fields and, where applicable, $E_0^3$ dependence at higher fields.}
\label{fig:maxqnl}
\end{figure}

\section{Scaling of nonlinear intensities with driving field}
\label{app:E}

For completeness we complement Sec.~\ref{sec:E} by showing the electric-field scaling of 2DCS peak intensities for all the second- and third-order peaks in the spectrum. 

\subsection{Pump-probe linear scaling}

We begin by recalling the effects of $E_0$ in the linear response \cite{demazure2025}. The energies of the $\omega_{\rm out}$ and $\omega_{\rm in}$ peaks evolve with $E_0$, generally being pushed downwards as the average energy of the bitriplon band is lowered by the increasing static phonon displacement. In Fig.~\ref{fig:lin_scale} we show the intensities of these two peaks, which are largely linear in $E_0$ until specific deviations set in. For $I (\omega_{\rm out})$ [Figs.~\ref{fig:lin_scale}(d-f)] this is the downward curvature arising from universal negative feedback \cite{yarmo21,yarmo23}, while for $I (\omega_{\rm in})$ [Figs.~\ref{fig:lin_scale}(a-c)] the departure is dominated by an upward curvature at strong $g$, which results from the nonlinear contribution at small $|\omega_0 - \omega_{\rm lbe}|$ becoming visible on the scale of the linear contribution. 

\subsection{Time plane}

Turning to the nonlinear response and looking simply at the tallest peak in the $(t,\tau)$ plane, in Fig.~\ref{fig:maxqnl} we show \({\rm max}|_{t,\tau} \, q_{\rm NL}(t,\tau)\) as a function of the driving field amplitude for the usual four choices of \(g\) and three of \(\omega_{0}\). Unsurprisingly, the leading nonlinear term is quadratic at low $E_0$, and indeed Fourier transformation reveals that one of the TR peaks is strongest. However, this behavior changes to cubic above $E_0 = 0.02 \omega_0$ for most of the cases we consider, and this is reflected in the 2DCS spectrum as an intensity crossover where the NR peaks become the strongest in the spectrum. In addition to $g$, we observe again that the proximity of the phonon energy to the lower edge of the bitriplon band is a key factor in maximizing the amplitude of the nonlinear displacement; for larger $|\omega_0 - \omega_{\rm lbe}|$ [ Fig.~\ref{fig:maxqnl}(c)], the cubic scaling regime is not reached within our $E_0$ window at $g = 0.1J$ and $0.3J$. 

\begin{figure}[t]
\includegraphics[width=\columnwidth]{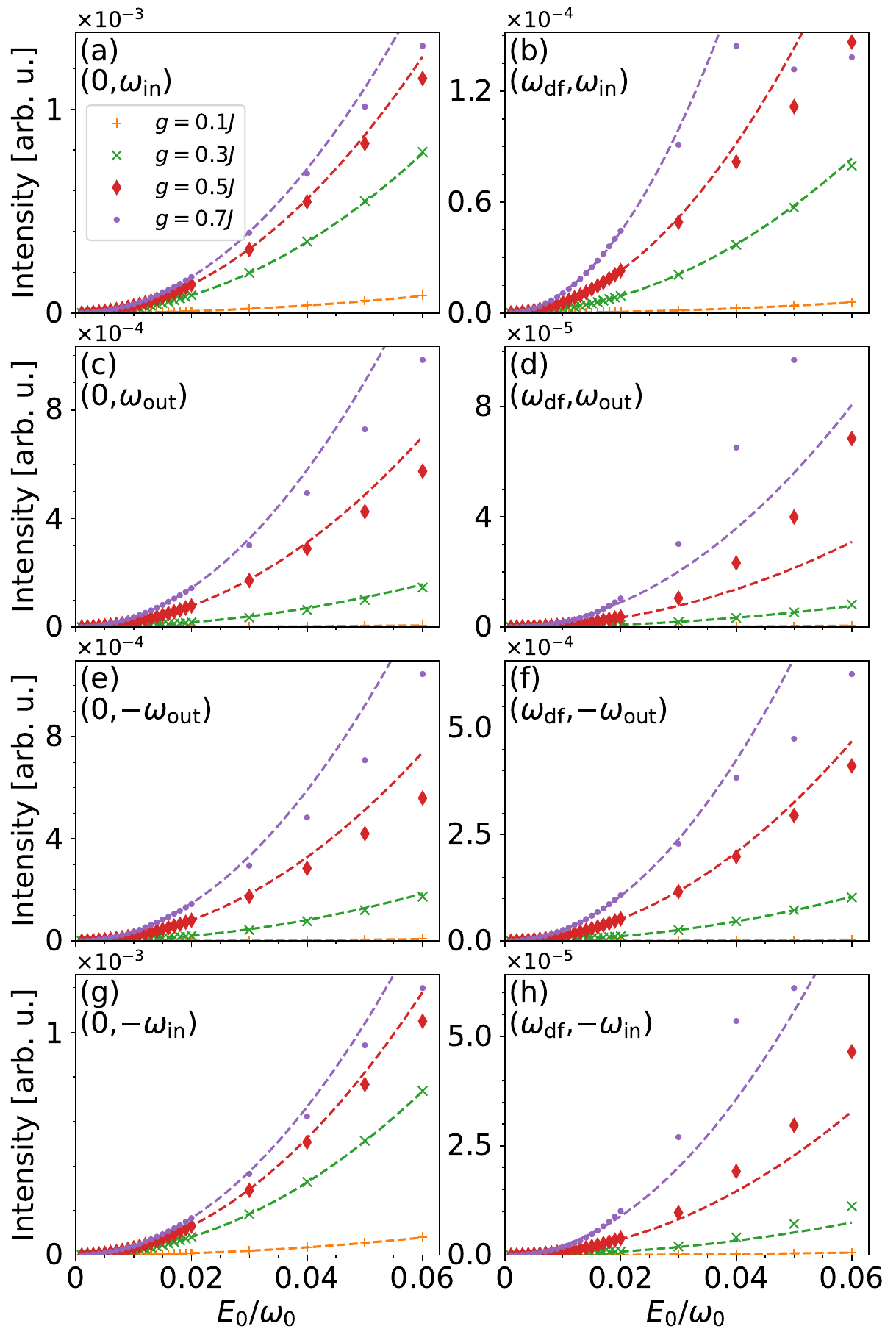}
\caption{{\bf {Electric-field scaling of TR and DF peaks.}} Scaling in the driving-field amplitude, \(E_{0}\), of the integrated areas under the four TR peaks (a,c,e,g) and the four DF peaks (b,d,f,h), computed with \(\omega_{0} = 1.7J\) and $g = 0.5 J$. The dashed lines are fits to the form \(AE_0^{2}\).}
\label{fig:scaling_TR_DF}
\end{figure}

\begin{figure*}[t]
\includegraphics[width=0.74\linewidth]{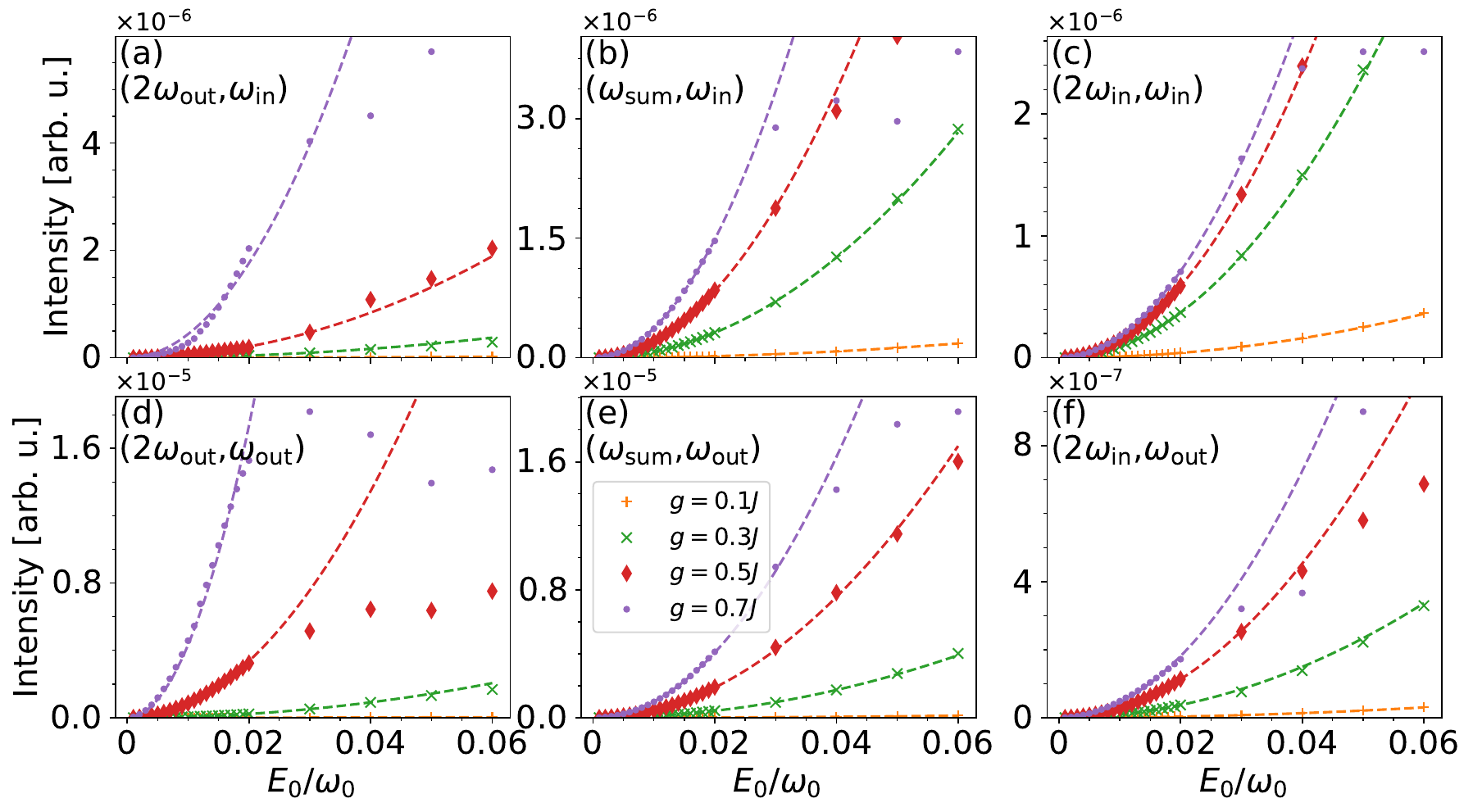}
\caption{{\bf {Electric-field scaling of SF peaks.}} Scaling in the driving-field amplitude, \(E_{0}\), of the integrated areas under the six SF peaks, computed with \(\omega_{0} = 1.7J\) and $g = 0.5 J$. The dashed lines are fits to the form \(AE_0^{2}\).}
\label{fig:scaling_SUM}
\end{figure*}

\begin{figure}[t]
\includegraphics[width=\columnwidth]{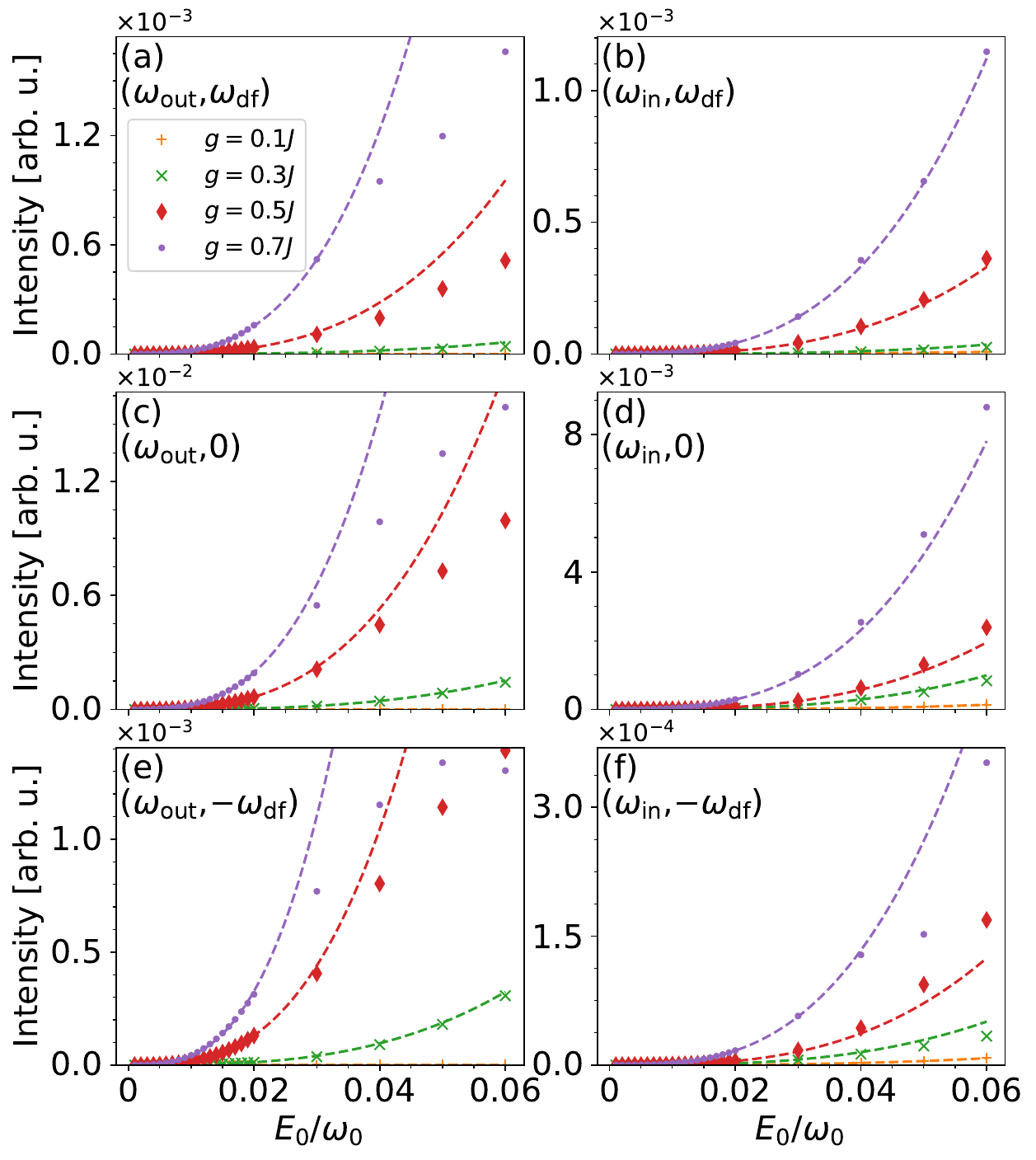}
\caption{{\bf {Electric-field scaling of PP peaks.}} Scaling in the driving-field amplitude, \(E_{0}\), of the integrated areas under the six peaks in the extended PP cluster, computed with \(\omega_{0} = 1.7J\) and $g = 0.5 J$. The dashed lines are fits to the form \(AE_0^{3}\).}
\label{fig:scaling_PP}
\end{figure}

\begin{figure}[t]
\includegraphics[width=\columnwidth]{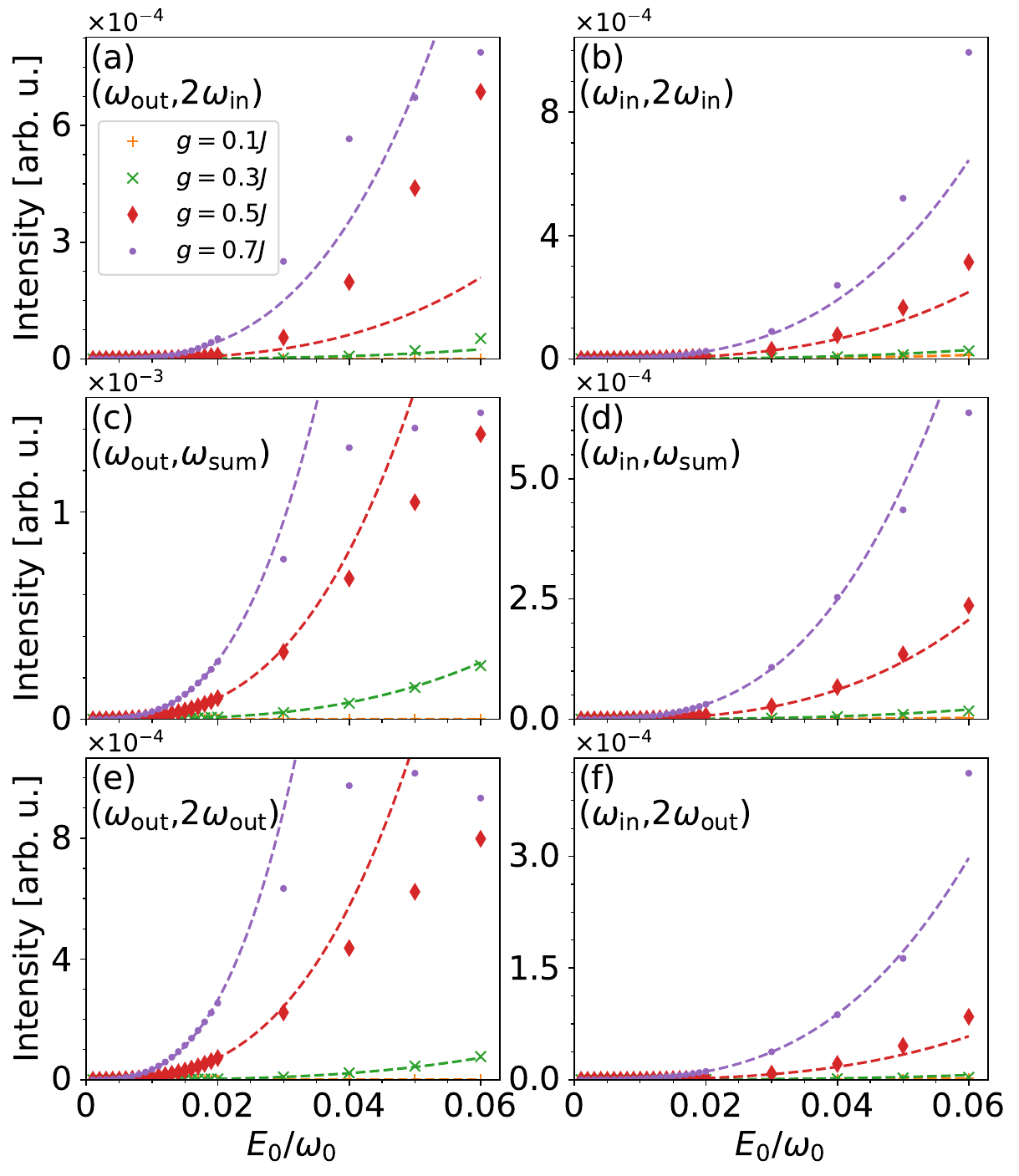}
\caption{{\bf {Electric-field scaling of 2Q peaks.}} Scaling in the driving-field amplitude, \(E_{0}\), of the integrated areas under the six 2Q peaks, computed with \(\omega_{0} = 1.7J\) and $g = 0.5 J$. The dashed lines are fits to the form \(AE_0^{3}\).}
\label{fig:scaling_2Q}
\end{figure}

\subsection{Quadratic scaling}

In the ($\omega_t,\omega_\tau$) plane, Fig.~\ref{fig:scaling_TR_DF} verifies that the TR peaks scale quadratically at low $E_0$. As for the NR and R peaks in Fig.~\ref{fig:scaling_NR_R}, the TR peak intensities at \(\omega_\tau = \pm \omega_{\rm in}\) [Figs.~\ref{fig:scaling_TR_DF}(a,g)] follow the perturbative scaling more faithfully than the peaks at \(\omega_\tau = \pm\omega_{\rm out}\) [Figs.~\ref{fig:scaling_TR_DF}(c,e)]. For the DF peaks shown in Figs.~\ref{fig:scaling_TR_DF}(b,d,f,h), near-quadratic scaling is again evident, but the onset of anomalous behavior is less systematic, and the intensities lying above the square-law curves (dashed lines) indicate additional contributions at the same ($\omega_t,\omega_\tau$) that arise from third-order processes. By contrast the SF peaks, shown in Fig.~\ref{fig:scaling_SUM}, display a more conventional form of scaling, with clear downward departures from a quadratic form that have their onset earlier for peaks whose frequencies (particularly $\omega_t$) involve $\omega_{\rm out}$.  

\subsection{Cubic scaling}

Finally, the six peaks in the extended PP cluster, whose intensity evolution is shown in Fig.~\ref{fig:scaling_PP}, display the same physics as the NR and R peaks in Fig.~\ref{fig:scaling_NR_R}, in that the perturbative scaling is followed over almost the entire $E_0$ range for the $\omega_t = \omega_{\rm in}$ peaks, whereas the $\omega_t = \omega_{\rm out}$ peaks undergo a clear crossover to negative feedback effects. This is also the case for the six 2Q peaks shown in Fig.~\ref{fig:scaling_2Q}; here the apparent positive feedback in Fig.~\ref{fig:scaling_2Q}(a) may be evidence of dominant contributions setting in from a process at yet higher order. We summarize by reiterating that the generic physics of strong-field nonlinear response is a negative feedback that causes a downward renormalization of peak intensities from their perturbative scaling forms.

\bibliography{2dtsbib}

\end{document}